\documentclass[sigconf,nonacm]{aamas}
\makeatletter
\gdef\@copyrightpermission{
  \begin{minipage}{0.2\columnwidth}
   \href{https://creativecommons.org/licenses/by/4.0/}{\includegraphics[width=0.90\textwidth]{official_template/by}}
  \end{minipage}\hfill
  \begin{minipage}{0.8\columnwidth}
   \href{https://creativecommons.org/licenses/by/4.0/}{This work is licensed under a Creative Commons Attribution International 4.0 License.}
  \end{minipage}
  \vspace{5pt}
}
\makeatother
\usepackage{amsmath,booktabs,graphicx,array,xcolor}
\usepackage{microtype}
\usepackage{tikz}
\usetikzlibrary{positioning,arrows.meta}
\newif\ifdraft
\draftfalse

\ifdraft
  \newcommand{\unaudited}[1]{\textcolor{orange}{#1}}
\else
  \newcommand{\unaudited}[1]{#1}
\fi

\newcommand{\Vbf}{V_{\mathrm{BF}}}          %
\newcommand{\Vol}{V_{\mathrm{OL}}}          %
\newcommand{\Vctx}{V_{\mathrm{CTX}}}         %
\newcommand{\Vstar}{V^{\star}}              %
\newcommand{\Uh}{U}                         %
\newcommand{\Opp}{O}                        %
\newcommand{\Ws}{W_{\mathrm{S}}}            %
\newcommand{\Wa}{W_{\mathrm{A}}}            %
\newcommand{\Wall}{W}                       %
\newcommand{\orch}{Orch2Act}

\input{generated/targeted_uncertainty_numbers}

\providecommand{\arxivonly}[1]{}                  %
\providecommand{\cameraonly}[1]{#1}              %

\input{generated/numbers}
\input{generated/camera_numbers}
\input{generated/threshold_numbers}
\makeatletter
\orch@def{shift.train}{93}{1}
\orch@def{shift.test}{85}{1}
\orch@def{shift.drop}{7.6}{1}
\orch@def{shift.drop.lo}{4.2}{1}
\orch@def{shift.drop.hi}{11.0}{1}
\orch@def{shift.trees.0}{0.8}{1}
\orch@def{shift.trees.1}{0.4}{1}
\orch@def{shift.trees.3}{1.4}{1}
\orch@def{shift.worst}{1.0}{1}
\makeatother

\input{generated/known_optima_numbers}
\input{generated/buildings_numbers}
\input{generated/claims_numbers}
\input{generated/agent_numbers}
\newcommand{\codeurl}{https://github.com/r2barati/orch2act}   %

\newif\ifarxiv \arxivtrue
\renewcommand{\arxivonly}[1]{#1}
\renewcommand{\cameraonly}[1]{}

\usepackage{xltabular,placeins,float,caption}
\newcommand{\tabnormal}{\small\setlength{\tabcolsep}{4pt}}
\newcommand{\tabdense}{\footnotesize\setlength{\tabcolsep}{4pt}}
\newcommand{\tabwrap}{\renewcommand{\arraystretch}{1.25}}     %
\newcolumntype{Y}[1]{>{\hsize=#1\hsize\raggedright\arraybackslash}X} %
\newcolumntype{P}[1]{>{\raggedright\arraybackslash}p{#1}}
\newcommand{\continued}[2]{\multicolumn{#1}{@{}l}{Table~\ref{#2}, continued}\\[2pt]}
\makeatletter
\newcommand{\supplementlayout}{%
  \renewcommand\normalsize{\@setfontsize\normalsize{10}{12}%
    \abovedisplayskip 9pt plus 2pt minus 4pt \belowdisplayskip\abovedisplayskip
    \abovedisplayshortskip 2pt plus 2pt \belowdisplayshortskip 5pt plus 2pt minus 2pt}%
  \renewcommand\small{\@setfontsize\small{9}{11}}%
  \renewcommand\footnotesize{\@setfontsize\footnotesize{8}{9.5}}%
  \normalsize
  \captionsetup{font={small,md},labelfont=bf,textfont=md,labelsep=colon,skip=6pt,justification=justified,singlelinecheck=true}%
  \captionsetup[table]{position=top}%
  \setlength{\LTleft}{0pt}\setlength{\LTright}{0pt plus 1fil}\setlength{\LTcapwidth}{\textwidth}%
  \setcounter{topnumber}{3}\setcounter{bottomnumber}{2}\setcounter{totalnumber}{5}%
  \renewcommand{\topfraction}{0.92}\renewcommand{\bottomfraction}{0.8}%
  \renewcommand{\textfraction}{0.06}\renewcommand{\floatpagefraction}{0.75}%
  \raggedbottom}
\makeatother

\newcommand{\mainref}[1]{\ref{#1}}
\newcommand{\added}{\textsuperscript{\dag}}  %
\newcommand{\ftab}[1]{the full supplement~\cite{barati2026artifact}}  %
\title[Orch2Act]{Orch2Act: Is There Anything to Orchestrate? Bounding the Value of Expert Orchestration}
\subtitle{Extended version}
\subtitlenote{Extended version of a paper accepted for the Findings of the 26th International Conference on Autonomous Agents and Multiagent Systems (AAMAS 2027), Hanoi, Vietnam. It includes Supplements~A--P. J--P and the marked passages are from after acceptance. License: CC BY 4.0. Code: \url{\codeurl}. Package: \url{https://pypi.org/project/orch2act/}. Archive: \url{https://doi.org/10.5281/zenodo.25742459}.}
\author{Reza Barati}
\affiliation{%
  \institution{Toronto Metropolitan University}
  \city{Toronto}
  \country{Canada}}
\email{r2barati@torontomu.ca}

\author{Qinmin Vivian Hu}
\affiliation{%
  \institution{Toronto Metropolitan University}
  \city{Toronto}
  \country{Canada}}
\email{vivian@torontomu.ca}

\ccsdesc[500]{Computing methodologies~Planning under uncertainty}
\ccsdesc[300]{Computing methodologies~Multi-agent systems}
\ccsdesc[300]{General and reference~Evaluation}
\keywords{agent orchestration; evaluation methodology; hindsight bounds; open-loop schedules; value of information; partially observable planning}

\begin{document}
\fancypagestyle{standardpagestyle}{\fancyhf{}\renewcommand{\headrulewidth}{0pt}\renewcommand{\footrulewidth}{0pt}%
  \fancyhead[L]{\footnotesize Orch2Act: Is There Anything to Orchestrate? (extended version)}\fancyhead[R]{\footnotesize Barati and Hu}%
  \fancyfoot[C]{\footnotesize\thepage}}
\fancypagestyle{firstpagestyle}{\fancyhf{}\renewcommand{\headrulewidth}{0pt}\renewcommand{\footrulewidth}{0pt}%
  \fancyfoot[C]{\footnotesize\thepage}}
\pagestyle{standardpagestyle}
\begin{abstract}
In agent orchestration, a manager decides which expert agent acts at each step. Such a manager is usually judged by whether it beats the best single expert. A win does not show that the manager was needed, because a fixed sequence of experts might have earned the same gain. A loss does not show that the manager is weak, because switching may have had little to offer. We present Orch2Act, an evaluation protocol that separates these cases with two references. The first is a schedule, which is a sequence of experts fixed in advance. Only what a manager earns beyond the best schedule comes from feedback, that is from reacting to what it observes. The second is a hindsight bound. It simulates every sequence and picks the best one for each run afterwards. No manager that switches among the same experts at the same times can earn more. If this bound is close to the best single expert, switching is not worthwhile. We fixed the rules and then tested them on \vnum{s8.n} simulated trading problems whose best possible manager can be computed. None of the definite answers was wrong. Feedback was worth at least a preset minimum in \vnum{s8.fb.n} problems, and the protocol confirmed this in \vnum{s8.fb.k}. It left the question open in \vnum{ex.C.T2.unres} of the \vnum{s8.n} because the evidence was too weak. We also applied the protocol to other domains. In inventory control, no sequence beat the chosen schedule on any of 100 test runs. In building control, managers that react beat a separate schedule for each month in \vnum{s3.fq.holm} of \vnum{s3.climates} climates. The hindsight bound must be read with care because it knows the future. In a queueing benchmark, it promised \vnum{s2.cc.ratio} times the gain that any manager can achieve. The factor was still \vnum{cor.cc.W} when every sequence met the same random events. We recommend that studies report a schedule and a hindsight bound next to the best single expert.
\end{abstract}

\maketitle
\section{Introduction}
\label{sec:intro}

You have several expert agents and consider building a \emph{manager}: an agent that decides which expert acts at each step and at what cost. It may route among language models, choose the settings of an algorithm or switch controllers. Before you build it, you want to know whether it is worth the effort.

The usual test compares the manager with the best fixed expert~\cite{rice1976algorithm,ong2025routellm,li2026llmrouterbench}. If the manager wins, the gain is credited to its ability to adapt. If it loses, it is called weak. A small example shows that both readings can be wrong.

Suppose that two experts act for two steps. One earns $(1,0)$ and the other $(0,1)$, so each earns~1 alone. A manager that earns~2 beats both, and it seems to react well to what it observes. Yet anyone could run the first expert and then the second. This also earns~2 and needs no observation at all. So \emph{beating the best fixed expert does not show that feedback adds value}, where feedback means reacting to what the manager observes.

Now let the first expert earn $(1,1)$ instead. Then no other choice is better at either step. A manager that gains nothing over it is not weak, because no way of switching earns more than~2.

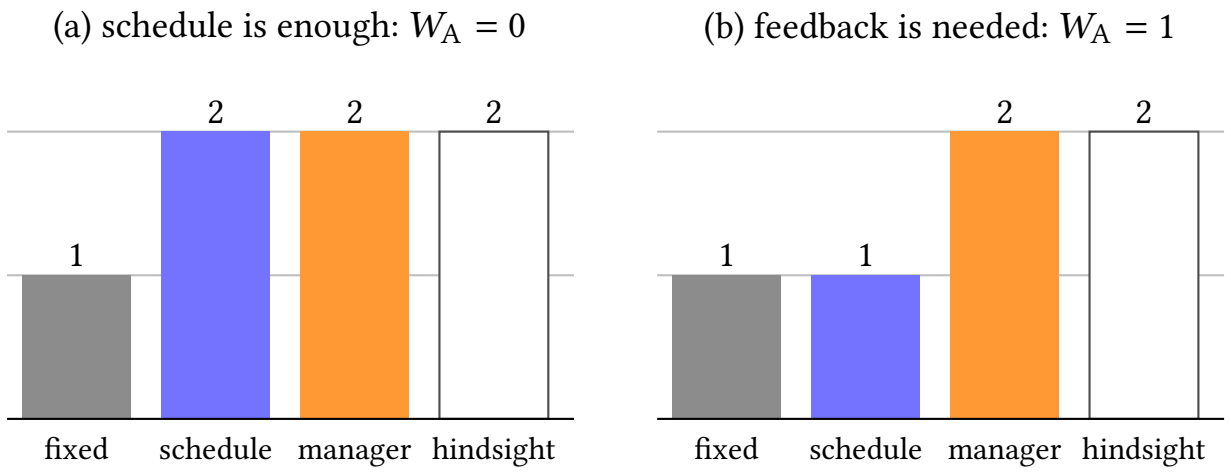
\begin{figure}[t]
\centering\footnotesize
\begin{tikzpicture}[x=1cm,y=0.95cm]
\foreach \dx/\name/\sch/\wa in {0/{(a) schedule is enough}/2/{$\Wa=0$},4.3/{(b) feedback is needed}/1/{$\Wa=1$}} {
  \begin{scope}[xshift=\dx cm]
    \draw[black!25] (0,1) -- (3.75,1) (0,2) -- (3.75,2);
    \fill[black!45] (0.10,0) rectangle +(0.72,1);
    \fill[blue!55] (1.02,0) rectangle +(0.72,\sch);
    \fill[orange!80] (1.94,0) rectangle +(0.72,2);
    \draw[black!70,fill=white] (2.86,0) rectangle +(0.72,2);
    \draw (0,0) -- (3.75,0);
    \foreach \x/\l in {0.46/fixed,1.38/schedule,2.30/manager,3.22/hindsight} \node[font=\scriptsize,anchor=base] at (\x,-0.28) {\l};
    \foreach \x/\v in {0.46/1,1.38/\sch,2.30/2,3.22/2} \node[above,inner sep=1.5pt] at (\x,\v) {\v};
    \node[font=\footnotesize] at (1.87,2.72) {\name: \wa};
  \end{scope}}
\end{tikzpicture}
\Description{Two bar charts. In both problems the best fixed expert earns 1, the tested manager 2 and the hindsight bound 2. In problem a the best schedule earns 2, in problem b it earns 1.}
\caption{Two problems that a study without a schedule cannot tell apart. The best fixed expert, the tested manager and the hindsight bound have the same values in both. In (a) a plan fixed in advance earns everything; in (b) nothing beyond the fixed expert can be had without observing the run. Section~\ref{sec:protocol} gives the two models.}
\label{fig:twomodels}
\end{figure}

Each case lacks a reference. The first needs a \emph{schedule}: what a fixed sequence of the same experts achieves. The second needs the most that any manager could achieve by switching among them at the same times. The purpose of this paper is to supply both references and to test whether conclusions drawn from them are right. Without them a study can go wrong in three ways:
\begin{itemize}\setlength\itemsep{0pt}
\item It credits feedback with a gain that a schedule earns.
\item It blames the manager where no manager could gain anything worthwhile.
\item It takes the \emph{hindsight gap} for a gain that can be had. This gap is what a planner that knows the future gains over the best fixed expert.
\end{itemize}
Figure~\ref{fig:twomodels} shows two problems that look the same until a schedule is added. We ask when a manager of given experts benefits from feedback and which references show it.

The third error can be large. In a standard queueing benchmark, the hindsight gap is \vnum{s2.cc.ratio} times what any manager of its class can gain. Most of the excess comes from separate random numbers per run. With shared ones the gap is still \vnum{cor.cc.W} times what can be gained\added{} (Section~\ref{sec:none}). In language-model routing we could not show a gain for any schedule or tested router. Yet the hindsight gap there reaches \vnum{cor.gap.l3} times the smallest gain that we declared worth having\added.

\begin{figure*}[t]
\includegraphics[width=\textwidth]{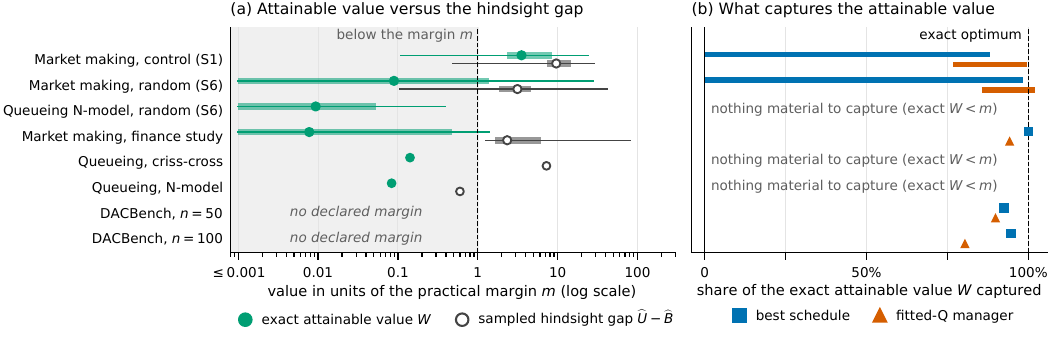}
\Description{Two-panel chart for the eight settings with exact references. Left: on a log scale in units of the practical margin, the exact attainable value (filled) and the sampled hindsight gap (open) for each setting, as medians with interquartile and full ranges for populations; the hindsight gap lies to the right of the attainable value in every row. Right: shares of the exact attainable value captured by the best schedule and by the fitted-Q manager, or a note that nothing material is attainable.}
\caption{\orch{} where exact references exist. (a)~The exact attainable value $\Wall$ (filled) and the sampled hindsight gap $\widehat U-\widehat B$ (open), in units of the margin, on the same configurations (gap not sampled for the random N-model). Populations: median, interquartile range (thick) and range (thin); $\Wall=0$ is drawn at 0.001. The gap bounds $\Wall$ by construction, often loosely. (b)~Shares of $\Wall$ captured by the best schedule (exact) and by the fitted-Q manager (measured): range over the configurations with $\Wall\ge m$ (21 of 24 in S1, \vnum{s6.sub.mat} of the \vnum{s6.sub.n} sampled in S6, 1 of 18 in the finance study). The finance study uses a calibration-selected fixed reference; DACBench has a $k=1$ baseline and no margin declared before its runs; Table~\ref{tab:brackets} uses one set after acceptance. Shares above 1 are sampling error. Supplement~I shows every setting.}
\label{fig:brackets}
\end{figure*}

To avoid these errors we propose \orch{}, an evaluation protocol. You declare the experts, the decision times and the costs. You also declare a \emph{margin}, which is the smallest gain worth having. The protocol then combines three known parts:
\begin{itemize}\setlength\itemsep{0pt}
\item \emph{A schedule} selected without looking at the evaluation outcomes.
\item \emph{A hindsight bound.} It simulates every sequence of experts in full and takes the best one for each run. It must be \emph{dynamically valid}, which ensures that no manager in the class can exceed it (Section~\ref{sec:protocol}).
\item \emph{Managers} tested on fresh seeds.
\end{itemize}
Together these parts show \emph{where} a gain comes from. They separate what a schedule gains from what feedback gains. When the evidence cannot settle a question, the protocol leaves it open (Figure~\ref{fig:brackets}).

Neither a fixed expert nor a hindsight bound can establish the value of feedback (Proposition~\ref{prop:ident}). To see whether the protocol can, we need problems whose true answers are known. We use simulated markets in which the best possible manager can be computed. We froze the rules and ran them on \vnum{s8.n} further configurations. An answer counts as \emph{certified} if confidence bounds support it, and no certified answer was wrong. Feedback was worth at least the margin in \vnum{s8.fb.n} configurations, and \orch{} certified this in \vnum{s8.fb.k}. It excluded such a value in \vnum{ex.nofb.k} of the other \vnum{s8.nofb.n}. The remaining \vnum{ex.C.T2.unres} questions stayed open.

Simpler evaluations would have misled us. Of \vnum{s7.s6.n} random configurations, \vnum{s7.s6.T1.true} offer an opportunity. A gain over the fixed expert would justify a router with feedback in all of these. Yet in \vnum{s7.s6.Aconv.T2.err} of them feedback is worth less than the margin (Section~\ref{sec:validation}).

We also apply the protocol in seven domains. We repeat studies on later weather years, held-out problems and fresh seeds. Finally, we measure how often random configurations offer anything to gain. Before the runs of every study with new outcomes we froze its protocol, seeds and predictions by SHA-256. Where a margin was declared, we froze it too. The hashes are our own records. For the queueing networks we knew the exact values before each freeze. The same holds for the configurations of the control and the frozen test (Section~\ref{sec:validation}).

\paragraph{Contributions.}
\makeatletter\@beginparpenalty=\@M\makeatother %
\begin{enumerate}\setlength\itemsep{0pt}
\item \textbf{A protocol that attributes gains} (Section~\ref{sec:protocol}). It orders four values as a ladder: $\Vbf\le\Vol\le\Vstar\le\Uh$. The steps of the ladder are the value of a schedule, the value of feedback and what nobody can recover. A decision procedure leaves open what the evidence does not identify.
\item \textbf{A test against exact truth} (Section~\ref{sec:validation}). We used \vnum{s1.configs} constructed and \vnum{s6.sub.n} random configurations of simulated market making. \orch{} never falsely claimed a material gain there. It certified every gain of at least twice the margin over the selected expert and schedule. The frozen test gave no wrong answer either.
\item \textbf{Exact structure} (Section~\ref{sec:exact}). We give conditions under which nothing can be gained. With two experts, \vnum{frozen.schedshare}--\vnum{ld.sched}\% of the attainable value needs no feedback. Looking ahead matters almost only with costs.
\item \textbf{Evidence and a checklist} (Sections~\ref{sec:domains}--\ref{sec:discussion}). Seven domains show one of three patterns. In the first there is little to gain. In the second, schedules capture the gain (in buildings, monthly schedules). In the third, no tested manager fully recovers it. Three simple rule-based managers fail transfer tests in buildings\added.
\end{enumerate}

\paragraph{How to read this version.} To evaluate your own router or orchestrator, start with Table~\ref{supp:tab:map}. Then use the checklist and the reporting template in Section~\ref{sec:discussion}. Supplement~\ref{supp:scope} describes the software. To judge whether the rules can be trusted, read Section~\ref{sec:validation}. It also says where we did not test them.

You can follow the paper without the supplements. Supplement~\ref{supp:proofs} proves the propositions and Supplement~\ref{supp:exact} defines the exact models. Supplements~\ref{supp:domains} and~\ref{supp:results} give the setup and the results of each domain. Supplements~\ref{supp:ledger}--\ref{supp:repro} cover the list of experiments, earlier evidence and reproduction. Supplements~\ref{supp:redesign} and~\ref{supp:moved} describe every study and every setting. Supplements~\ref{supp:benchmarks}--\ref{supp:answers} hold further tests and audits.

Some parts of this version were not peer-reviewed. These are Supplements~J--P, the abstract and all text marked \emph{added after acceptance}. A dagger~(\added) marks values and statements that were corrected or added after acceptance (Table~\ref{supp:tab:changed}). The proceedings have a different abstract.

\section{Related Work}
\label{sec:related}

The components of \orch{} are known. We combine them into a procedure that attributes gains and test that procedure against exact optima. This section shows where each component comes from and what earlier evaluations leave out.

\paragraph{Fixed experts and schedules as references.} Algorithm selection~\cite{rice1976algorithm} compares the single best solver with the best solver per instance. SATzilla~\cite{xu2008satzilla} is a well-known selector, and ASlib~\cite{bischl2016aslib} is a library of test problems. Kerschke et al.~\cite{kerschke2019automated} survey the field. Algorithm scheduling learns schedules without feedback and evaluates them on held-out folds~\cite{kadioglu2011algorithm,hoos2015aspeed}. Router benchmarks add mixtures of equal cost and oracles per dataset~\cite{hu2024routerbench,li2026llmrouterbench}. Reinforcement learning uses open-loop baselines, which act without feedback~\cite{raffin2024openloop}.

\paragraph{Bounds on what can be gained.} Our hindsight bound $\Uh$ is the perfect-information relaxation without penalty~\cite{brown2010information,haugh2020information}. We restrict it to expert sequences and evaluate it on complete trajectories. Hindsight planning uses the same idea to choose actions~\cite{chong2000framework,yoon2008probabilistic}. The expected value of perfect information~\cite{avriel1970value} is related as well.

\paragraph{The value of adapting.} Work on adaptivity gaps~\cite{dean2008approximating} uses the best preset schedule as its benchmark, as we do. The nearest precedent of our feedback value is the value of multistage over two-stage stochastic programs. It has been bounded for capacity planning~\cite{huang2009value}. The value of the stochastic solution~\cite{birge1982value} is related, but the expected-value solution behind it need not be the best schedule. Dual control studies when feedback changes a plan's value~\cite{barshalom1974dual}. Prices for observations~\cite{reisinger2025markov,wang2020value} and the value of information~\cite{howard1966information,blackwell1953equivalent} are foundations.

\paragraph{Closest work.} Shihab et al.~\cite{shihab2026opportunity} separate the gains of an outcome oracle, of a router restricted to the available signals and of a learned router. Their inference remains valid after selection. Hu~\cite{hu2026oraclegap} diagnoses the opportunity in a pool of candidates and the fidelity of its signals before investing in collaboration. Both measure opportunity against oracles. \orch{} adds the schedule because attribution needs it. Two problems can agree in their fixed, manager and hindsight values and still differ in feedback value (Proposition~\ref{prop:ident}).

\paragraph{Routing of language models.} Three results from this field bear on our references. Chen~\cite{chen2026routing} shows that what a routing oracle measures under stochastic decoding depends on how runs are coupled. Coupling matters for our bound too. It is valid only if sequences with the same choices so far have met the same events so far (Definition~\ref{def:validity}). What else they share decides how tight it is (Section~\ref{sec:none}). BAAR~\cite{zhang2026baar} tests a prescribed schedule called First-Large. In our study one fixed model outperformed it. Lee~\cite{lee2026routing} finds that one fixed model per task type captures most of a routing gap. In our terms this is a context schedule, which uses only what is known before the run.

Other work reports no such reference. DialRouter~\cite{zhang2026dialrouter} and SeqRoute~\cite{xu2026seqroute} compare sequential routers with single models and other routers, but not with a schedule over turns. Supplement~\ref{supp:published} re-reads such results, and Supplement~\ref{supp:benchmarks} audits public benchmarks (both added after acceptance).

Several studies measure when orchestration helps. Across 21 routing methods, accuracy stays in a narrow range far below the oracle~\cite{lu2026plateau}. Orchestration gains a few percentage points over optimized single calls but uses about two to four times the tokens~\cite{leins2026orchestration}. Whether a larger team of agents helps depends on the task~\cite{kim2025scaling,bertalanic2026decomposition}. New systems go further. FusionRoute~\cite{xiong2026fusionroute} selects an expert for every token, and TROVE~\cite{wang2026trove} edits a planned route while it runs. Hoveyda et al.~\cite{hoveyda2025adaptive} argue for such adaptive orchestration in information access. Our question is a different one: how much of a gain needs feedback at all.

\paragraph{Beyond routing.} Dynamic algorithm configuration is evaluated against static configurations and schedules~\cite{adriaensen2022automated,eimer2021dacbench}. We report which share of the optimum a selected schedule reaches~\cite{biedenkapp2022theory,doerr2020optimal}. A manager of experts also resembles several older mechanisms. Options~\cite{sutton1999between} are policies that run for several steps, and switching between them can carry a cost~\cite{harb2018deliberation}. Other work learns when to switch policies~\cite{comanici2010optimal} or which known policy to reuse~\cite{rosman2016bayesian}. Meta-level control decides when an agent should deliberate~\cite{raja2007framework}. Online learning tracks the best expert as it changes~\cite{herbster1998tracking}.

\paragraph{Evaluation practice.} We evaluate on many fresh seeds and report uncertainty, in line with the advice of Henderson et al.~\cite{henderson2018deep} and Agarwal et al.~\cite{agarwal2021deep}. Benchmarks of off-policy evaluation score estimators against policy values known from simulation~\cite{voloshin2021empirical,fu2021benchmarks}. We score evaluation procedures against exact optima on identical data.

\section{The Orch2Act Protocol}
\label{sec:protocol}

\noindent\textbf{In short.} Run every expert alone and run every schedule. Then test managers on fresh runs. The best expert and the best schedule show what can be had without observing anything. The best sequence for each run in hindsight shows what nobody can exceed. The value of feedback lies between the two. The protocol says ``open'' when the data do not place it.\par\smallskip

\paragraph{Setting.} An environment runs for $T$ steps from an initial state. Part of what happens is random, such as weather, demand, arrivals or mutation noise. This randomness does not depend on the decisions, and a seed $\omega$ stands for one draw of it. The \emph{experts} in a pool $E$ are fixed policies. A \emph{manager} chooses which expert is active. It may switch only at declared decision times, for example three times per day or once per block of iterations. These times are the \emph{cadence class} $\mathcal{C}$. An information contract $I$ states what the manager observes and which signals it may buy.

A \emph{sequence} $\sigma\in\Sigma_{\mathcal{C}}$ assigns an expert to every decision time. Running it on seed $\omega$ gives the return $J(\omega,\sigma)$, net of switching costs. A \emph{schedule} is a sequence fixed in advance. A manager $\pi$ is \emph{causal} if each choice uses only information available under $I$. The sequence $\sigma^\pi(\omega)$ that it follows can therefore differ between seeds. Its value is $V(\pi)=\mathbb{E}_\omega[J(\omega,\sigma^\pi(\omega))]$ minus what it pays for information.

\paragraph{Four reference values.} We compare the best fixed expert $\Vbf$, the best schedule $\Vol$, the best causal manager $\Vstar$ and the hindsight bound $\Uh$. The last picks a sequence knowing $\omega$:
\begin{align*}
\Vbf &= \max_{e\in E}\ \mathbb{E}_\omega\, J(\omega,(e,\dots,e)), &
\Vol &= \max_{\sigma\in\Sigma_{\mathcal{C}}}\ \mathbb{E}_\omega\, J(\omega,\sigma),\\
\Vstar &= \sup_{\pi\ \text{causal}}\ V(\pi), &
\Uh &= \mathbb{E}_\omega \max_{\sigma\in\Sigma_{\mathcal{C}}} J(\omega,\sigma).
\end{align*}
They form a ladder:
\[
\underbrace{\Vbf}_{\text{fixed}}
\xrightarrow{\ \Ws\ }\underbrace{\Vol}_{\text{schedule}}
\xrightarrow{\ \Wa\ }\underbrace{\Vstar}_{\text{causal}}
\xrightarrow{\ U-\Vstar\ }\underbrace{\Uh}_{\text{hindsight}}.
\]
The first step is the \emph{schedule value} $\Ws=\Vol-\Vbf$. The second is the \emph{feedback value} $\Wa=\Vstar-\Vol$, also called adaptive value. The third needs the future. The objective $J$ may be any single number, including a weighting of cost and performance. Each objective has its own ladder.

The first two steps add up to the \emph{attainable value} $\Wall=\Vstar-\Vbf$, also called headroom. It is what the best causal manager gains over the best fixed expert. The \emph{hindsight gap} $\Opp=\Uh-\Vbf$ is what oracle comparisons report. It bounds the attainable value from above. We call a gain \emph{material} if it reaches a margin $m$ declared in advance.

The hindsight bound works in one direction only. If $\Opp<m$, then $\Wall<m$ and nothing material can be gained in the declared class and distribution. A large $\Opp$ alone does not show that a gain can be had. All conclusions concern the declared pool. Bounds estimated from samples need confidence limits.

The best causal value $\Vstar$ is computable only in special cases and always by dynamic programming. We use four such cases:
\begin{itemize}\setlength\itemsep{0pt}
\item the partially observed models of Section~\ref{sec:exact};
\item DACBench on a capped fitness chain (post hoc at $n=50$);
\item market making in its Markov situations;
\item queueing networks with exponential clocks.
\end{itemize}

\paragraph{Information before and during a run\added.} The schedule behind $\Vol$ is the same for all runs. So $\Wa$ includes any gain from information seen before the first decision, such as a task prompt or the month. A \emph{context schedule} maps this information to a whole sequence and needs no feedback during the run. The best one has value $\Vctx$ with $\Vol\le\Vctx\le\Vstar$. Only $\Vstar-\Vctx$ comes from reacting to the run.

Feedback value splits further where we can compute a \emph{myopic} manager, which values information one step ahead. The myopic part is $\max(V_{\mathrm{my}},\Vol)-\Vol$. The \emph{lookahead} part is $\Vstar-\max(V_{\mathrm{my}},\Vol)$.

\paragraph{What a study can measure.} A manager's gain is $G(\pi)=V(\pi)-\Vbf$. Its \emph{recovery} is the share of the attainable value that it gains, $G(\pi)/\Wall$. When $\Vstar$ is unknown we use $G(\pi)/\Opp$ instead. This share is conservative for nonnegative gains and positive denominators because $\Opp\ge\Wall$.

In practice we do not know the best expert and the best schedule either. We select an expert $\hat e$ and a schedule $\hat\sigma$ on calibration data. Their values are $B=V(\hat e)\le\Vbf$ and $S=V(\hat\sigma)\le\Vol$, and $S$ can be below $B$. We write $\widehat B,\widehat S,\widehat U$ for means on held-out data. Where we use folds, these means are cross-fitted. The selection has two consequences:
\begin{itemize}\setlength\itemsep{0pt}
\item Since $U-B\ge\Opp$, a small upper limit on $U-B$ still excludes a material gain.
\item A gain over $B$ is a gain over the \emph{selected} expert. It shows $\Wall\ge m$ only if $B=\Vbf$ is certified.
\end{itemize}
The empirical schedule share is $(\widehat S-\widehat B)/(\widehat R-\widehat B)$. Here $\widehat R$ is the declared reference, which is hindsight or an established optimum. The share estimates the gain of the selected schedule and not $\Ws/\Wall$. For managers, $\widehat V(\pi)$ takes the place of $\widehat S$.

\paragraph{How to compute the hindsight bound.} Hindsight bounds are easy to compute wrongly. A common shortcut takes the best expert segment by segment from separate runs. It ignores that each expert changes the state that the next one faces. The following definition excludes such shortcuts.

\begin{definition}[Dynamically valid hindsight bound]\label{def:validity}
$\Uh$ is \emph{dynamically valid} for $(E,\mathcal{C})$ if every $\sigma\in\Sigma_{\mathcal{C}}$ is evaluated by a complete simulation from the same initial state and seed, and (i)~$J(\omega,\sigma)$ is a deterministic function of $(\omega,\sigma)$; (ii)~on each seed, two sequences that agree up to a decision produce the same states and observations up to that decision\added.
\end{definition}

\noindent These conditions make $\Uh$ a bound for every causal manager that switches among the same experts at the same times. On every seed such a manager follows some $\sigma\in\Sigma_{\mathcal{C}}$. Its return on that seed cannot exceed the hindsight maximum, so $V(\pi)\le\Uh$ whatever it observes. Without~(ii) the maximum can even fall below $\Vstar$ (Supplement~A).

Our simulators satisfy~(ii) because every sequence restarts from the same seed. Events after a different choice may still differ. The bound is usually tighter if they do not. Language-model outputs are generated once and stored, so all conclusions there hold for the stored outputs. We check determinism by simulating again. In building control, finance and queueing we also check \emph{membership}: a manager's return equals the simulated return of its sequence.

\paragraph{What a tested manager shows.} The hindsight bound knows $\omega$ and can lie far above $\Vstar$. It therefore cannot show that a gain can be had. A \emph{witness} can. It is a causal manager whose gain on fresh seeds proves that such a gain exists. We compare managers with the selected expert and schedule and give one of four verdicts (V1 to V4 in the supplements):
\begin{itemize}\setlength\itemsep{0pt}
\item \emph{Material}: simultaneous lower confidence bounds on a manager's gains over both reach $m$\added.
\item \emph{Positive}: the gains are positive but not shown to reach $m$.
\item \emph{Immaterial}: a gain of $m$ is excluded for every tested manager.
\item \emph{Open}: none of these.
\end{itemize}
A gain over the selected schedule proves $\Vstar>\Vol$ only if the best schedule is established. This takes an exact value or a certified upper bound over all schedules. Otherwise feedback value remains unidentified.

What a result means depends on the reference. Our labels use the strongest one available. An exact optimum for the pool comes first. Next comes the value of a planner that is given the hidden state or perfect forecasts (Section~\ref{sec:stress}). The last is $\Uh$. No optimum is needed if the upper confidence limit of the hindsight gap lies below $m$, because nothing material is then attainable.

Where $\Vstar$ is computable, we can also check the verdicts themselves. We score them against $D=\Vstar-\max(V(\hat e),V(\hat\sigma))$. This is the most that \emph{any} manager can gain over the selected expert and schedule. A tested manager gains at most $D$, so \emph{material} is a false claim if $D<m$. If $D\ge m$, such a gain exists. We do not check how much of it the tested manager has. \emph{Power} is the share certified where $D\ge m$ (Section~\ref{sec:validation}).

\begin{table*}[t]
\caption{The four questions and what answers them. $m$: the margin. Q1 to Q4: Figure~\ref{box:protocol}. V1 to V4: \emph{material}, \emph{positive}, \emph{immaterial}, \emph{open}. The rules for schedule value and the paired bound were added after acceptance.}
\label{supp:tab:map}
\centering\small\setlength{\tabcolsep}{4pt}
\begin{tabular*}{\textwidth}{@{\extracolsep{\fill}}P{0.24\textwidth}P{0.24\textwidth}P{0.25\textwidth}P{0.22\textwidth}@{}}
\toprule
Question & ``Yes'' needs & ``No'' needs & What it means for a builder\\
\midrule
Opportunity: can any manager gain $m$ over the best fixed expert ($\Wall\ge m$)? & a manager's lower limits over every fixed expert reach $m$ & Q1: even the hindsight gap over the fixed expert stays below $m$ & no: use the fixed expert\\
\addlinespace
Schedule value: can a plan fixed in advance gain $m$ ($\Ws\ge m$)? & the selected schedule's lower limits over every fixed expert reach $m$ & Q1, or every schedule's upper limit stays below $m$ & yes: a schedule is enough to beat the fixed expert\\
\addlinespace
Feedback value: can a manager gain $m$ over the best schedule ($\Wa\ge m$)? & Q3, as frozen and tested, or the paired bound, as recommended & Q2: the hindsight gap over the schedule stays below $m$ & yes: adapting pays. Test a context schedule before crediting observation of the run\\
\addlinespace
Deployment: does a tested manager gain $m$ over the selected expert and schedule? & Q4, verdict V1 & V3: excluded for the tested managers; Q2: excluded for any manager & yes: deploy it, whatever the source of its gain\\
\bottomrule
\end{tabular*}

\end{table*}

\begin{figure}[t]
\centering\footnotesize
\begin{tikzpicture}[node distance=1.4mm and 1.0mm,
  mbox/.style={draw, rounded corners=1pt, fill=black!5, align=center, inner sep=1.6pt, text width=1.86cm, minimum height=9.4mm},
  q/.style={draw, rounded corners=3.5pt, fill=orange!14, align=center, inner sep=1.6pt, text width=3.42cm, minimum height=6.6mm},
  res/.style={draw, rounded corners=1pt, align=left, inner sep=1.6pt, text width=4.02cm, minimum height=6.6mm, fill=#1},
  arr/.style={-{Stealth[length=1.3mm]}, semithick}, lab/.style={font=\footnotesize, inner sep=0.8pt}]
\node[mbox, text width=8.12cm, minimum height=0pt] (m1) {\textbf{1 Declare and freeze} by SHA-256 before outcomes: experts $E$, cadence class $\mathcal{C}$, information contract, margin $m$, seeds, estimands, predictions};
\node[mbox, below=of m1.south west, anchor=north west] (m2) {\textbf{2 Fixed expert}\\$\hat e$ on selection,\\$\widehat B$ on evaluation};
\node[mbox, right=of m2] (m3) {\textbf{3 Schedule}\\$\hat\sigma$ on selection,\\$\widehat S$ on evaluation};
\node[mbox, right=of m3] (m4) {\textbf{4 Census}\\all $\sigma\in\Sigma_{\mathcal{C}}$,\\valid: $\widehat U$, $\Vol$};
\node[mbox, right=of m4] (m5) {\textbf{5 Managers}\\causal $\pi$ on fresh\\seeds: $V(\pi)$};
\node[q, below=2.4mm of m2.south west, anchor=north west] (q1) {\textbf{Q1} $\mathrm{UCB}(U-B)<m$?};
\node[q, below=2.4mm of q1] (q2) {\textbf{Q2} $\mathrm{UCB}(U-S)<m$?};
\node[q, below=2.4mm of q2] (q3) {\textbf{Q3} $\mathrm{LCB}\,V(\pi)-\mathrm{UCB}\,\Vol\ge m$?};
\node[q, below=2.4mm of q3] (q4) {\textbf{Q4} $\pi$ beats $\hat e$ and $\hat\sigma$ by $m$?};
\node[res=blue!8, right=5.6mm of q1] (o1) {Nothing material to orchestrate:\\deploy the fixed expert $\hat e$};
\node[res=blue!8, right=5.6mm of q2] (o2) {No material feedback value: deploy\\the better of $\hat e$ and $\hat\sigma$};
\node[res=green!12, right=5.6mm of q3] (o3) {Value beyond every schedule: build\\$\pi$ (first test a context schedule$^{\ast}$)};
\node[res=green!12, right=5.6mm of q4] (o4) {Gain over both: deploy $\pi$;\\its source (feedback) stays open};
\node[res=black!6, below=2.4mm of q4.south west, anchor=north west, text width=8.12cm, minimum height=0pt] (o5) {\textbf{Unresolved:} deploy the best certified option; report the bracket $[\max_\pi\mathrm{LCB}\,V(\pi),\,\mathrm{UCB}\,U]$ on $\Vstar$, where $\pi$ includes $\hat e$ and $\hat\sigma$.\\\textbf{6 Validate:} where $\Vstar$ is computable, score every conclusion against it.};
\draw[arr] (m1.south -| m2) -- (m2.north); \draw[arr] (m1.south -| m3) -- (m3.north);
\draw[arr] (m1.south -| m4) -- (m4.north); \draw[arr] (m1.south -| m5) -- (m5.north);
\draw[arr] (m2.south -| q1) -- (q1.north);
\foreach \a/\b in {q1/q2, q2/q3, q3/q4} \draw[arr] (\a) -- node[lab, right=1.2pt, pos=0.45] {no} (\b);
\draw[arr] (q4.south -| q4) -- node[lab, right=1.2pt, pos=0.45] {no} (o5.north -| q4);
\foreach \a/\b in {q1/o1, q2/o2, q3/o3, q4/o4} \draw[arr] (\a) -- node[lab, above] {yes} (\b);
\end{tikzpicture}
\Description{Flowchart of the Orch2Act protocol. A frozen declaration feeds four measurements: a fixed reference, a selected schedule, a hindsight census over every schedule, and managers on fresh seeds. A chain of four questions follows. If the upper bound of the hindsight gap over the fixed expert is below the margin, deploy the fixed expert. Else, if the upper bound of the hindsight gap over the schedule is below the margin, deploy the better of the fixed expert and the schedule. Else, if a manager's lower bound exceeds the upper bound on the best schedule by the margin, value beyond every schedule is certified and the manager is warranted; where information is available before the run, a context schedule is tested first. Else, if a manager beats both the fixed expert and the schedule by the margin, deploy it without attributing its gain to feedback. Otherwise the verdict is unresolved: deploy the best certified option and report the simultaneous confidence bracket on the exact optimum. Where the exact optimum is computable, every conclusion is scored against it.}
\caption{The \orch{} protocol as a decision procedure. UCB, LCB: upper and lower confidence bounds; $B$, $S$, $U$: values of the selected expert, the selected schedule and hindsight; each question has its own 5\% level, corrected for all managers and schedules it compares. Gains are before a manager's own computing cost. ``No'' means not shown, never shown to be false. A paired lower bound of $m$ on a manager's gain over every fixed expert also shows $\Wall\ge m$. Q3 is the rule we froze and tested. For new studies we recommend the paired bound, added after acceptance (Section~\ref{sec:validation}). $^{\ast}$Where information is available before the run, Q3 also counts what it is worth; only a gain over the best context schedule ($\Vstar>\Vctx$) then shows feedback during the run.}
\label{box:protocol}
\end{figure}
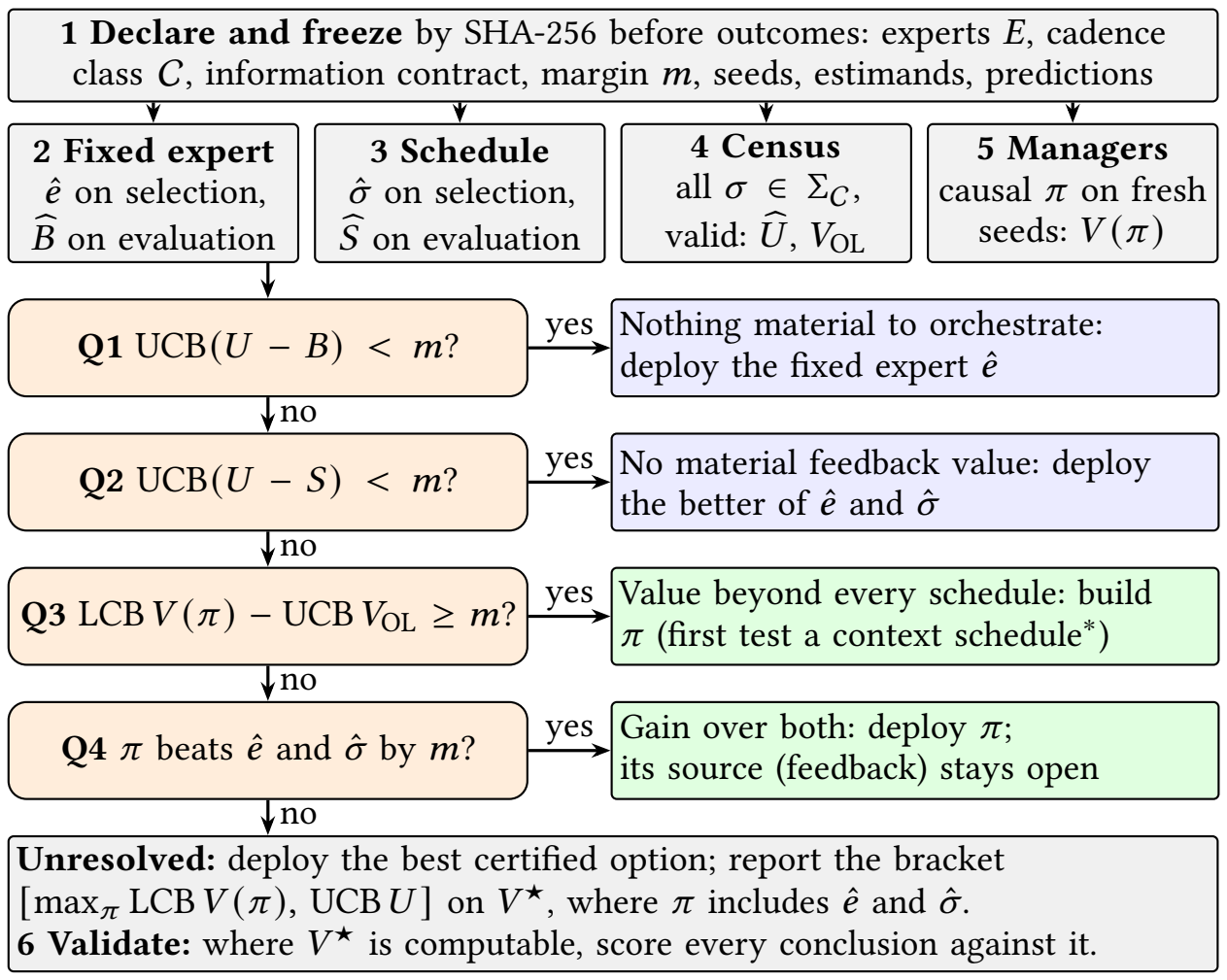

\paragraph{A worked example.} Figure~\ref{box:protocol} shows the protocol as a sequence of questions. Table~\ref{supp:tab:map} shows what answers each of them. As an example we take configuration mm137 of the frozen test (Section~\ref{sec:validation}). It has three quoting experts and six decision blocks. Its managers react to inventory, which no schedule can.
\begin{itemize}\setlength\itemsep{0pt}
\item \emph{Q1 and Q2: is the hindsight gap over the selected expert or schedule below the margin?} Over either it could be as large as \vnum{ex.R}$\,m$, so a material gain is not excluded.
\item \emph{Q3: is feedback value certified?} A manager's lower confidence bound exceeds the upper bound on the best schedule by \vnum{ex.L}$\,m$. This is just short of $m$, so the answer is no.
\item \emph{Q4: does a manager beat the selected expert and schedule by $m$ on fresh seeds?} Yes.
\end{itemize}
The verdict is to deploy the manager and leave the source of its gain open. We use the exact optimum only for scoring, and here it shows what this caution cost. The schedule value is $\Ws=\vnum{ex.WS}\,m$ and the feedback value is $\Wa=\vnum{ex.WA}\,m$.

\paragraph{Two elementary propositions.} The first proposition says that the four values are ordered as a ladder. The second says that feedback value cannot be found without a schedule. Supplement~A proves both. The first is standard and rests on three facts. A larger class of policies cannot do worse. Better information cannot hurt~\cite{blackwell1953equivalent}. Knowing the future bounds every causal policy~\cite{brown2010information}.

\begin{proposition}[Ladder]\label{prop:ladder}
Under dynamic validity, $\Vbf\le\Vol\le\Vstar\le\Uh$, and $G(\pi)\le\Wall\le\Opp$ for every causal $\pi$ in the class. Raising an information price cannot increase $\Wall$, nor can raising a switching price when the best fixed expert is the initial expert; more informative signals cannot decrease it.
\end{proposition}

\begin{proposition}[Partial identification of feedback value]\label{prop:ident}
Under dynamic validity, for causal managers $\pi_1,\dots,\pi_k$ in the class and any schedule $\sigma\in\Sigma_{\mathcal{C}}$, $\max_i V(\pi_i)-\Vol\le\Wa\le\Uh-\Vol\le\Uh-V(\sigma)$. Without a schedule reference, $\Vbf$, $\Uh$ and the managers' values do not identify $\Wa$: for any $\Vbf\le g\le\Uh$ there are two-expert, two-step models with exogenous regimes that share $\Vbf$, $\Uh$ and a causal manager of value $g$, with $\Wa=0$ in one and $\Wa=\Uh-\Vbf$ in the other.
\end{proposition}

\noindent The second part of Proposition~\ref{prop:ident} motivates the protocol. The two problems of Figure~\ref{fig:twomodels} show why it holds.
\begin{itemize}\setlength\itemsep{0pt}
\item \emph{Problem (a).} The experts are those of the introduction, which earn $(1,0)$ and $(0,1)$. A coin is tossed after step~1 and changes nothing. Then $\Vbf=1$ and $\Uh=2$. The schedule earns 2, so there is a manager worth 2 and $\Wa=0$.
\item \emph{Problem (b).} Both experts earn $\tfrac12$ at step~1. Now the coin matters: at step~2 the expert that matches it earns $\tfrac32$ and the other $-\tfrac12$. A manager that follows the coin earns 2. The three values are the same as in (a). But every schedule earns 1, so $\Wa=1$.
\end{itemize}

The first part of Proposition~\ref{prop:ident} brackets feedback value from both sides. Running all schedules and testing a manager on fresh seeds certify the two ends of the bracket. These two bounds give the rules that Section~\ref{sec:validation} tests. Supplement~A proves four further results for finite models with exogenous regimes, which Section~\ref{sec:exact} uses.

\section{Exact Models}
\label{sec:exact}

\noindent\textbf{Answer.} In small models that we can solve exactly, switching often gains nothing. The reasons can mostly be named in advance. Where switching does gain, about a fifth of the gain or less needs no feedback. Planning ahead for information matters only when information or switching costs something.\par\smallskip

\paragraph{The models.} We first apply \orch{} where we can compute every reference exactly. These are finite partially observable Markov decision processes with exogenous regimes, which means that the choices of the manager do not influence the regime. The manager sees a noisy free signal and may buy a better one. Switching has a cost. A chosen expert may have to stay for some time (Supplement~B). We use three sets of parameter settings and call each setting a cell:
\begin{itemize}\setlength\itemsep{0pt}
\item \emph{two experts, frozen:} a preregistered factorial of \vnum{frozen.cells} cells;
\item \emph{two experts, dense:} a grid of \vnum{dense.cells} cells without degenerate ones;
\item \emph{three experts:} a generalist and two specialists with different costs in \vnum{three.cells} cells.
\end{itemize}
Exact Bayesian dynamic programming gives the best manager $\Vstar$. Dynamic programming over sequences gives the best schedule $\Vol$. The hindsight bound $\Uh$ comes from a clairvoyant that knows the regimes in advance.

\paragraph{Why there is often nothing to gain.} In \vnum{frozen.zero} of the \vnum{frozen.cells} frozen cells the attainable value is zero. The propositions of Supplement~A explain all of them. In \vnum{frozen.zero.identical} cells the experts are identical. In \vnum{frozen.zero.unreachable} the run never reaches the regime where the second expert is better. In one, a perfect signal at the same price ties with not buying it. The many zeros therefore reflect the design. The experts do complement each other in \vnum{frozen.reachable} cells, and \vnum{frozen.pos} of these have positive attainable value. In the two larger grids the propositions explain \vnum{zc.proved} of \vnum{zc.zero} zero cells\added. For the others we know the zero only by computation.

\paragraph{Where the gain comes from.} Part of the attainable value needs no feedback. On the dense grid, \vnum{ld.sched}\% of it is schedule value. This share is \vnum{frozen.schedshare}\% in the frozen factorial, which matches the closed form. With three experts it is \vnum{three.share.sched}\%. A comparison with the best fixed expert alone would credit all of this to adaptation.

The rest of the value needs feedback. On the dense grid, a manager that values information one step ahead adds \vnum{ld.myopic}\%. The remaining \vnum{ld.look}\% is lookahead value (Supplement~I). Looking ahead matters almost only with costs. Its share is \vnum{ld.look.costs.min}--\vnum{ld.look.costs.max}\% with costs (\vnum{three.share.look.costs}\% with three experts) and at most \vnum{ld.look.free.max}\% without. The small value without costs is an artifact\added. Our myopic rule ignores free signals that cannot change the next choice, and with free signals and free switching lookahead is worth nothing (Proposition~\ref{supp:prop:separability}).

Finally, we compare how much of this value managers recover. A myopic rule that uses the model's filtered belief recovers \vnum{three.voc.mean}--\vnum{frozen.voc.mean} of it. It does no harm where there is nothing to gain. Learned managers recover less (\vnum{frozen.rf.rec}, \vnum{frozen.q.rec}). Managers that lack the model or ignore prices do harm in cells with nothing to gain (Supplement~I).

\newcommand{\answer}[1]{\noindent\textbf{Answer.} #1\par\smallskip}
\section{Evidence}
\label{sec:domains}

We first check the protocol's answers against known optima (Section~\ref{sec:validation}). We then use it to study switching in seven domains (Sections~\ref{sec:none}--\ref{sec:llm}). Finally, we measure how often there is anything to gain (Section~\ref{sec:prevalence}). Table~\ref{tab:summary} summarizes the domains with repeated decisions. All gains are in multiples of the margin~$m$, the smallest gain that a study declared worth having. Studies are exploratory unless we call them prospective or frozen. Supplement~\ref{supp:domains} describes the setups and Supplement~\ref{supp:results} adds results per domain. Supplement~\ref{supp:moved} holds the full tables, the codes of the studies and the details left out here.

\begin{table*}[t]
\caption{What the protocol says about each domain. Hindsight gap: what knowing the future would add to the best fixed expert. Attainable: what the best manager can add, where it is computable. Schedule: the share of the attainable value, or else of the hindsight gap, that one plan for all runs captures. Last column: can a manager gain at least the margin over every schedule? This column was added after acceptance.}
\label{tab:summary}
\centering\small
\setlength{\tabcolsep}{4pt}
\begin{tabular*}{\textwidth}{@{\extracolsep{\fill}}llllll@{}}
\toprule
Domain & Experts & Hindsight gap & Attainable & Schedule & Feedback value of $m$? \\
\midrule
\multicolumn{6}{@{}l}{\textit{Little to gain by switching (Section~\ref{sec:none})}} \\
Queueing, criss-cross & controllers & \vnum{qgym.margin}$\,m$ & \vnum{s2.cc.Wm}$\,m$ & \vnum{cor.cc.share} & no \\
Queueing, N-model & controllers & $<m$ & \vnum{s2.nm.Wm}$\,m$ & \vnum{cor.nm.share} & no \\
Market making & quoting rules & \vnum{fin.mm.Om.min}--\vnum{cor.mm.max}$\,m$\added & $<m$ in \vnum{fin.mm.none} of \vnum{fin.mm.exactn} & -- & no, where exact \\
Buildings, operating modes & controllers & \vnum{bld.stageD.overmargin}$\,m$ & -- & 0 & no \\
\addlinespace
\multicolumn{6}{@{}l}{\textit{A plan captures most of it (Section~\ref{sec:schedule})}} \\
Inventory, repeated orders & ordering policies & \vnum{invseq.three.margin}$\,m$ & -- & \vnum{invseq.three.share} & no, on these runs \\
Algorithm configuration, $n=50$, 100 & bits to flip & -- & \vnum{da.dacW.50}$\,m$, \vnum{da.dacW.100}$\,m$ & \vnum{cor.d50.sel}\%, \vnum{cor.d100.sel}\%\added & no \\
\addlinespace
\multicolumn{6}{@{}l}{\textit{No single plan is enough (Section~\ref{sec:stress})}} \\
Buildings, setpoints, \vnum{bv.n} climates & setpoints & \vnum{s3.Om.min}--\vnum{s3.Om.max}$\,m$ & -- & 0\added; monthly plan $\le$\vnum{s3.sea.max} & yes in \vnum{bv.fb}, else open \\
\addlinespace
\multicolumn{6}{@{}l}{\textit{Open (Section~\ref{sec:llm})}} \\
Language models & three models & \vnum{cor.gap.l0}--\vnum{cor.gap.l3}$\,m$\added & -- & 0 & open \\
Portfolios & allocation rules & \vnum{fin.pf.Om.min}--\vnum{fin.pf.Om.max}$\,m$ & -- & $\le$\vnum{fin.pf.share.max} & open \\
\bottomrule
\end{tabular*}

\smallskip
\footnotesize\raggedright Buildings, operating modes: a small Tucson office; the same holds in \vnum{bld.G.none} of \vnum{bld.types} building types. Algorithm configuration declared no margin before its runs; we use 5\% of the fixed value, set after acceptance. Inventory: three blocks; the last column holds for the 100 held-out runs. Market making: the gap excludes one configuration whose margin is almost zero. A monthly plan uses the month, which is known before the day starts. In buildings, feedback value includes what the season and the morning's weather are worth (Section~\ref{sec:stress}). Table~\ref{tab:brackets} has every setting with its units, tested managers and type of evidence.
\end{table*}

\subsection{Are the Answers Right?}
\label{sec:validation}
\answer{We froze the rules and ran them on \vnum{s8.n} simulated problems with a known optimum. No certified answer was wrong, though each rule may err in up to 5\% of cases. Of the \vnum{s8.n} questions about feedback, \vnum{ex.C.T2.unres} stayed open. Most of the practical benefit comes from one simple step: adding a selected schedule to the comparison.}

\paragraph{The test bed.} We need problems where the best possible manager is known. Market making in the simulator mbt\_gym~\cite{jerome2023mbtgym} meets this need. A market maker quotes prices, and the best quotes depend only on time and inventory. The best manager can therefore be computed exactly. We use three sets of configurations:
\begin{itemize}\setlength\itemsep{0pt}
\item The \emph{control} has \vnum{s1.configs} configurations built to contain all three cases. In \vnum{s1.none} no manager can gain the margin. In \vnum{s1.sched} a schedule earns at least half of what is attainable. In \vnum{s1.adapt} feedback is needed for more than half.
\item The \emph{random sample} has \vnum{s6.sub.n} configurations drawn at random.
\item The \emph{frozen test} has \vnum{s8.n} further configurations from the same population. We froze the certified rules and six predictions and then ran it with new seeds. We knew the exact values of its configurations. We chose all \vnum{s8.fb.n} with feedback value and the first \vnum{s8.nofb.n} without. All six predictions held.
\end{itemize}
Managers are trained on 4{,}000 trajectories and tested on 5{,}000 fresh ones.

\paragraph{What we compare.} An evaluator can compare a manager with the fixed experts only. The evaluator can also add the schedules, the hindsight bound or both. \orch{} adds both. The same numbers can then be read in two ways. The \emph{usual} reading takes a gain over the reference at hand as the value of adaptation. The \emph{certified} reading concludes only what confidence bounds support and otherwise says ``open''. To certify a gain over every fixed expert it uses an intersection--union test~\cite{berger1982multiparameter}, in the spirit of comparisons with the best~\cite{hsu1984constrained}.

Table~\ref{tab:feedback} scores all eight combinations on the central question, whether feedback is worth at least the margin. Table~\ref{tab:procedures} adds two more questions. The first is whether there is any material opportunity. The second is whether a gain of the margin over the selected expert and schedule exists, scored against $D$ (Section~\ref{sec:protocol}).

\begin{table}[t]
\caption{``Is feedback worth at least the margin?'' Answers that were right, wrong or left open, scored against the exact optimum.}
\label{tab:feedback}
\small
\setlength{\tabcolsep}{3pt}
\begin{tabular*}{\columnwidth}{@{\extracolsep{\fill}}lrrrrrr@{}}\toprule
 & \multicolumn{3}{c}{Random sample (48)} & \multicolumn{3}{c}{Frozen test (96)} \\
\cmidrule(lr){2-4} \cmidrule(l){5-7}
Manager compared with & right & wrong & open & right & wrong & open \\
\midrule
\multicolumn{7}{@{}l}{\textit{Usual reading}} \\
fixed experts & 39 & 9 & 0 & 90 & 5 & 1 \\
+ schedules & 33 & 0 & 15 & 80 & 0 & 16 \\
+ hindsight bound & 39 & 9 & 0 & 90 & 5 & 1 \\
+ both (\orch{}) & 33 & 0 & 15 & 80 & 0 & 16 \\
\midrule
\multicolumn{7}{@{}l}{\textit{Certified reading}} \\
fixed experts & 0 & 0 & 48 & 0 & 0 & 96 \\
+ schedules & 3 & 0 & 45 & 29 & 0 & 67 \\
+ hindsight bound & 5 & 0 & 43 & 7 & 0 & 89 \\
+ both (\orch{}) & 9 & 0 & 39 & 38 & 0 & 58 \\
\bottomrule\end{tabular*}

\smallskip
\footnotesize\raggedright The certified rules were frozen before the frozen test, which contains more problems with feedback value than the population. The usual reading of ``+ schedules'' was added after acceptance.
\end{table}

\paragraph{Without a schedule, evaluations mislead.} In the random sample, switching pays in \vnum{s7.s6.T1.true} configurations. A gain over the fixed expert was read as feedback value in all of them. Yet in \vnum{s7.s6.Aconv.T2.err} of them a schedule earns the gain or all but less than a margin of it. No amount of data repairs this, because the missing schedule is what separates the two cases (Proposition~\ref{prop:ident}). The hindsight gap misleads too. Taking a large gap as opportunity was wrong in \vnum{s7.s6.Bconv.T1.err} of the \vnum{s7.s6.none} configurations that have none.

\paragraph{A selected schedule repairs most of it (added after acceptance).} Once a manager was also compared with the selected schedule, the usual reading was never wrong here. It settled \vnum{cor.us.fb} feedback questions on the random sample and the frozen test. The certified reading settled \vnum{cor.cert.fb}. The schedule thus brings the empirical gain. Certification adds a guarantee in case the selected schedule is a poor one.

Here the selected schedule never was. With 4{,}000 selection seeds it was the best one in \vnum{cor.best.S6} of \vnum{cor.best.S6.n} and \vnum{cor.best.S8} of \vnum{cor.best.S8.n} configurations. In the others it was at most $\vnum{cor.best.max}\,m$ short. Fewer seeds make a poor choice more likely. In other runs with only 30 selection seeds, the usual reading was wrong in \vnum{cor.sel30}\% of audits (Supplement~\ref{supp:threshold}). Our advice is to add a selected schedule to every study. Certify where its choice is uncertain or an error is expensive.

\paragraph{Certified answers were never wrong, but often open.} On the frozen test, \orch{} certified feedback value in \vnum{s8.fb.k} of the \vnum{s8.fb.n} configurations that have it (95\% interval \vnum{cor.pow.lo}--\vnum{cor.pow.hi}\%\added). It excluded such a value in \vnum{ex.nofb.k} of the other \vnum{s8.nofb.n}. The remaining \vnum{ex.C.T2.unres} stayed open. How often a value is certified depends on its size. When feedback was worth at least twice the margin, it was certified in \vnum{s8.fb2.k} of \vnum{s8.fb2.n}. Between one and two margins it was certified in \vnum{ex.fblow.k} of \vnum{ex.fblow.n}.

The rules also certified \vnum{s7b.s1.fb.k} of \vnum{s7b.s1.fb.n} feedback values on the control and \vnum{s7b.s6.fb.k} of \vnum{s7b.s6.fb.n} on the random sample. A weaker claim is that a manager gains the margin over the \emph{selected} expert and schedule. In these two sets it was certified for every such gain of at least $2m$.

\paragraph{When is caution worth its price (added after acceptance)?} An open answer has a price too. On the random sample the usual reading without a schedule is right on \vnum{cor.be.right} feedback questions and wrong on \vnum{cor.be.wrong}. \orch{} is right on \vnum{cor.be.orch} and open on \vnum{cor.be.open}. It is therefore the better choice if an open question costs less than \vnum{cor.be} of a wrong answer. On the frozen test the limit is \vnum{cor.be8}. A constant answer is a further comparison. Feedback value is rare in the random sample, so always answering ``no'' would be right on \vnum{cor.no.S6} of the \vnum{cor.best.S6.n}. In the frozen test it would be right on only \vnum{cor.no.S8} of the \vnum{s8.n}.

\paragraph{Limits of this test.}
\begin{itemize}\setlength\itemsep{0pt}
\item All of it is simulated market making.
\item No error in \vnum{ex.C.T2.res} settled feedback answers still allows an error rate of up to \vnum{cor.err}\%\added\ (95\% bound). For the \vnum{s8.fb.k} ``yes'' answers alone this limit is \vnum{cor.err.yes}\%\added. For the \vnum{ex.nofb.k} ``no'' answers alone it is \vnum{cor.err.no}\%\added.
\item Few configurations lie near the margin, where errors are most likely. The largest value below $m$ is $\vnum{cor.neg.max}\,m$\added. Supplement~\ref{supp:threshold} tests that region.
\item The certified rules were written after we had seen the control and the random sample. Only the frozen test is a test of them.
\item Two rules were corrected after the freeze. No answer became wrong. The corrected rules settle \vnum{cor.dep.res} questions on deployment instead of \vnum{s8.C.T3.res} (Supplement~\ref{supp:redesign}).
\end{itemize}

\paragraph{Added after acceptance, not peer-reviewed.}
\begin{itemize}\setlength\itemsep{0pt}
\item \emph{A stronger rule.} The \emph{paired bound} compares a manager with every schedule on the same seeds and takes the smallest lower confidence bound. The best schedule is among those compared, so this bounds feedback value from below. We compared it with the frozen rule~(Q3) in repeated runs near the margin, with the optimal policy among the managers. It certified a feedback value of $2m$ in \vnum{cor.pair.two}\% of runs and Q3 in \vnum{cor.census.two}\%. At $0.99m$ a ``yes'' is wrong. The paired bound gave one in \vnum{cor.pair.err}\% of runs and Q3 in \vnum{cor.census.err}\%.
\item \emph{The same rule on new problems.} We fixed rules and predictions and then drew \vnum{cor.new.n} new random configurations. The paired bound certified \vnum{cor.new.paired} of the \vnum{cor.new.fb} feedback values and Q3 \vnum{cor.new.census}. The paired bound also certified one value of $\vnum{cor.new.worst}\,m$ by mistake, Q3 none. We recommend the paired bound for new studies.
\item \emph{A rule for schedule value.} On the random sample it certified a schedule value of at least $m$ in \vnum{cor.ws.S6.yes} of \vnum{cor.ws.S6.yes.n} configurations and excluded it in \vnum{cor.ws.S6.no} of \vnum{cor.ws.S6.no.n}. On the frozen test the counts are \vnum{cor.ws.S8.yes} of \vnum{cor.ws.S8.yes.n} and \vnum{cor.ws.S8.no} of \vnum{cor.ws.S8.no.n}. It was never wrong.
\item \emph{Other problems.} On 500 random inventory problems the frozen rules gave no wrong answer. They certified feedback value in 18 of the 54 that have it. Of those at $2m$ or more they certified 72\%, where we had predicted 75\%. They gave no wrong answer either on 150 audits of algorithm-configuration and queueing problems with known optima. No problem there has a feedback value of the 5\% margin (Supplement~\ref{supp:scale}).
\end{itemize}

\subsection{Little to Gain by Switching}
\label{sec:none}
\answer{No manager can gain the margin in two queueing networks, most market-making settings and the operating modes of most buildings. In queueing and market making a large hindsight gap suggested otherwise.}

\paragraph{Queueing.} QGym's criss-cross network~\cite{chen2024qgym} is a test bed for learned queueing control~\cite{dai2022queueing}. A manager switches among c$\mu$-type~\cite{vanmieghem1995dynamic} and MaxPressure~\cite{dai2005maximum} controllers in three blocks. The hindsight gap is \vnum{qgym.margin} times the margin, which looks like an opportunity. Yet no manager that we tested beat the fixed controller. The sampled runs cannot tell whether the managers were poor or there was nothing to gain.

The exact optimum can. Controllers act on queue lengths and all clocks are exponential, so dynamic programming gives the best manager. It gains \vnum{s2.cc.W} per episode, which is \vnum{s2.cc.Wm} of the margin. The hindsight gap was \vnum{s2.cc.ratio} times as large. There was nothing material to gain.

Most of that gap is luck, because the simulator draws other random events for each controller. If all controllers face the same events, the gap falls to $\vnum{cor.cc.m}\,m$. In our simulator this is still \vnum{cor.cc.W} times the attainable value, which is \vnum{cor.cc.Wsim} there (Supplement~\ref{supp:redesign}). Yet the bound alone then excludes a material gain (\emph{added after acceptance}). Studies that report a hindsight gap should therefore use shared random events where they can. The N-model network agrees with this picture. Its best manager gains \vnum{s2.nm.Wm}$\,m$.

\label{sec:finance}\paragraph{Market making.} This study is separate from the control of Section~\ref{sec:validation}. A manager switches among three published quoting rules~\cite{avellaneda2008high,cartea2015algorithmic} in eight market situations. The hindsight gap exceeds the margin in all \vnum{fin.mm.configs} configurations. The optimum is computable in \vnum{fin.mm.exactn} of them. There the attainable value is below the margin in \vnum{fin.mm.none}.

\paragraph{Buildings, operating modes.} SustainGym~\cite{yeh2023sustaingym} simulates heating and cooling. A manager chooses three times a day among a comfort, a balanced and an efficient controller. In a small Tucson office even perfect foresight gains only \vnum{bld.stageD.overmargin} of the margin. So no manager can gain the margin (Proposition~\ref{prop:ladder}). The same holds in \vnum{bld.G.none} of \vnum{bld.types} building types.

\subsection{A Plan Captures Most of It}
\label{sec:schedule}
\answer{A plan is anything fixed before the run. In inventory and algorithm configuration, a schedule earns about nine tenths or more of what any manager could. In buildings with seasonal climates, one schedule per month earns half to three quarters of the hindsight gap.}

\paragraph{Inventory.} A manager switches among three ordering policies in the multi-echelon inventory environment of an earlier study~\cite{barati2026invmgmt}. It builds on OR-Gym~\cite{hubbs2020orgym,perez2021algorithmic}. Learned controllers have been compared with heuristics in such problems~\cite{gijsbrechts2022inventory}. We selected a schedule on 200 calibration seeds. It orders lean early and conservatively later and gains \vnum{invseq.three.margin} times the margin over the best fixed policy. On all 100 held-out episodes no other sequence does better. So no manager of this class can improve on it there. Beyond these episodes, up to 3\% of runs could still reward another sequence (95\% bound\added).

\paragraph{Algorithm configuration.} DACBench's Theory benchmark~\cite{eimer2021dacbench,biedenkapp2022theory} chooses how many bits a randomized local search flips at four points of the run. The best choice depends on the current fitness~\cite{doerr2020optimal}, so one expects feedback to matter. The selected schedule nevertheless captures \vnum{cor.d50.sel}\% of the exact attainable value at $n=50$ and \vnum{cor.d100.sel}\% at $n=100$\added. A learned manager reaches \vnum{cor.d50.fq}\% (95\% interval \vnum{cor.d50.fq.lo}--\vnum{cor.d50.fq.hi}\%) and \vnum{cor.d100.fq}\% (\vnum{cor.d100.fq.lo}--\vnum{cor.d100.fq.hi}\%)\added. At $n=100$ this is significantly less than the schedule\added. The use of the exact optimum at $n=50$ is post hoc.

\paragraph{Buildings, setpoints, seasonal climates.} The experts are fixed setpoints of 21, 22 and 23\,$^\circ$C. A run is one day. No single schedule for the whole year gains more than \vnum{cor.year.max}\% of the hindsight gap in any climate\added. One schedule for each month does. This \emph{monthly plan} captures \vnum{bld.T.cal.seasonal.min}--\vnum{bld.T.cal.seasonal.max} of the gap in the four climates with strong seasonal cooling and less with stricter cross-validation. It needs the date but no observation of the building, so it is a context schedule. Studies should therefore also report a plan that uses what is known before the run.

\subsection{No Single Plan Is Enough: Buildings in Other Climates and Years}
\label{sec:stress}
\answer{In \vnum{bv.fb} of \vnum{bv.n} climates, a manager gains at least the margin over every schedule that is the same for all days\added. Managers that react also beat a monthly plan in most climates on past and on later weather. Where the climate is not seasonal they recover about 60\% of the hindsight gap. A monthly plan recovers less than 40\% there.}

\paragraph{Typical weather.} In the other climates a monthly plan captures at most \vnum{bld.T.cal.other.max} of the gap. We therefore trained stronger managers and froze each before its outcomes. The first is fitted-Q, a tree-based batch reinforcement learning method~\cite{ernst2005tree}. It beats the monthly plan in \vnum{st.A.beatcal} of 15 climates. The second is a recurrent policy trained with PPO~\cite{schulman2017proximal}. It beats the monthly plan in \vnum{st.D.beatcal}. The gap is at least $2m$ in \vnum{st.material.n} non-seasonal climates. There fitted-Q recovers \vnum{st.A.mat} of it and the monthly plan \vnum{st.cal.mat} (weighted by the gap, post hoc).

\paragraph{Later weather, a prospective test.} The next question is whether this holds in years that the managers have not seen. We selected every schedule and trained every manager on the weather of 2015--2018. We then evaluated them on 2019--2022 in \vnum{s3.climates} climates. The gap stays material everywhere. Fitted-Q beats the monthly plan in \vnum{s3.fq.holm} of \vnum{s3.climates} climates (Holm-corrected). The gap is at least $2m$ in \vnum{s3.nonseas.n} non-seasonal climates. There fitted-Q recovers \vnum{s3.ow.fq} of it and the monthly plan \vnum{s3.ow.cal}.

In the seasonal climates the monthly plan captures \vnum{s3.sea.min}--\vnum{s3.sea.max} of the gap. Even there fitted-Q gains \vnum{cor.ac.fq.min}--\vnum{cor.ac.fq.max} margins more\added. A high share for a plan does not mean that feedback adds little.

\paragraph{What this shows about feedback (added after acceptance).} A day has 27 possible schedules. By the paired bound, fitted-Q gains the margin over each of them in \vnum{bv.fb} of \vnum{bv.n} climates. This certifies feedback value there. Part of that value is only the season and the morning, which are known before the first decision. A gain of the margin over \emph{every} monthly plan is certified in \vnum{bv.cal} climates. A selector that sees only the morning reaches \vnum{bv.share.min}--\vnum{bv.share.max}\% of the gain over the best setpoint. How much needs observations during the day is not certified (Supplement~\ref{supp:answers}).

\paragraph{Knowing where to switch is not enough.} A map frozen from the exact models of Section~\ref{sec:exact} flags days on which switching should pay. Those days have \vnum{bld.pm.ratio.min}--\vnum{bld.pm.ratio.max} times more switching value in all \vnum{bld.pm.climates} climates. The map also predicts little value on the other days, and this held in \vnum{bld.pm.p3} climates. We separately tested three simple managers that were designed without the map\added. All failed their transfer tests. Two temperature rules lost value. A day-ahead selector matched the monthly plan only where that gained nothing.

\subsection{Open: Language Models and Portfolios}
\label{sec:llm}
\answer{Perfect foresight would gain up to \vnum{cor.gap.l3} margins\added{} from switching among three language models. Yet no schedule and no manager that we tested gains anything. Whether a better manager could is open.}

\paragraph{Setup.} Three Qwen2.5-Instruct models~\cite{qwen2025qwen25} with 0.5B, 1.5B and 3B parameters solve GSM8K problems~\cite{cobbe2021training} in three segments. A manager chooses which model writes each segment. The outcome is correctness minus $\lambda$ times a token cost proportional to model size, with $\lambda\in\{0,1,3\}$. We test six ways to choose: the selected schedule, BAAR's First-Large schedule~\cite{zhang2026baar}, a confidence cascade, fitted-Q, fitted-Q anchored to the schedule, and PPO. They are trained on 800 problems and tested on 600.

\paragraph{Result.} The hindsight gap is \vnum{cor.gap.l0}, \vnum{cor.gap.l1} and \vnum{cor.gap.l3} margins at $\lambda=0$, 1 and 3\added. The selected schedule captures none of it because it never switches and uses one model throughout. For some other schedule, a gain of up to \vnum{cor.llm.up3} margins is not excluded on the test problems\added. No manager gains. For every one of them a gain of the margin is excluded.

The learned managers even lose, fitted-Q by \vnum{cor.llm.fq.min}--\vnum{cor.llm.fq.max} margins\added. Part of the loss may be a shift between the splits. The 3B model solves \vnum{cor.llm.train}\% of training and \vnum{cor.llm.test}\% of test problems\added. Without a shift most lose less than one margin and still none gains (added after acceptance; Supplement~\ref{supp:redesign}).

\paragraph{Why the gap is so large.} Most of it comes from knowing in advance which model will solve each problem. The rest comes from switching within one. We had predicted a gap of at least five margins at its lower confidence limit, a gain from a schedule and an established manager. These predictions failed. All results are conditional on one stored set of generations. When we regenerated \vnum{s5.det.all} of them, \vnum{s5.det.diff} differed.

\paragraph{Portfolios.} The second open domain is a monthly choice among five allocation rules on US returns~\cite{french2026datalibrary}. The confidence bounds are too wide to settle it.

\subsection{How Often Is There Anything to Gain?}
\label{sec:prevalence}
\answer{Rarely, in the two populations that we could compute exactly. In random market making, about three of four configurations offer nothing material. Feedback is worth at least the margin in \vnum{s6.mm.amat}\%.}

We chose the domains above, so they do not show how common each pattern is. We therefore drew 400 market-making configurations at random and computed their exact values (Supplement~\ref{supp:redesign}). In \vnum{s6.mm.none}\% no manager can gain the margin (95\% interval \vnum{cor.none.lo}--\vnum{cor.none.hi}\%). In another \vnum{s6.mm.sched}\% there is a material gain and a schedule earns at least half of it. In the last \vnum{s6.mm.adapt}\% it earns less.

Random queueing networks offer even less. Of \vnum{s6.nm.n} random N-model networks, none offers a material gain (lower bound \vnum{s6.nm.none.lo}\%). We defined both populations ourselves. They say nothing about how often routing or agent systems in use have something to gain.

\section{Discussion and Limitations}
\label{sec:discussion}

\paragraph{A reporting checklist.} We suggest that studies of routers and orchestrators do the following:
\begin{enumerate}\setlength\itemsep{0pt}
\item Report a schedule selected without evaluation data next to the fixed expert. Say which optima are established and what context only managers see before the first decision.
\item State the class of the hindsight bound and the checks of its dynamic validity.
\item Report gains over the fixed expert and the schedule on fresh seeds. Keep them separate from optimal feedback value.
\item Use family-wise control for ``beats'' and simultaneous bounds for ``no material gain''.
\item Score verdicts against exact optima where these are computable.
\item Report how common a pattern is only for declared populations. Report material opportunity before any transfer test.
\end{enumerate}

\paragraph{A reporting template\added.} The following sentences state everything that the four questions need.
\begin{quote}
Before evaluation we declared the experts~$E$, the decision times~$\mathcal{C}$ and the margin~$m$. The manager gains $x$ (95\% interval) over the best fixed expert and $y$ (95\% interval) over the schedule selected on separate data. Over every schedule at once, its gain is at least $v$ (95\% lower limit). With hindsight, any manager of these experts could gain at most $z$ over the selected schedule (95\% upper limit). So feedback value is certified / excluded / open at the margin~$m$. What managers know before the first decision is $c$. A context schedule that uses only $c$ gains $w$.
\end{quote}
If no schedule was run, the sentence on feedback value should say that it was not identified.

\paragraph{Agent orchestration.} A coordinating agent often delegates to expert agents. The protocol then measures what delegation with feedback adds over a fixed plan. Language-model routers, multi-agent workflows and tool selection have this form. We tested the first on one task. In a further study, three specialized models take turns on a problem with a tool (added after acceptance; Supplement~\ref{supp:agent}). The audit certified feedback value under a limit of 320 tokens. Under twice that limit a fixed plan was as good, and the audit no longer certified it.

\paragraph{When the protocol is practical.} The cost depends on how many sequences must be run.
\begin{itemize}\setlength\itemsep{0pt}
\item \emph{At any scale,} the protocol measures gains over the selected fixed expert and schedule. This takes one evaluation run per candidate.
\item \emph{When all $K^b$ sequences of $K$ experts and $b$ decisions can be replayed on every seed,} it also settles feedback value. On four CPU cores this took about \vnum{s6.cost.b3.s}\,s per configuration at 27 sequences and \vnum{s6.cost.b6.min} minutes at 729.
\item \emph{Beyond that,} feedback value stays open unless a bound comes from elsewhere. Ten agents and a hundred decisions are an example. Dynamic programming on a model can bound the best schedule or the adaptive optimum. Penalized relaxations~\cite{brown2010information} and grouped seeds~\cite{mak1999monte} are candidates that we test in Supplements~\ref{supp:threshold} and~\ref{supp:scale}.
\end{itemize}
\emph{Added after acceptance:} two special cases need less. If choices do not change later rewards, feedback value can be certified with up to ten experts and a hundred decisions (Supplement~\ref{supp:scale}). Where the simulator is known, the hindsight bound can be tightened (Supplement~\ref{supp:threshold}).

\paragraph{Limitations.}
\begin{itemize}\setlength\itemsep{0pt}
\item The evidence holds for its pools, decision times and margins. We constructed the market-making populations and the pool of building setpoints. The language-model study uses three small Qwen models on one reasoning task.
\item We wrote the certified rules after seeing the first results. Once frozen, they were tested in one simulator family. After acceptance we tested them in a second family and on two published benchmarks with known optima (Supplement~\ref{supp:scale}). The comparison on the control (S1) is retrospective.
\item The propositions on structure assume exogenous regimes. The protocol does not.
\item The gains do not deduct the manager's own computation and latency.
\end{itemize}

\section{Conclusion}
\label{sec:conclusion}
A gain over the best fixed expert shows that orchestration helps. It does not show that feedback does. A hindsight gap shows what knowing the future would earn. It does not show what a manager can earn. A selected schedule and a dynamically valid hindsight bound tell these cases apart.

We scored the protocol against exact truth on market-making configurations that we constructed. It made no wrong claim there and identified feedback value without using the exact optima. The price is that many cases stayed open. In random populations most configurations offered nothing material to orchestrate. We therefore recommend evaluating orchestration against schedules and attainable-value bounds and not against fixed experts alone.

\label{p3:maintext:end}
\paragraph{Reproducibility.} This extended version of the paper in the Findings of AAMAS 2027 contains Supplements~A--P as appendices. Supplements~J--P were added after acceptance. The open artifact~\cite{barati2026artifact} holds code, frozen protocols, seeds and summaries, and rebuilds every number and figure from the stored summaries. This checks the path from summaries to paper. It does not rerun the experiments, for which some raw outputs are too large to include (Supplement~\ref{supp:repro}). The rules of Section~\ref{sec:validation} are implemented in the Python package \texttt{orch2act} (\url{https://pypi.org/project/orch2act/}; source at \url{\codeurl}), which also serves to re-audit published results (Supplement~\ref{supp:scope}).

\paragraph{Ethics and societal impact.} All experiments use public simulators and public or synthetic data, without human subjects or personal data; the protocol aims to curb overclaiming of adaptive value.

\label{p3:disclosure:end}
\label{p3:references:begin}
\renewcommand{\bibfont}{\bibliofont\fontsize{7}{7.7}\selectfont} %
\bibliographystyle{ACM-Reference-Format}
\bibliography{references}
\clearpage
\onecolumn
\newgeometry{left=72pt,right=72pt,top=81pt,bottom=72pt,headheight=13pt,headsep=14pt}
\setlength{\headwidth}{\textwidth}
\supplementlayout
\section*{Guide to the Supplements}
You need none of these supplements to follow the paper. Supplements~A--I accompanied the reviewed paper and were revised since; Supplement~\ref{supp:corrections} lists the corrections. Supplements~J--P were added after acceptance and were not peer-reviewed. The main text of this version quotes results from L, M and P in Section~\ref{sec:domains} and from L, M and N in Section~\ref{sec:discussion}, and Section~\ref{sec:related} points to K and O. Each place is marked as added after acceptance. Section~\ref{sec:intro} and the note on reproducibility refer to J for the software. The advice to use the paired bound in new studies rests on L and M; no other conclusion of the main text rests on J--P.

\begin{center}\tabnormal
\begin{tabular*}{\textwidth}{@{\extracolsep{\fill}}llP{8.6cm}r@{}}
\toprule
 & Supplement & What it holds & Page \\
\midrule
\ref{supp:proofs} & Formal model and proofs & Every proposition of Sections~3 and~4, with its conditions & \pageref{supp:proofs} \\
\ref{supp:exact} & Exact models & Definitions and solution of the finite models & \pageref{supp:exact} \\
\ref{supp:domains} & Domains and protocols & Setups, experts, margins and managers & \pageref{supp:domains} \\
\ref{supp:results} & Results per study & Results per domain behind Section~5 & \pageref{supp:results} \\
\ref{supp:ledger} & Experiment ledger & Where to find the list of every experiment & \pageref{supp:ledger} \\
\ref{supp:history} & Earlier evidence & What earlier stages of the project found & \pageref{supp:history} \\
\ref{supp:repro} & Reproducibility & What the archive holds and how to use it & \pageref{supp:repro} \\
\ref{supp:redesign} & Studies S1--S8 & What each study did, which predictions failed, the certified rules, numbers changed since submission & \pageref{supp:redesign} \\
\ref{supp:moved} & Further tables & All settings in one table, exact models, intervals & \pageref{supp:moved} \\
\midrule
\multicolumn{4}{@{}l}{\textit{Added after acceptance}}\\
\ref{supp:scope} & Using \orch{} & How to audit your own or published results with the package, and in which areas & \pageref{supp:scope} \\
\ref{supp:benchmarks} & Public benchmarks & Audits of solvers, language-model routing, forecasting and tabular learning & \pageref{supp:benchmarks} \\
\ref{supp:scale} & Scale and transfer & Up to ten experts and a hundred decisions; 500 inventory problems; two published benchmarks with known optima; cost & \pageref{supp:scale} \\
\ref{supp:threshold} & Near the margin & Error rates where errors are most likely, few selection seeds, the paired bound and its test & \pageref{supp:threshold} \\
\ref{supp:agent} & A tool-using agent & Three specialized language models that take turns, with a tool & \pageref{supp:agent} \\
\ref{supp:published} & Published results re-read & What published gains owe to a plan and what to feedback & \pageref{supp:published} \\
\ref{supp:answers} & Answers per domain & All four questions in every domain; feedback value certified in buildings & \pageref{supp:answers} \\
\bottomrule
\end{tabular*}
\end{center}

\appendix
\FloatBarrier
\section{Formal Model and Proofs}
\label{supp:proofs}

\subsection{Finite models with exogenous regimes}

A model is a tuple $\mathcal{M}=(Z,P,\mu_0,E,r,K_0,\mathcal{Q},C,\mathcal{D},T,e_{\mathrm{init}})$ of finite objects.

\begin{itemize}
\item \textbf{Regimes.} $z_0\sim\mu_0$ and $z_{t+1}\sim P(\cdot\mid z_t)$, independent of the manager's actions (exogeneity).
\item \textbf{Experts and rewards.} The active expert $e\in E$ earns expected reward $r(z,e)$ in regime $z$.
\item \textbf{Free observations.} $o_t\sim K_0(\cdot\mid z_t)$, conditionally independent given the regime.
\item \textbf{Queries.} Each $q\in\mathcal{Q}$ costs $c_q\ge0$ and reveals $y\sim K_q(\cdot\mid z_t)$, at most once per query and step.
\item \textbf{Switching and commitment.} Changing from $e$ to $e'$ costs $C(e,e')\ge0$, with $C(e,e)=0$. The active expert can be changed only at epochs fixed by chosen durations $d\in\mathcal{D}$ (clipped at $T$).
\item \textbf{Contract.} $\mathcal{F}^I_t$ is generated by the free observations, revealed query outcomes, own actions and internal randomness up to $t$; $\Pi_I$ is the set of policies adapted to $\mathcal{F}^I$ that respect $\mathcal{D}$.
\item \textbf{Value.} $V(\pi)=\mathbb{E}\big[\sum_{t<T} r(z_t,e_t)-\sum_{t<T} C(e_{t-1},e_t)-\sum_q c_q N_q\big]$, with $e_{-1}=e_{\mathrm{init}}$ and $N_q$ the number of times $q$ is bought.
\end{itemize}

With $m_t(e)=\sum_z(\mu_0P^t)(z)\,r(z,e)$ the expected reward of $e$ at step $t$ under the prior regime path, the references of Section~\mainref{sec:protocol} are
\begin{align*}
\Vbf&=\max_{e}\Big[\sum_t m_t(e)-C(e_{\mathrm{init}},e)\Big], &
\Vol&=\max_{(e_t)\ \mathcal{D}\text{-feasible}}\Big[\sum_t m_t(e_t)-\sum_t C(e_{t-1},e_t)\Big],\\
\Vstar&=\sup_{\pi\in\Pi_I}V(\pi), &
\Uh&=V_{\mathrm{clair}}=\mathbb{E}\Big[\max_{(e_t)}\sum_t\big(r(z_t,e_t)-C(e_{t-1},e_t)\big)\Big].
\end{align*}
$\Vol$ is computed by dynamic programming over deterministic sequences in $O(T|E|^2|\mathcal{D}|)$ and $\Vstar$ by dynamic programming over beliefs. Two further relaxations are used below: $V^\star_{I^+}$ for a contract $I^+$ whose signals are Blackwell more informative than those of $I$, and $V_{\mathrm{MDP}}$, in which $z_t$ is observed for free. The structural opportunity $H_{\mathrm{struct}}$ is $V_{\mathrm{clair}}-\Vbf$ with all costs set to zero.

\subsection{Propositions and proofs}
Proposition~\mainref{prop:ladder} is stated in Section~\mainref{sec:protocol}; the four structural propositions for finite models with exogenous regimes (expert $e$ earns expected reward $r(z,e)$ in regime $z$) are stated here.

\paragraph{Proposition~\mainref{prop:ladder} (Ladder).}
Constant sequences are predetermined schedules, and schedules are causal managers that ignore their observations, so $\Vbf\le\Vol\le\Vstar$. A schedule is a context schedule that ignores the context, and a context schedule is a causal manager that decides everything at the start, so $\Vol\le\Vctx\le\Vstar$. For $\Vstar\le\Uh$: in a simulated domain with a dynamically valid bound, a causal manager that switches among the same experts at the same epochs realizes on every seed $\omega$ some $\sigma\in\Sigma_{\mathcal{C}}$, with return $J(\omega,\sigma)\le\max_{\sigma'}J(\omega,\sigma')$; taking expectations and subtracting non-negative information costs gives $V(\pi)\le\Uh$. \arxivonly{This uses condition~(ii) of Definition~\ref{def:validity}: the states and observations on which the manager based its choices are those of the simulated sequence it realizes. Without it the bound can fail. Let a fair coin be shown after step~1, and let one expert earn 1 at step~2 on heads and the other on tails. Suppose the expert is chosen only at step~2. The best manager earns 1. If every sequence is simulated with its own coin, the maximum over the two choices is 1 only if at least one of two independent coins favors its sequence, so its mean is $\tfrac34$. }In the finite models, the clairvoyant manager knows the whole regime path and can therefore reproduce any causal policy's expert sequence, so $\Vstar\le V_{\mathrm{clair}}$. Hence $G(\pi)=V(\pi)-\Vbf\le\Vstar-\Vbf=\Wall\le\Uh-\Vbf=\Opp$. Fixed experts buy no information, so $\Vbf$ does not depend on information prices or signal quality; it does not depend on switching prices either when the best fixed expert is $e_{\mathrm{init}}$. Meanwhile $\Vstar$ is non-increasing in every price, and non-decreasing in signal informativeness because a manager with more informative signals can garble them with internal randomization to simulate less informative ones~\cite{blackwell1953equivalent}, and randomization does not raise finite-horizon optimal values. The monotonicity statements follow. \hfill$\square$

\noindent\emph{Remark.} When the best fixed expert differs from $e_{\mathrm{init}}$, raising a switching price lowers $\Vbf$ by the full increase, while a manager that switches rarely loses less, so $\Wall$ can rise. This is why the condition is needed.

\begin{proposition}[Reachable dominance]\label{supp:prop:dominance}
If one expert is optimal in every regime reachable before $T$ and is the initial expert, then $\Wall=0$ for every information contract, price and commitment rule, and no manager has positive gain. Conversely, with per-step decisions ($1\in\mathcal{D}$), structural opportunity (all costs zero, regimes observed) is positive whenever no expert is optimal in every reachable regime.
\end{proposition}
\noindent\emph{Proof.} Let $\mathcal{R}=\{z:\Pr(z_t=z)>0\text{ for some }t<T\}$. If $e^\star=e_{\mathrm{init}}$ satisfies $r(z,e^\star)\ge r(z,e)$ for all $z\in\mathcal{R}$ and all $e$, then each step's reward is at most that of $e^\star$, and costs are non-negative. So along every regime path any manager's net reward is at most $\sum_t r(z_t,e^\star)$, the net reward of never leaving $e^\star$. Taking expectations, $V(\pi)\le V(e^\star)\le\Vbf$ for every $\pi$, under any contract, prices and commitment rule. Hence $\Wall=0$ and $G(\pi)\le0$. Conversely, if no expert is optimal on all of $\mathcal{R}$, then for the best fixed expert $e_{\mathrm{BF}}$ there is a reachable pair $(t,z)$ and an expert $e'$ with $r(z,e')>r(z,e_{\mathrm{BF}})$. Let all costs be zero and decisions be per step. The clairvoyant manager that plays the best expert of each step gains strictly on that event, which has positive probability, and never loses. So $H_{\mathrm{struct}}>0$. Per-step decisions are needed: under longer commitments, the gain at $(t,z)$ can be offset by losses at the other steps of the same commitment. \hfill$\square$

\begin{proposition}[Schedule value]\label{supp:prop:schedule}
With no switching costs and per-step decisions,
\[\Ws=\sum_t\max_e m_t(e)-\max_e\sum_t m_t(e),\]
where $m_t(e)$ is the expected reward of expert $e$ at step $t$ under the prior regime path. $\Ws>0$ requires the identity of the best expert in expectation to change over time.
\end{proposition}
\noindent\emph{Proof.} With $C\equiv0$ and per-step decisions, a deterministic sequence earns $\sum_t m_t(e_t)$, which is maximized term by term, so $\Vol=\sum_t\max_e m_t(e)$, while $\Vbf=\max_e\sum_t m_t(e)$. If a single expert maximizes $m_t(\cdot)$ at every $t$, the two coincide and $\Ws=0$. \hfill$\square$

\noindent For two regimes with symmetric rewards $1$ and $1-\rho$, $z_0=0$, and $\eta=1-\lambda_b-\lambda_r\ge0$, the probability of the second regime is $p_t=\bar p\,(1-\eta^t)$ with $\bar p=\lambda_b/(\lambda_b+\lambda_r)$. Because $p_t$ is monotone, the per-step advantage of the second expert changes sign at most once, so one switch at $t^\star=\min\{t:p_t>\frac12\}$ is optimal if any is, and switching back never is. If the initial expert is also the best fixed one, then $\Ws=\big(\rho\sum_{t\ge t^\star}^{T-1}(2p_t-1)-c_s\big)^+$, and $\Ws=0$ when no such $t<T$ exists, which is always the case when $\lambda_b\le\lambda_r$. If the second expert is the best fixed one, its lead over the initial expert, $\rho\sum_{t<T}(2p_t-1)-c_s>0$, must be subtracted. (The condition was missing before; the frozen factorial meets it, and no reported number changes.) In the frozen factorial this gives $\Ws=537/512-c_s$ in the eight cells with $(\lambda_b,\lambda_r,H)=(1/4,0,6)$ and $\rho=1$, and zero elsewhere, which the stored values reproduce.

\begin{proposition}[Information-price certificate]\label{supp:prop:infoprice}
Replacing every paid signal by a perfect signal at the same price can only raise $\Vstar$. When free observations are uninformative, the relaxed problem is a finite Markov decision process whose optimal value $U^{+}$ is exactly computable, and $U^{+}-\Vbf\le\varepsilon$ implies $\Wall\le\varepsilon$.
\end{proposition}
\noindent\emph{Proof.} Let $I^+$ replace each query channel $K_q$ by the identity at the same price. A perfect outcome can be garbled with internal randomization into a draw from $K_q$, so an $I^+$ manager can simulate any $I$ manager at the same cost: $\Vstar_I\le\Vstar_{I^+}$. Now let $K_0$ be uninformative. After any history, the $I^+$ information state consists of the last revealed regime, its age, the active expert and the residual commitment; the belief is the revealed point mass propagated by $P$. This set is finite, so the relaxed problem is a finite MDP with exactly computable value $U^+$. If $U^+-\Vbf\le\varepsilon$, then $\Wall=\Vstar_I-\Vbf\le\varepsilon$. \hfill$\square$

\begin{proposition}[Separability]\label{supp:prop:separability}
With no switching or information costs and per-step decisions, the belief-greedy manager is optimal and $\Wall=\Ws+\sum_t\mathrm{VOI}_t$, where $\mathrm{VOI}_t$ is the one-step value of the free information at $t$. Lookahead value therefore arises only from coupling across steps, through switching costs, priced information or commitment.
\end{proposition}
\noindent\emph{Proof.} With no switching or query costs and per-step decisions, the manager's action at $t$ does not affect the regime path (exogeneity) or future rewards (no switching costs). It does not affect future information either: queries are free, so an optimal manager buys them all. The objective therefore splits into per-step terms $\mathbb{E}[r(z_t,e_t)]$, each maximized by $\arg\max_e\mathbb{E}[r(z_t,e)\mid\mathcal{F}_t]$. So the belief-greedy manager is optimal, and $\Vstar=\sum_t\mathbb{E}\big[\max_e\mathbb{E}[r(z_t,e)\mid\mathcal{F}_t]\big]$. Writing $\mathrm{VOI}_t=\mathbb{E}\big[\max_e\mathbb{E}[r(z_t,e)\mid\mathcal{F}_t]\big]-\max_e m_t(e)$ and using Proposition~\ref{supp:prop:schedule}, $\Wall=\Vstar-\Vbf=\Ws+\sum_t\mathrm{VOI}_t$. Any value beyond the myopic (one-step) rule therefore requires coupling across steps: switching costs, priced information that persists, or commitment. \hfill$\square$

\paragraph{Proposition~\mainref{prop:ident} (Partial identification of feedback value).}
\emph{Bracket.} $\Vstar\ge V(\pi_i)$ for every causal $\pi_i$, so $\Wa=\Vstar-\Vol\ge\max_i V(\pi_i)-\Vol$; $\Vstar\le\Uh$ (Proposition~\mainref{prop:ladder}) gives $\Wa\le\Uh-\Vol$, and $\Vol\ge V(\sigma)$ for every $\sigma\in\Sigma_{\mathcal{C}}$.

\emph{Non-identification without a schedule reference.} Fix $b\le g\le u$. Both models have experts $a$, $c$, two decision steps, dynamically valid simulation, and the same information: a fair coin $z\in\{0,1\}$ is revealed after step~1.
\begin{itemize}\setlength\itemsep{0pt}
\item \emph{Model 1 (schedule value only).} Mean rewards $a:(b,0)$ and $c:(2b-g,\,g-b)$, so each fixed expert earns $b$ ($\Vbf=b$) and the schedule $(a,c)$ earns $g$. The coin affects no reward, so $\Vstar=\Vol=g$ and $\Wa=0$; the schedule is a causal manager of value $g$. Adding to each step-2 reward independent zero-mean noise of scale $s$, unobserved before acting, leaves every mean unchanged and raises $\Uh$ continuously from $g$; choose $s$ with $\Uh=u$.
\item \emph{Model 2 (feedback value only).} Here $z$ is the regime. Both experts earn $b/2$ at step~1; at step~2 the expert matching $z$ earns $b/2+d$ and the other $b/2-d$, with $d=u-b$. Each fixed expert and every schedule earns $b$, so $\Vbf=\Vol=b$; the manager that follows $z$ earns $b+d=u=\Vstar=\Uh$, so $\Wa=u-b$. Following $z$ with probability $q=(g-b)/(u-b)$ and otherwise playing $a$ is a causal manager of value $g$; if $u=b$, then $g=b$, $d=0$ and $q=0$ (always play $a$).
\end{itemize}
Both models share $\Vbf=b$, $\Uh=u$ and a causal manager of value $g$, yet $\Wa=0$ and $\Wa=u-b$. Hence no rule using only these quantities identifies $\Wa\ge m$ or $\Wa<m$ unless $u-b<m$. \hfill$\square$

\subsection{Further certificates}

\begin{proposition}[One-shot witness]
Suppose the best fixed expert is $e_{\mathrm{init}}$. Let $s$ be a step at which the manager may switch. For an observable signal $y$ at $s$ with posterior $b_y$, let
\[\Psi_s(b)=\max_u\Big[\sum_{t=s}^{u-1}\mathbb{E}_b\,a'(z_t)-c_{\mathrm{in}}\mathbf{1}[u<T]\Big]-c_{\mathrm{out}},\]
where $u$ ranges over the ends for which leaving at $s$ and returning at $u$ is $\mathcal{D}$-feasible, $a'$ is the per-step advantage of a fixed alternative expert and $c_{\mathrm{out}},c_{\mathrm{in}}$ are the costs of leaving and returning to $e_{\mathrm{init}}$. Then $L_s=\mathbb{E}_y[\Psi_s(b_y)^+]-c_q\mathbf{1}[y\text{ is a query}]$ is the gain of a causal policy, so $\Wall\ge\max(\Ws,\max_s L_s)$.
\end{proposition}
\noindent\emph{Proof.} Consider the policy that observes $y$ at $s$. If $\Psi_s(b_y)>0$, it moves to the alternative expert until the maximizing $u$; otherwise it stays put. This policy is causal and $\mathcal{D}$-feasible. Its expected gain over the best fixed expert is $L_s$. \hfill$\square$

\begin{proposition}[Excursion certificate]
Suppose the best fixed expert is $e_0=e_{\mathrm{init}}$, and let
\[a(z)=\max_{e\ne e_0}r(z,e)-r(z,e_0),\qquad c_{\mathrm{out}}=\min_{e\ne e_0}C(e_0,e),\qquad c_{\mathrm{in}}=\min_{e\ne e_0}C(e,e_0),\]
\[g_{T-1}(z)=a(z),\qquad g_s(z)=a(z)+\max\big(-c_{\mathrm{in}},\ \mathbb{E}[g_{s+1}(z_{s+1})\mid z_s=z]\big)\quad(s<T-1).\] If $\mathfrak{B}_s$ contains every belief reachable at $s$ and $c_{\mathrm{out}}\ge\sup_{s<T}\sup_{b\in\mathfrak{B}_s}\sum_z b(z)\,g_s(z)$, then $G(\pi)\le0$ for every $\pi\in\Pi_I$ and every query policy.
\end{proposition}
\noindent\emph{Proof sketch.} Split any trajectory into excursions away from $e_0$. An excursion starting at a stopping time $s$ pays at least $c_{\mathrm{out}}$ (and $c_{\mathrm{in}}$ if it ends before $T$), and its reward advantage is at most $a(z_t)$ per step. Given $\mathcal{F}_s$, the future regime path has law $b_s\otimes P$ by exogeneity and conditional independence of the signals. The excursion's end is therefore a randomized stopping time of the regime filtration, and its expected gain is at most $\sum_z b_s(z)g_s(z)-c_{\mathrm{out}}\le0$. Summing over $\mathcal{F}_s$-measurable start events and subtracting non-negative query costs gives the claim. The bound is of QMDP type~\cite{hauskrecht2000value} with entry hysteresis~\cite{dixit1989entry}; it is linear in $b$, so only extreme reachable beliefs matter. \hfill$\square$

\subsection{Exact anatomy of the frozen factorial}
\label{supp:anatomy}

The frozen factorial crosses seven binary factors: reward gap $\rho\in\{0,1\}$, entry hazard $\lambda_b\in\{0,\tfrac14\}$, recovery hazard $\lambda_r\in\{0,\tfrac14\}$, free-signal accuracy $q_o\in\{\tfrac12,\tfrac{19}{20}\}$, switching cost $c_s\in\{0,\tfrac12\}$, query price $c_q\in\{0,\tfrac14\}$ and horizon $H\in\{3,6\}$, with $z_0=0$, $e_{\mathrm{init}}=e_0$, paid-query accuracy $\tfrac{19}{20}$ and durations $\mathcal{D}=\{1,2,4\}$.

\begin{proposition}[Anatomy]\label{supp:prop:anatomy}
\begin{enumerate}\setlength\itemsep{0pt}
\item The 64 cells with $\rho=0$ have identical experts: $\Wall=0$ by Proposition~\ref{supp:prop:dominance}.
\item The 32 cells with $\rho=1$ and $\lambda_b=0$ never leave regime 0: $\mathcal{R}=\{0\}$ and $\Wall=0$ by Proposition~\ref{supp:prop:dominance}.
\item In the single cell with $\rho=1$, $\lambda_b=\lambda_r=\tfrac14$, $q_o=\tfrac12$, $c_s=\tfrac12$, $c_q=\tfrac14$ and $H=3$, $\Wall=0$ by Proposition~\ref{supp:prop:infoprice}: at $t=1$, a perfect query is worth $\tfrac14(\tfrac12+\tfrac34)+\tfrac34(1+\tfrac34)-\tfrac14=\tfrac{11}{8}$, exactly the value of not querying ($\tfrac34+\tfrac58$), so $U^+=1+\tfrac{11}{8}=\tfrac{19}{8}=\Vbf$. Its noisy one-shot values of information, $\tfrac{13}{80}$ and $\tfrac{21}{160}$, are both below the query price.
\item Each of the other 31 cells has $\Wall>0$, certified by the witnesses in Table~\ref{supp:tab:witnesses}. Every one that is not minimal dominates a minimal cell in $(c_s\downarrow,c_q\downarrow,q_o\uparrow)$ at equal $H$ and hazards. By the monotonicity in Proposition~\mainref{prop:ladder} (here the best fixed expert is $e_{\mathrm{init}}$), its attainable value is at least as large.
\end{enumerate}
\end{proposition}

\begin{table}[!htbp]
\centering
\caption{Witnesses for the six minimal cells of Proposition~\ref{supp:prop:anatomy}.}
\label{supp:tab:witnesses}
\tabnormal\renewcommand{\arraystretch}{1.2}
\begin{tabular*}{\textwidth}{@{\extracolsep{\fill}}lll@{}}
\toprule
Minimal cell & Witness & Witness value \\
\midrule
$\lambda_r=0$, $H=3$ & query at $t=1$ & $1/32$ (equal to $\Wall$) \\
$\lambda_r=\tfrac14$, $c_s=0$ & query at $t=1$ & $1/20$ \\
$\lambda_r=\tfrac14$, $c_q=0$ & free query at $t=1$ & $13/80$ \\
$\lambda_r=\tfrac14$, $q_o=\tfrac{19}{20}$ & free signal at $t=1$ & $13/80$ \\
$\lambda_r=\tfrac14$, $H=6$ & query at $t=2$ & $53/320$ \\
$\lambda_r=0$, $H=6$ & schedule (Proposition~\ref{supp:prop:schedule}) & $281/512$ \\
\bottomrule
\end{tabular*}
\end{table}

\noindent All six witnesses are $\mathcal{D}$-feasible. The predicted set without attainable value ($64+32+1=97$ cells) equals the set of cells in which the stored exact dynamic program attains the best fixed value, and every stored positive attainable value is at least its witness value, as the one-shot witness requires. This analysis was derived on 1 October 2026 from frozen outcomes; it is post hoc and analytic, not preregistered.

\paragraph{The two larger grids (added after acceptance).} The two-expert grid (360 cells) and the three-expert grid (72 cells) have \vnum{zc.two} and \vnum{zc.three} cells with $\Wall=0$, in exact fractions. Here the propositions explain most zeros, not all. Propositions~\ref{supp:prop:dominance} and~\ref{supp:prop:infoprice} together prove \vnum{zc.two.proved} of the \vnum{zc.two} and \vnum{zc.three.proved} of the \vnum{zc.three}. In the other \vnum{zc.open}, a perfect signal at the same price would have positive value, so the certificate cannot decide; that the available signals have none is known from the exact solution only (\path{corrections/zero_cells.py}).

\section{Exact Models: Details}
\label{supp:exact}

\subsection{Two-expert family}
Regimes are $\{0,1\}$ with $z_0=0$, following an exogenous Markov chain with entry hazard $\lambda_b$ ($0\to1$) and recovery hazard $\lambda_r$ ($1\to0$). Expert $e_0$ earns $1$ in regime 0 and $1-\rho$ in regime 1; $e_1$ earns the reverse. Each step brings a free signal of accuracy $q_o$; a query of accuracy $\tfrac{19}{20}$ costs $c_q$. Switching costs $c_s$ per change, commitment durations are $\{1,2,4\}$, and the initial expert is $e_0$. The \emph{frozen factorial} crosses the seven binary factors of Supplement~\ref{supp:anatomy} (128 cells); it was preregistered for an earlier study whose managers are reused here. The \emph{dense grid} has $\rho=1$ (so complementarity is reachable in every cell), $H\in\{3,6\}$, $\lambda_b\in\{\tfrac1{20},\tfrac1{10},\tfrac15,\tfrac3{10},\tfrac12\}$, $\lambda_r\in\{0,\tfrac1{20},\tfrac1{10},\tfrac15,\tfrac3{10},\tfrac12\}$, $q_o\in\{\tfrac12,\tfrac34,\tfrac{19}{20}\}$ and $(c_s,c_q)\in\{(0,0),(\tfrac12,\tfrac14)\}$: 360 cells. Its code reproduces the stored exact values of eight frozen-factorial cells.

\subsection{Three-expert family}
Regimes are $\{0,1,2\}$ with $z_0=0$; each step the regime stays with probability $1-\lambda$ and otherwise moves to one of the other two uniformly. Specialist 0 earns $1$ in regime 0 and $1-\rho$ elsewhere, the generalist earns $1-\rho/2$ everywhere, and specialist 2 earns $1$ in regime 2 and $1-\rho$ elsewhere. The specialists pay an operating cost $\kappa=0.05$ per step. The free signal equals the regime with probability $q$ and is otherwise uniform over the other two. A query has accuracy $0.95$ and price $c_q$. Switching costs $c_s$, commitment is one step, and the initial expert is specialist 0. The grid crosses $\lambda\in\{0,0.15,0.3\}$, $q\in\{\tfrac13,\tfrac23,\tfrac9{10}\}$, $\rho\in\{\tfrac12,1\}$, $(c_s,c_q)\in\{(0,0),(\tfrac3{10},\tfrac15)\}$ and $H\in\{3,4\}$: 72 cells, evaluated in exact rational arithmetic. Five replication predictions (R1--R5) were frozen before evaluation; all were supported.

\subsection{Managers}
\begin{itemize}
\item \textbf{Exact Bayesian dynamic program} ($\Vstar$): optimal keep/switch/query decisions over beliefs.
\item \textbf{Myopic greedy} (exact belief, commitment 1): at each step chooses the expert maximizing $r(b,e)-c_s\mathbf{1}[e\ne e_{\text{active}}]$, where $r(b,e)$ is the expected one-step reward under belief $b$; it never queries.
\item \textbf{Myopic value of information (VOI)}: before acting, queries if and only if the one-step value of the query, $\mathbb{E}_y\big[\max_e(r(b_y,e)-c_s\mathbf{1}[e\ne e_{\text{active}}])\big]-\max_e\big(r(b,e)-c_s\mathbf{1}[e\ne e_{\text{active}}]\big)$, exceeds $c_q$; it then acts as the greedy manager.
\item \textbf{Event heuristic} (preregistered study): threshold rules on the filtered belief with three profiles (fast, balanced, conservative), the profile selected per calibration fold; the fast profile was selected in every fold.
\item \textbf{Random-forest value judge} and \textbf{factored SMDP Q-learning} (preregistered study): learned managers given the same filtered belief; the value judge is trained on targets derived from the exact model, and Q-learning has a fixed training budget.
\item \textbf{Signal-only variants}: the same managers with a cruder belief. At every decision they start from a uniform prior and use only the most recent free or paid signal. They use no transition model, no initial-state knowledge and no signal history.
\end{itemize}
All managers are evaluated exactly, by enumerating every signal branch. Recovery is reported both as the mean of $G/\Wall$ over cells with positive attainable value and as the aggregate $\sum G/\sum\Wall$; the per-cell mean can be dominated by cells whose attainable value is near zero.

\cameraonly{\subsection{Per-setting results}
Table~\ref{supp:tab:decomp} gives the decomposition of attainable value by setting, and Table~\ref{supp:tab:dense} the managers on the dense grid.

\input{generated/supp_decomposition}

\input{generated/supp_dense_managers}}

\FloatBarrier
\section{Domains and Protocols}
\label{supp:domains}
We froze every protocol by SHA-256 before its outcomes existed. Selection and evaluation data never overlap, and the protocol named the fixed comparator in advance. Table~\ref{supp:tab:setups} lists the setups side by side. This supplement adds what a reader needs to interpret the results; seeds, file names and checks are in the full supplement~\cite{barati2026artifact}.

\paragraph{Rules shared by all studies.} We use the strongest reference that a study offers: an exact optimum for the pool, then the value of a planner that knows the hidden state or the weather, then the hindsight bound $\Uh$. Managers that see hidden state or the future serve as references, never as witnesses. In sampled domains a manager ``beats'' a comparator only after a Holm correction over all tested managers of a configuration. We report no material gain only if every upper bound lies below the margin. Recovery is a manager's gain divided by $\Wall$ where we know it and by the hindsight gap elsewhere; the second understates it.

\begin{table}[!htbp]
\centering
\caption{Setups. Every study producing new outcomes froze its experts, cadence, seeds, comparator and margin before them; re-analyses and post-hoc computations are labeled.}
\label{supp:tab:setups}
\tabdense\tabwrap
\begin{tabularx}{\textwidth}{@{}Y{0.95}Y{1.4}Y{1.2}Y{0.95}Y{0.85}Y{1.25}Y{0.6}Y{0.8}@{}}
\toprule
Domain & Environment & Experts & Decision epochs (sequences) & Fixed comparator & Selection / evaluation data & Margin & Outcome \\
\midrule
Exact models & finite POMDPs, exogenous regimes, paid query, switching cost, commitment & 2 or 3 & every step & best fixed, exact & exact computation & -- & expected net reward \\
Market-making control (S1) & mbt\_gym~\cite{jerome2023mbtgym}, 6 Markov situations & 2 pools of 3 constant-skew quoters & 3 or 6 blocks (27 / 729) & calibration-locked best & 2{,}000 / 2{,}000; 5{,}000 fresh & 5\% of $|V_{\mathrm{quote}}|$ & risk-adjusted profit \\
Sequential inventory & multi-echelon inventory~\cite{barati2026invmgmt}, 30 periods & conservative, lean, standard & 3 or 5 blocks (27 / 243) & calibration-locked best & 200 / 100 seeds & 17.6 & net utility \\
One-shot inventory & 32 freshly generated configurations & 25 sensor--controller pairs & one choice & frozen fixed pair & development / 32 fresh $\times$ 10 seeds & -- & total reward \\
Building control & SustainGym BuildingEnv~\cite{yeh2023sustaingym}; 10 building types, 15 climates & modes or setpoints (21, 22, 23\,$^\circ$C) & 3 or 6 per day & ex-post best fixed & typical year, alternate days; actual years 2015--18 / 2019--22 (S3) & 5\% of $|\Vbf|$ & daily reward \\
Queueing & QGym~\cite{chen2024qgym} criss-cross; N-model & c$\mu$, c$\mu$Q, MaxPressure; N-model: class-0 priority in place of MaxPressure & 3 time blocks (27) & calibration-locked best & 100 / 200 seeds; 1{,}000 fresh & 49.6; 5\% & holding + switching cost \\
DAC & DACBench Theory~\cite{eimer2021dacbench}, LeadingOnes, $n\in\{50,100\}$ & $k\in\{1,2,4,8,16\}$ & 4 blocks (625) & best constant $k$ & 200 / 200; 100 / 100; 1{,}000 / 500 fresh & -- & evaluations \\
Finance & mbt\_gym, 8 situations; US portfolio returns & 3 quoting pools; 3 or 5 allocation rules & 3 blocks; 3 months & calibration-locked best & 2{,}000 / 2{,}000 / 5{,}000; later quarters & 5\%; 0.25 pp & profit; excess return \\
Language models (S5) & GSM8K, three solution segments & Qwen2.5 0.5B, 1.5B, 3B & 3 segments (27) & selected best model & 400 / 400 train problems; 600 test & 5\% of $|B|$ & correct $-$ token cost \\
Random populations (S6) & random markets and pools; random N-models & declared distributions & 3 or 6 blocks & as above & 400 + 200 configurations; 48 sampled & as above & as above \\
\bottomrule
\end{tabularx}
\end{table}

\paragraph{Inventory.} The sequential study switches among three ordering policies of an earlier study in a multi-echelon supply chain~\cite{barati2026invmgmt} built on OR-Gym~\cite{hubbs2020orgym,perez2021algorithmic}. ORL~\cite{balaji2019orl} offers related benchmarks. Its margin comes from that study. In the one-shot study a manager picks one of 25 pairs of a sensor and a controller for each configuration. We froze a selector fitted on development configurations and compared it with the frozen fixed pair on 32 new ones. Both predictions held. It gains \vnum{inv9d.delta} \vnum{inv9d.delta.ci} in total reward and recovers \vnum{inv9d.rec.min}--\vnum{inv9d.rec.max} against the four references we had named, but it loses value in \vnum{inv9d.harmful} of the \vnum{inv9d.configs} configurations.

\paragraph{Building control.} We use SustainGym's BuildingEnv~\cite{yeh2023sustaingym} with its default reward and the weather of a typical year.
\begin{itemize}\setlength\itemsep{0pt}
\item \emph{Pools.} The \emph{deployed modes} are thermostats called comfort, balanced and efficient. The \emph{setpoints} are the balanced thermostat with a target of 21, 22 or 23\,$^\circ$C.
\item \emph{Census.} Three decisions per day give 27 sequences, and we simulate each day under each of them. The fixed comparator is the expert that is best over the whole year in hindsight, the hardest one to beat.
\item \emph{Calendar.} Each month gets one of the 27 sequences, chosen on even days and evaluated on odd days, and the other way round. The calendar uses the date but nothing it observes during the day, so it is a context schedule (Section~\ref{sec:protocol}). The best single schedule for all days gains at most \vnum{cor.year.max}\% of the hindsight gap in any climate. In the seasonal climates the calendar gains \vnum{bld.T.cal.seasonal.min}--\vnum{bld.T.cal.seasonal.max} of it. A simpler plan with one constant setpoint per month gains \vnum{cor.ty.mc.min}--\vnum{cor.ty.mc.max}.
\item \emph{Simple managers.} The \emph{temperature rule} switches among the deployed modes at thresholds that we set by hand. The \emph{mode router} moves between setpoints by the average zone temperature. The \emph{day-ahead selector} uses two temperature thresholds fitted on other climates.
\item \emph{Phase map.} The exact model predicts, from the weather alone, on which days switching should pay. We froze this prediction before the outcomes.
\end{itemize}

\paragraph{Queueing.} In the criss-cross network of QGym~\cite{chen2024qgym}, the experts are the policies c$\mu$ and c$\mu$Q of the MaxWeight type~\cite{vanmieghem1995dynamic} and MaxPressure~\cite{dai2005maximum}. The cost is the holding cost over 100 units of time plus 0.4956 per switch. The fixed comparator, c$\mu$Q, and the margin come from an earlier study.

\paragraph{Algorithm configuration.} In the Theory benchmark~\cite{biedenkapp2022theory} of DACBench~\cite{eimer2021dacbench}, a randomized local search maximizes LeadingOnes. Each step flips exactly $k$ distinct bits and keeps the result if it is not worse, for at most $0.8n^2$ evaluations. Schedules may change $k$ after $n^2/20$, $n^2/10$ and $n^2/5$ steps. We compute exact values by dynamic programming over fitness, evaluations used and block. A flip improves fitness $i$ with probability $\binom{n-i-1}{k-1}/\binom{n}{k}$. The next fitness is then $i+1+G$, where $G$ counts the leading ones that follow by luck ($\Pr[G=g]=2^{-(g+1)}$, up to the end of the string). The attainable value is $\vnum{cor.d50.W}$ evaluations at $n=50$ and \vnum{cor.d100.W} at $n=100$.

\paragraph{Market making.}\label{supp:finance} In mbt\_gym~\cite{jerome2023mbtgym}, a market maker quotes a bid and an ask around a moving midprice for 1{,}200 steps. The objective is profit at market prices, minus $\tfrac12\gamma\sum_t(q_t\Delta S_t)^2$ for risk and $\alpha q_T^2$ for inventory left at the end ($\gamma=\alpha=0.1$). The three pools, all tuned to the calm market, combine Avellaneda--Stoikov quoting~\cite{avellaneda2008high}, fixed half-spreads and the closed form of Cartea and Jaimungal~\cite{cartea2015algorithmic}. The eight situations are calm, volatile, thin, one-sided, clustered orders, adverse selection, two hidden volatility regimes, and a fixed intraday profile. We wrote the last two ourselves on the platform's interfaces.

\paragraph{Portfolios.} We use daily returns of 10 and 49 industry portfolios and of 25 portfolios sorted by size and book-to-market~\cite{french2026datalibrary}. An episode is a calendar quarter with one decision a month, at a cost of 10 or 50 basis points of the traded amount. The experts see past returns only: equal weights~\cite{demiguel2009optimal}, momentum~\cite{jegadeesh1993returns} and inverse volatility, and in a larger pool also one-month reversal and cash. We select on 1974--1994, evaluate on 1995--2009 and test on the 66 quarters from 2010 to mid-2026. That period is later, but its history is public.

\paragraph{Learned managers (Section~\ref{sec:stress}).} All decide at the declared times and use only what is known then. \emph{Fitted-Q} works backward from the last decision and fits one model of boosted trees per decision time and expert to the outcomes that its own later choices would realize. The \emph{anchored manager} leaves the schedule or calendar only for a predicted gain above the margin. \emph{Recurrent PPO} trains on a replay of the simulated decision trees. The \emph{planner} copies the exact state of the simulator, replaces the weather it has not yet seen by a forecast and simulates all remaining sequences; with a perfect forecast it reached $\Uh$ on every day we checked. We replayed every manager in the simulator. Learned managers reproduced their stored values on all sampled days, language models on all but 4 of 209.

\FloatBarrier
\section{Per-Study Results}
\label{supp:results}
This supplement adds results behind Sections~\ref{sec:none}--\ref{sec:stress} that the main text leaves out. The tables per building type, climate and finance configuration are in the full supplement~\cite{barati2026artifact}.

\paragraph{Building control.} The mode router lost value in all 11 climates where we tested it. The day-ahead selector came within a few points of the calendar in the two seasonal climates where we tested it. It never exceeded the calendar, except for ties where the calendar gained nothing. Adjacent days have similar weather, which can favor the calendar's split. Afterwards we therefore held out half-months and dropped the training days around them. The calendar still captures more than half of the hindsight gap in the seasonal climates, though less than before; with a gap of seven days Atlanta falls to 0.49. The other climates stay below half.

\paragraph{Algorithm configuration.} At $n=100$ fitted-Q reaches \vnum{cor.d100.fq}\% of the exact gain of the optimal block policy. The selected schedule reaches \vnum{cor.d100.sel}\%, and fitted-Q does worse than it (difference in evaluations saved: \vnum{st.j100.fqsched} \vnum{st.j100.fqsched.ci}). At $n=50$ the data show no difference between the two \vnum{st.j50.fqsched.ci}.

\paragraph{Market making.} The hindsight bound alone labels 23 of 24 configurations \textsc{remainder}. Exact values exist for 18 of the 24. They label 17 \textsc{none} and one \textsc{schedule}, so most of what looked like room comes from knowing the future. Managers gain significantly (Holm-corrected) in five configurations, always less than the margin. Three of the nine predictions for finance failed, two of them here. The intraday profile was not labeled \textsc{schedule}: a schedule gains there, but less than the margin. With hidden volatility regimes and pool~A, no manager beat the schedule. The number of configurations without a material gain depends on the margin. At 1, 2.5, 5 and 10\% (computed afterwards), $\Wall<m$ holds in \vnum{fin.mm.sens1}, \vnum{fin.mm.sens25}, \vnum{fin.mm.none} and \vnum{fin.mm.sens10} of the \vnum{fin.mm.exactn} configurations with exact values.

\paragraph{Portfolios.} The hindsight gap is material everywhere, yet no manager with feedback is shown to gain on the later quarters. The third failed prediction was that higher trading costs lower the managers' gains in at least 75\% of pairs. A material gain is not excluded in \vnum{s4.pf.simul} of 12 configurations. The worst gain of follow-the-leader~\cite{li2014online} is \vnum{fin.pf.ftl.min} points per quarter.

\paragraph{Language models as managers.} We asked Qwen2.5 models with 3B and 7B parameters~\cite{qwen2025qwen25}, without training, to choose the controller of a building. On the deployed modes, where nothing material can be gained, they lose \vnum{st.llm.G.min}--\vnum{st.llm.G.max} margins per day, with or without the calendar in the prompt. They never exceed the best fixed setpoint. In market making and portfolios the 7B model never beat the schedule. These tests read one next token per decision and say nothing about agents that plan or use tools.

\FloatBarrier
\section{Experiment Ledger}
\label{supp:ledger}
The full supplement of the proceedings version lists every study that we ran on 1--8 October 2026, with its label (prospective, confirmatory, exploratory, re-analysis or post hoc), its protocol, the SHA-256 value of the protocol and its validity checks. It also lists interrupted and repeated runs. The file is \path{supplementary.pdf} in the archive~\cite{barati2026artifact}. That supplement also holds the tables per configuration, the audit of the queueing simulator and the longer discussion of related work, which this version leaves out. Its letters A to I are the same as here.

\FloatBarrier
\section{Earlier Evidence}
\label{supp:history}

\arxivonly{Four earlier, preregistered stages preceded the studies of this paper; the full supplement~\cite{barati2026artifact} describes them. (i)~The 128-cell factorial and its managers, which Section~\mainref{sec:exact} reanalyzes. (ii)~Two gates, in inventory and queueing, that each tested one adaptive manager against a margin. Both managers missed it. Such a gate can show opportunity but not its absence, which led to the bounds of this paper. (iii)~A test of whether the exact model predicts the days on which a temperature rule gains in building control. It did not. The run followed a frozen rule for continuing after 56 and 183 days, but only its first part had a recorded authorization within the project. (iv)~Two confirmations of the selector for one-shot inventory, before the one reported in Supplement~\ref{supp:domains}.}
\cameraonly{This supplement summarizes the project's earlier, preregistered stages. Their protocols and registers are part of the project repository.
\begin{itemize}
\item \textbf{Exact mechanism studies.} We computed the exact value of a paid signal and found a counterexample showing that the value of commitment is not monotone. A sampling study confirmed that Monte Carlo estimates recover the exact contrasts within the same model.
\item \textbf{Frozen factorial.} The 128-cell, two-expert factorial and its preregistered managers: the event heuristic, the random-forest value judge and factored SMDP Q-learning. Section~\mainref{sec:exact} reanalyses it with the protocol.
\item \textbf{Opportunity gates.} Two preregistered gates, in sequential inventory and queueing, each tested one adaptive witness against a practical margin; both witnesses missed their margins. A witness-only gate can certify opportunity but cannot certify its absence, which motivated the bracket studies of Section~\mainref{sec:domains}.
\item \textbf{Zero-shot transfer.} A preregistered study predicted from the exact model on which days a hand-set temperature rule would gain in building control, and was contradicted. Its day-level predictions and the continue/stop rules for three nested looks (56, 183 and 365 days) were frozen before any outcome. The project's internal run authorization covered the first look only. The second and third looks followed the frozen continue rule, without a recorded separate authorization. A later diagnostic re-ran every arm on all 365 days and reproduced the results bit for bit. The bracket shows that the deployed pool had no material opportunity at that cadence (Section~\mainref{sec:domains}).
\item \textbf{One-shot selection.} Two earlier confirmations of the advantage selector, the second under corrected simulator semantics but on a reused manifest, preceded the fresh-configuration confirmation reported in Section~\mainref{sec:domains}. Recovery changed little with the choice of reference (minimum 0.74--0.76) or with oracle inflation (about 0.1\%).
\end{itemize}}

\FloatBarrier
\section{Reproducibility}
\label{supp:repro}
\arxivonly{The archive~\cite{barati2026artifact} records the versions of all simulators and libraries, the seeds of every study and the script behind every reported number. Each simulated outcome is a deterministic function of seed and expert sequence. Every simulation study repeated a sample of its runs to confirm this.}

\cameraonly{\paragraph{Environments.} Building control: SustainGym~0.1.7 with gymnasium~0.28.1, numpy~1.26.4, scipy~1.13.1, pvlib~0.13.0, pandas~2.3.3, cvxpy~1.7.5 and scikit-learn~1.6.1, identical locally and on cloud CPUs; a cloud run agreed with the local census to $2.3\times10^{-13}$. Inventory: the multi-echelon environment~\cite{barati2026invmgmt} at version~0.2.1 with numpy~1.26.4. Queueing: QGym at a pinned commit (recorded in the artifact) with numpy~1.26.4. DAC: DACBench~0.5.6 with numpy~2.4.6, pandas~3.0.6 and gymnasium~1.3.0. Exact models: exact rational arithmetic in Python. Finance: mbt\_gym at a pinned commit (recorded in the artifact) with gym~0.26.2, numpy~1.26.4, scipy~1.13.1, scikit-learn~1.6.1 and stable-baselines3~2.3.2 on cloud CPUs (Python~3.13), and Qwen2.5-7B-Instruct (revision \texttt{a09a3545}) with transformers~5.16.1 and numpy~2.1.3 on cloud GPUs; the market-making census was bit-identical across the two numpy versions. Portfolio data: Kenneth French daily portfolio files, CRSP 202608 vintage, with SHA-256 hashes in the artifact.

\paragraph{Seeds and determinism.} Every study states its selection, evaluation and fresh seeds in its frozen protocol (Supplement~\ref{supp:domains}). Each simulated outcome is a deterministic function of seed and expert sequence; every simulation study re-simulated sampled rows to confirm this, and the exact models use rational arithmetic.

\paragraph{Generation of reported numbers.} Every number in the paper and this supplement is generated from the result files: original audited numbers by \texttt{make\_numbers.py}, figures by \texttt{make\_figures.py} and supplement tables by \texttt{make\_supp\_tables.py}. A final build checks the original number audit and, separately, the hash-bound review of the targeted post-hoc intervals generated by \texttt{make\_targeted\_uncertainty.py}; the latter does not promote original audit flags.}

\paragraph{Artifact entry points.} The script \path{reproduce.py} has three modes. \texttt{verify} needs only Python's standard library: it checks every file against the inventory, checks that every number in the text has a source, and recomputes study S8 from its frozen records. \texttt{assets} regenerates all numbers, tables and figures from the stored summaries and compares them with the distributed files. \texttt{pdf} also builds the paper with \LaTeX. None of them runs a simulator. A rerun of the experiments needs the omitted raw outputs, listed with size and SHA-256 in \path{results/OMITTED_LARGE_FILES.json}, and external inventory code. Hashes in the frozen records refer to the original files. Files in which placeholders replace account names and local paths are listed, with both hashes, in \path{REDACTION_LEDGER.json}.

\paragraph{Compute.} All studies ran on a single laptop and up to five concurrent cloud sessions, all CPU except the language-model studies, which generated on cloud GPUs. Exact models take seconds to minutes; building censuses 15--80 minutes per configuration batch; the DACBench brackets about 2 hours of computation locally ($n=50$; 4.5 hours of wall-clock time including a pause while the machine slept) and 45--85 minutes per cloud shard ($n=100$).

\FloatBarrier
\section{Validation, Replication and Population Studies (S1--S8)}
\label{supp:redesign}

This supplement describes the studies behind Section~\ref{sec:validation} and the later domain studies: what we did, what we predicted, and what happened. It names every prediction that failed. We froze the protocol of each study by SHA-256 before its outcomes and never amended one. S4 consists of re-analyses of stored outputs and is labeled so. The hashes, the audit of the queueing simulator (S2b), all predictions word by word and the tables per configuration are in the full supplement and the archive~\cite{barati2026artifact}.

\subsection{S1 to S6: the studies}
\textbf{S1, the control.} We built two pools of three quoters with constant depths and different skew, and ran both in the six Markov situations of the finance study with 3 and 6 blocks: 24 configurations with exact optima. The census uses 2{,}000 trajectories for selection and 2{,}000 for evaluation. The managers (rules, fitted-Q, two managers anchored to the schedule, PPO) play on 5{,}000 fresh ones with common random numbers. Exact values matched simulation in all \vnum{s1.valid} configurations. Fitted-Q recovered more of the attainable value at 6 blocks than at 3 in \vnum{s1.cadence} of \vnum{s1.pairs} pairs. Six of seven predictions held. The failed one said that the hindsight bound never certifies \textsc{none}; it did in \vnum{s1.hind.none} of \vnum{s1.none} configurations.

\textbf{S2, exact values for queueing.} We computed the expected cost of every block sequence and of the best manager from the Markov chain of queue lengths (Table~\ref{supp:tab:s2}). We checked our closed form of the experts' actions against the official code, and in S2b the whole program against event traces of QGym and an independent simulator. The largest deviation, $|z|=\vnum{s2b.online.maxz}$ for the N-model, prompted a larger repetition after acceptance, in which the means matched the exact values. We knew the criss-cross values before the freeze, and approximate values of the N-model. Of \vnum{s2.hyp.total} predictions, \vnum{s2.hyp.supported} held. The failed one expected the hindsight gap of the N-model to be clearly above the margin; it was \vnum{s2.nm.O} \vnum{s2.nm.O.ci} against a margin of \vnum{s2.nm.m}.

\begin{table}[!htbp]\centering\tabnormal
\caption{Study S2: exact queueing ladders (expected net cost over the horizon; lower is better). $W=\Vbf-V^\star$.}\label{supp:tab:s2}
\begin{tabular*}{\textwidth}{@{\extracolsep{\fill}}lrrrrrrl@{}}\toprule
Network & $\Vbf$ & $\Vol$ & $V^\star$ & $W$ & $\Ws$ & $W/m$ & Best sequence \\ \midrule
Criss-cross & 997.9 & 993.5 & 990.9 & 7.0 & 4.4 & 0.14 & \texttt{cmu|cmuq|cmuq} \\
N-model & 1{,}912.3 & 1{,}908.2 & 1{,}904.3 & 8.0 & 4.0 & 0.08 & \texttt{cmuq|cmuq|cmu} \\
\bottomrule\end{tabular*}\end{table}

\textbf{S3, buildings on later weather.} We used measured temperature (NOAA ISD-Lite) and typical solar radiation (TMY3) of 14 climates. We selected schedules and trained managers on 2015--2018 and tested them on 2019--2022. Honolulu has no station record. We excluded 17 station-years with poor data before any outcome, which leaves \vnum{s3.testyears} test station-years. The fixed comparator is the setpoint that turned out best in each test year, which favors the comparator. All seven predictions held. Table~\ref{supp:tab:buildings} gives the gains of fitted-Q per climate.

\textbf{S4, re-analyses.} For DACBench, the frozen check of exactness failed at $n=50$ and passed at $n=100$. We diagnosed the cause afterwards, so the shares of the exact optimum at $n=50$ are post hoc. For portfolios, bounds that hold for all tested policies at once leave a material gain open in \vnum{s4.pf.simul} of 12 configurations, instead of \vnum{s4.pf.unadj} with the unadjusted bounds of the original report.

\textbf{S5, language models.} Three Qwen2.5-Instruct models write GSM8K solutions in segments of 96, 96 and 256 new tokens, with greedy decoding. We stored all 39 generations that the three models can produce for each of 800 training and 600 test problems. The outcome is correctness minus $\lambda$ times a token cost. Of \vnum{s5.hyp.total} predictions, \vnum{s5.hyp.supported} held. Three failed: a hindsight gap of at least $5m$ at its lower bound, a schedule gain of at least $m$, and an established manager with feedback.

The frozen protocol estimates the hindsight gap on training problems and the managers on test problems. On the test problems the gap is \vnum{cor.gap.l0}, \vnum{cor.gap.l1} and \vnum{cor.gap.l3} margins at $\lambda=0$, 1 and 3; at $\lambda=0$ its 95\% interval is [\vnum{cor.gap.lo}, \vnum{cor.gap.hi}], against a margin of \vnum{cor.l0.m}. The two sets of problems differ: the 3B model solves \vnum{cor.llm.train}\% of the training and \vnum{cor.llm.test}\% of the test problems. The learned managers lose to the fixed model, fitted-Q by \vnum{cor.llm.fq.min}--\vnum{cor.llm.fq.max} margins and the anchored manager by \vnum{cor.llm.an.min}--\vnum{cor.llm.an.max}. The study therefore does not show that no router could gain.

\emph{Without the difference (added after acceptance).} We repeated the analysis on the stored outcomes with ten-fold cross-fitting, within the 600 test problems and within all 1{,}400, after committing the protocol and three predictions (\path{benchmarks/llm_shift} in the package). As predicted, no manager is shown to gain, and the anchored ridge manager stays within one margin. The third prediction failed at $\lambda=0$ and 1: fitted-Q with boosted trees loses less than a full margin there, and \vnum{shift.trees.3} margins at $\lambda=3$. The other managers lose at most \vnum{shift.worst} margins.

\textbf{S6, random populations.} Population A holds 400 market-making configurations. We drew volatility from $U[1,6]$, the bid and the ask intensity from $U[50,200]$ each, drift from $U[-3,3]$ and, with probability $\tfrac12$, an adverse-selection jump from $U[0,0.3]$ (otherwise none). A pool has three experts. Each is an Avellaneda--Stoikov quoter with risk aversion $10^{U[-2,0]}$ or quotes at constant depths from $U[0.2,1.4]$. There are 3 or 6 blocks, and the margin is 5\% of the value of optimal quoting without a pool. Population B holds 200 stable N-model networks, with load from $U[0.7,0.98]$, arrival rate of class~0 from $U[0.2,0.6]$, rate of server~0 on class~1 from $U[0.3,0.9]$ and holding cost of class~1 from $U[1,4]$; the other service rates and the holding cost of class~0 are 1, the load fixes the arrival rate of class~1, and the margin is 5\% of $\Vbf$. We computed the exact values of all 600 (Table~\ref{supp:tab:s6}). The first 48 of population A, the random sample of Section~\ref{sec:validation}, also ran through the pipeline of S1 on new seeds. Of \vnum{s6.hyp.total} predictions, \vnum{s6.hyp.supported} held. One failed narrowly: we expected a hindsight gap of at least $3\Wall$ in 75\% of the sampled configurations with $\Wall>0$, and found it in \vnum{s6.sub.O3W.k} of \vnum{s6.sub.O3W.n}. The pool limits the managers most: in the median configuration the best manager falls \vnum{s6.mm.poolgap} margins short of quoting without a pool.

\begin{table}[!htbp]\centering\tabnormal
\caption{Study S6: exact truth labels in the declared random populations: count (share; 95\% Wilson interval). Schedule-dominated: $\Ws\ge \Wall/2$ among configurations with $W\ge m$. Median $W/m$ over all configurations.}\label{supp:tab:s6}
\setlength{\tabcolsep}{4pt}
\begin{tabular*}{\textwidth}{@{\extracolsep{\fill}}lrlllll@{}}\toprule
Population & $n$ & \textsc{none} & \textsc{schedule} & \textsc{adaptive} & Schedule-dominated & Median $W/m$ \\ \midrule
Market making, all & 400 & 292 (73\%; 68--77) & 73 (18\%; 15--22) & 35 (9\%; 6--12) & 73 (68\%; 58--76) & 0.21 \\
Market making, 3 blocks & 211 & 162 (77\%; 71--82) & 35 (17\%; 12--22) & 14 (7\%; 4--11) & 35 (71\%; 58--82) & 0.02 \\
Market making, 6 blocks & 189 & 130 (69\%; 62--75) & 38 (20\%; 15--26) & 21 (11\%; 7--16) & 38 (64\%; 52--75) & 0.44 \\
N-model & 200 & 200 (100\%; 98--100) & 0 (0\%; 0--2) & 0 (0\%; 0--2) & -- & 0.009 \\
\bottomrule\end{tabular*}\end{table}

The shares depend on the margin (computed after acceptance). At the declared margin \vnum{cor.prev.1.0.none}\% of the market-making configurations offer nothing material; with half the margin it is \vnum{cor.prev.0.5.none}\%, with twice the margin \vnum{cor.prev.2.0.none}\%. Of the others, a schedule earns at least half of the attainable value in \vnum{cor.prev.1.0.sched}\%, \vnum{cor.prev.0.5.sched}\% and \vnum{cor.prev.2.0.sched}\%.

\subsection{S7: comparing evaluation procedures}
\textbf{The comparison.} We scored evaluation procedures on the stored runs of the 24 configurations of S1, in retrospect, and of the 48 of S6, frozen before we inspected their outcomes. All procedures see the same data, tests and margins. A conclusion that no rule supports counts as unresolved, never as an error. On S6, four predictions held and two failed. The error of attribution reaches $m$ in \vnum{s7.s6.attrA.ge} of 48 configurations, not in a quarter, and \orch{}, read by the strict rules frozen for S7, settles the deployment question in \vnum{s7.s6.Cstrict.T3.res} of 48, not in 75\%. (The certified rules below, written later, settle \vnum{s7b.s6.C.T3.res}.) After the outcomes we corrected one rule. It had answered ``yes'' to $\Wall\ge m$ when a manager gained $m$ over the \emph{selected} fixed expert, which is valid only if that expert is the best one. Across both samples and three margins, \vnum{s7.corr.changed} conclusions changed to open; all had been correct.

\textbf{The certified rules (S7b, written after S7).} We wrote and hashed three rules before computing them on the stored outputs:
\begin{enumerate}\setlength\itemsep{0pt}
\item $\Wall\ge m$, if the paired lower bound of some manager over \emph{every} fixed expert reaches $m$ (Bonferroni over 7 managers and 3 experts). This is valid because $\Wall\ge V(\pi)-\max_e V(e)$.
\item $\Wa\ge m$, if the lower bound on a manager's value exceeds the upper bound on $\Vol$ by $m$. The upper bound is the maximum over all block sequences of the census mean plus a Bonferroni bound. Sequences and managers share the 5\% level equally.
\item $\Wa<m$ and $D<m$, if the 95\% upper limit of $U-S$ is below $m$, where $S$ is the deployed schedule. This is valid because both are at most $U-V(\hat\sigma)$.
\end{enumerate}
Here $D$ is the gain of the exact optimum over the deployed expert and schedule, as in Section~\ref{sec:protocol}; a tested manager gains at most $D$. At $0.5m$, $m$ and $2m$, in both samples, the rules gave \vnum{s7b.err.all} wrong conclusions and \vnum{s7b.conflicts} contradictions. They established feedback value in \vnum{s7b.s1.fb.k} of \vnum{s7b.s1.fb.n} (S1) and \vnum{s7b.s6.fb.k} of \vnum{s7b.s6.fb.n} (S6) configurations that have it, and material opportunity in \vnum{s7b.s1.opp.k} of \vnum{s7b.s1.opp.n} and \vnum{s7b.s6.opp.k} of \vnum{s7b.s6.opp.n}. Table~\ref{tab:procedures} gives the counts.

\emph{How the limits are computed.} The limits of these rules are $\bar x\pm z\,s/\sqrt n$, for the mean $\bar x$ and the standard deviation $s$ of $n$ runs. Where two policies are compared on the same runs, $x$ is their difference. The quantile $z$ is one-sided at $0.05/21$ in rule~1, at $0.025/|\Sigma_{\mathcal{C}}|$ for the schedules and $0.025/7$ for the managers in rule~2, and 1.96 in rule~3. The verdict V1 uses $0.05/14$. The census has 2{,}000 evaluation runs, and the managers play 5{,}000 fresh ones.

\FloatBarrier
\subsection{S8: the frozen test}
\textbf{Why it was needed.} We wrote the certified rules after seeing the outcomes of S7. S8 applies them, unchanged, to configurations that the sampled protocol had never seen.

\textbf{What we did.} We took configurations from population A of S6 in the order in which they had been drawn, without the 48 already used. We kept all 49 whose exact feedback value reaches the margin and the first 47 of those without. Of the 47, 41 have $\Wall<m$ and 6 have $\Wall\ge m>\Wa$. This is a case-control sample. Its rates hold within the two groups and are not prevalence. The simulation code of S6 ran with new master seeds. The analysis code was hashed before we fetched any output, after it had reproduced the 144 stored results of S6. The script \path{verify_s8.py} in the archive checks all this.

\textbf{What we predicted.} All \vnum{s8.hyp.total} predictions held:
\begin{enumerate}\setlength\itemsep{0pt}
\item The certified rules give no wrong conclusion for any question or margin. The runs had none, and \vnum{s8.conflicts} contradictions, at $0.5m$, $m$ and $2m$.
\item They establish feedback value in at least 75\% of the configurations with $\Wa\ge2m$. The result was \vnum{s8.fb2.k} of \vnum{s8.fb2.n}.
\item They establish it in at least 50\% of those with $\Wa\ge m$. The result was \vnum{s8.fb.k} of \vnum{s8.fb.n}.
\item The usual reading without a schedule claims feedback value in at least 4 of the \vnum{s8.sched.n} configurations where a schedule earns most of the gain. It did in \vnum{s8.Aconv.k}.
\item The rules certify the absence of opportunity in fewer than half of the configurations without it. They did in \vnum{s8.none.no.k} of \vnum{s8.none.n}.
\item All validity checks pass, and the exact values match the stored ones.
\end{enumerate}

\textbf{What stayed open.} At the declared margin, \vnum{ex.C.T2.unres} questions on feedback stayed open. Of these, \vnum{s8.fb.unres} concern configurations with feedback value, and in \vnum{s8.fb.unres.lt2} of those it is below $2m$.

\textbf{Two limits.} First, we control errors per decision, at level 0.05 for one question on one configuration. We do not control them across questions, configurations or margins, so the absence of errors is consistent with the level but is no guarantee for the whole experiment. Second, the coverage holds for this sample. \orch{} settled \vnum{s8.C.T3.res} of \vnum{s8.n} deployment questions here (\vnum{cor.dep.res} with the corrected rule of Section~\ref{supp:corrections}). With the same certified rules it settled \vnum{s7b.s6.C.T3.res} of the \vnum{s7.s6.n} on random configurations, most of which offer nothing material.

\subsection{Corrections after acceptance}
\label{supp:corrections}
Table~\ref{supp:tab:changed} lists every number that differs from the submitted paper. The other changes to the main text concern wording, order, or values marked there as added or checked after acceptance. Three additions carry no mark in the text. The worked example of Section~\ref{sec:protocol} uses numbers from the reviewed supplement. The answer to Q3 in Figure~\ref{box:protocol} now names value beyond every schedule and adds the test of a context schedule. Section~\ref{sec:related} cites a study of open-loop baselines~\cite{raffin2024openloop}.

\begin{table}[!htbp]
\caption{Reported numbers that changed between the submitted and the final paper.}
\label{supp:tab:changed}
\centering\tabnormal
\begin{tabular*}{\textwidth}{@{\extracolsep{\fill}}p{0.27\textwidth}p{0.17\textwidth}p{0.17\textwidth}p{0.31\textwidth}@{}}
\toprule
Quantity & Submitted & Final & Reason \\
\midrule
S8, deployment questions settled & \vnum{s8.C.T3.res} & \vnum{cor.dep.res} & a lower bound must reach $m$, not the estimate \\
S8, configurations with verdict V1 & \vnum{cor.v1.old} & \vnum{cor.v1.k} & the same \\
Language models, hindsight gap at $\lambda=0,1,3$ & \vnum{s5.Om.l0}, \vnum{s5.Om.l1}, \vnum{s5.Om.l3}$\,m$ & \vnum{cor.gap.l0}, \vnum{cor.gap.l1}, \vnum{cor.gap.l3}$\,m$ & now on the test problems, like the managers; before, on half of the training problems \\
DACBench, exact gain at $n=50$, 100 & \vnum{st.j50.warrant}, \vnum{st.j100.warrant} & \vnum{cor.d50.W}, \vnum{cor.d100.W} & exact dynamic programming instead of means over fresh seeds \\
DACBench, share of the selected schedule & \vnum{st.j50.share}\%, \vnum{st.j100.share}\% & \vnum{cor.d50.sel}\%, \vnum{cor.d100.sel}\% & the same \\
DACBench, share of fitted-Q & \vnum{st.j50.fq}\%, \vnum{st.j100.fq}\% & \vnum{cor.d50.fq}\%, \vnum{cor.d100.fq}\% & exact gain in the denominator \\
Market making, largest hindsight gap & \vnum{fin.mm.Om.max}$\,m$ & \vnum{cor.mm.max}$\,m$ & one configuration with a margin near zero is reported apart \\
Buildings, schedule share & calendar share & 0, calendar apart & one plan per month is a context schedule, not a schedule \\
Zero cells explained by the propositions & all & \vnum{zc.proved} of \vnum{zc.zero} & \vnum{zc.open} are zero by computation only \\
\bottomrule
\end{tabular*}
\end{table}

\textbf{The verdict V1.} The frozen analysis gave V1 when a manager's gains over both references were significant against zero and their \emph{means} reached $m$. A mean at the margin does not show a gain of $m$. The main text now asks for simultaneous lower bounds at $m$ (level $0.05/14$ for seven managers and two references), recomputed from the raw runs. S1 keeps all 20 verdicts at $m$ and S6 all 3. S8 has \vnum{cor.v1.k} instead of \vnum{cor.v1.old}, so \orch{} settles \vnum{cor.dep.res} instead of \vnum{s8.C.T3.res} deployment questions there. No verdict was wrong under either rule. The tables of this supplement keep the frozen rule; Table~\ref{tab:procedures} uses the corrected one.

\textbf{The schedule behind ``no feedback value''.} In S1, S6 and S8 we chose the deployed schedule on the selection and evaluation seeds together. For the comparisons on fresh seeds this is sound. But the bound on $U-S$ uses the evaluation seeds, so it was slightly too low. We repeated the rule with the schedule chosen on selection seeds only, as Figure~\ref{box:protocol} asks. This changes the schedule in \vnum{cor.ho.other} of \vnum{cor.ho.n} configurations and raises the bound by at most \vnum{cor.ho.max}$\,m$, in a configuration where it exceeds $27\,m$. No conclusion changes at $0.5m$, $m$ or $2m$. The package chooses the schedule on selection seeds only.

\textbf{A corrected description.} The submitted paper, including its abstract, said that the managers of building control that failed to transfer were derived from the frozen opportunity map. It also called one of them a router transferred from the exact model. Their protocols and code show otherwise. We designed the mode router after inspecting the building factorial, fitted the day-ahead selector to stored rewards of seven climates, and set the thresholds of the temperature rule by hand. The exact model predicted where switching pays; it did not supply the managers. The numbers are unchanged. The failures say nothing about managers that would use the map.

\subsection{Analyses added after acceptance}
\textbf{Why the usual reading with a schedule was right.} It takes a tested manager's gain over the selected expert and schedule as feedback value. If that gain reaches $m$, so does $D$, and $D\ge\Wa$. The last two differ by what the selected schedule falls short of the best one, unless the selected expert is better. The selected schedule was the best one in \vnum{cor.best.S6} of \vnum{cor.best.S6.n} (S6) and \vnum{cor.best.S8} of \vnum{cor.best.S8.n} (S8) configurations and at most $\vnum{cor.best.max}\,m$ short in the others. So $D\ge m$ and $\Wa\ge m$ had the same answer in all of them. Without exact values an analyst cannot know this. Supplement~\ref{supp:threshold} shows how the reading fails when fewer seeds select the schedule.

\textbf{A rule for schedule value.} The protocol certifies opportunity, feedback value and a deployable gain. For schedule value it has only the label \textsc{schedule}, a ratio of estimates. The label found \vnum{cor.label.found} of the \vnum{cor.label.all} configurations of S6 where a schedule dominates, because its denominator, the hindsight gap, is much larger than the attainable value. We therefore added a rule for $\Ws\ge m$:
\begin{itemize}\setlength\itemsep{0pt}
\item \emph{Yes,} if the schedule chosen on the selection seeds has a paired lower bound over \emph{every} fixed expert that reaches $m$ (level 5\%).
\item \emph{No,} if every schedule has a paired upper bound over the selected expert below $m$, or if the upper limit of the hindsight gap is below $m$ (level 2.5\% each).
\end{itemize}
Neither needs a correction for the number of schedules: only the limit for the truly best expert or schedule has to hold, and it is among those compared. We wrote the rule down before scoring it, but we already knew the exact values. On the stored runs of S1, S6 and S8 it gave no wrong answer at $0.5m$, $m$ or $2m$ (Table~\ref{supp:tab:ws}). Supplement~\ref{supp:scale} tests it on two further populations with predictions made first.

\begin{table}[!htbp]
\caption{Answers of the added rule for schedule value at the declared margin, scored against exact truth. ``Yes'': certified among the configurations with $\Ws\ge m$; ``no'': among those without. The last two rows are the populations of Supplement~\ref{supp:scale}.}
\label{supp:tab:ws}
\centering\tabnormal
\begin{tabular*}{\textwidth}{@{\extracolsep{\fill}}lrccc@{}}
\toprule
Sample & Configurations & ``Yes'' & ``No'' & Wrong \\
\midrule
S1 control & 24 & \vnum{cor.ws.S1.yes}/\vnum{cor.ws.S1.yes.n} & \vnum{cor.ws.S1.no}/\vnum{cor.ws.S1.no.n} & 0 \\
S6 random & 48 & \vnum{cor.ws.S6.yes}/\vnum{cor.ws.S6.yes.n} & \vnum{cor.ws.S6.no}/\vnum{cor.ws.S6.no.n} & 0 \\
S8 frozen rules & 96 & \vnum{cor.ws.S8.yes}/\vnum{cor.ws.S8.yes.n} & \vnum{cor.ws.S8.no}/\vnum{cor.ws.S8.no.n} & 0 \\
\arxivonly{\addlinespace
Scale, up to 100 decisions & 900 & 159/170 & 716/730 & 0 \\
Transfer, inventory & 500 & 95/100 & 397/400 & 0 \\}
\bottomrule
\end{tabular*}
\end{table}

\textbf{The price of an open answer.} \orch{} beats the usual reading without a schedule if an open answer costs less than \vnum{cor.be} of a wrong one on S6, and less than \vnum{cor.be8} on S8 (Section~\ref{sec:validation}). S8 holds every configuration with feedback value but only some without. Weighted back to the population, the threshold is \vnum{cor.be8w}. The first value is the favorable one: it rests on nine wrong answers among 48.

\textbf{Shared random events.} On the criss-cross network we also ran every sequence with the same arrivals and service times, in our own simulator of the same chain. The hindsight gap is then \vnum{cor.cc.gap} instead of \vnum{qgym.O} (Section~\ref{sec:none}). In our simulator a new choice acts at once, in QGym only at the next event. The attainable value is therefore \vnum{cor.cc.Wsim} here and not \vnum{s2.cc.W}, and the gap is \vnum{cor.cc.W} times this value. Both gaps bound $\Wall$ from above. In the audits of Supplement~\ref{supp:scale}, where every controller faces the same event times, the bound excludes a material gain at 5\% in all ten runs. A study should use shared events where its simulator allows them, and say how its runs share random numbers.

\FloatBarrier
\cameraonly{\section{Extended Related Work, Results and Limits}}\arxivonly{\section{Further Tables and Intervals}}
\label{supp:moved}
The main text states every claim. This section adds \cameraonly{the figure over all settings, the full discussion of related work, }details on the exact models and their managers\cameraonly{, the setups of the domain studies,}\arxivonly{ and} the building-control and stress-test results\cameraonly{, and remarks on scaling}.\arxivonly{ It ends with tables of every study and every setting.}

\cameraonly{\subsection{All settings}
Figure~\ref{supp:fig:brackets} extends the main text's Figure~\mainref{fig:brackets} to every setting, including those with hindsight references only.

\begin{figure}[!htbp]
\centering
\includegraphics[width=\textwidth]{figures/f1_brackets.pdf}
\caption{\orch{} references across settings. (a)~Opportunity relative to the declared practical margin: exact $\Wall/m$ where $\Vstar$ is computable (one dot per configuration; $\Wall=0$ drawn at $10^{-3}$), otherwise the hindsight gap (one dot per building type, climate, cost weight or configuration); open circles: the sampled hindsight gap of exact rows. Below-margin values exclude material opportunity. (b)~Shares of the row's upper reference, with the fixed reference at 0 (origin codes: E, exact; C, calibration-selected; F, frozen; X, ex-post; $k=1$, DAC baseline). Squares: the exact share of the best schedule in rows with an exact $\Vstar$, otherwise the selected schedule (buildings: the monthly calendar); triangles: the row's pre-specified manager (fitted-Q wherever it was run; myopic value-of-information manager in exact models, advantage selector for one-shot inventory, temperature rule for deployed building modes). Segments: ranges over climates, cost weights or configurations; for exact rows, over configurations with $\Wall\ge m$ only, which for random market making are the \vnum{s6.sub.mat} sampled ones. Stars: exact same-class $\Vstar$; ticks: hindsight $U$; circle: one-shot oracle. Arrows: off-scale values.}
\label{supp:fig:brackets}
\end{figure}}

\cameraonly{\subsection{What the added references change}
Table~\ref{supp:tab:attribution} shows how one more reference changes the reading of a result.

\begin{table}[!htbp]
\centering
\caption{Why the extra references matter: what the added reference changes in studies reported here.}
\label{supp:tab:attribution}
\tabnormal\tabwrap
\begin{tabularx}{\textwidth}{@{}Y{0.55}Y{1.15}Y{1.3}@{}}
\toprule
Setting & Initial evidence & Added reference and inference \\
\midrule
Buildings & Failed transfer could reflect a weak router. & Tucson census gap below margin in \vnum{bld.G.none} of \vnum{bld.types} building types with deployed modes; no material gain there. \\
DAC & Fitness-dependent optimal policy. & Selected schedule captures \vnum{cor.d50.sel}\% ($n{=}50$) and \vnum{cor.d100.sel}\% ($n{=}100$) of the exact optimal policy's gain. \\
Queueing & Hindsight gap \vnum{qgym.margin}$\times$ the practical margin. & Exact $\Vstar$: $\Wall=\vnum{s2.cc.Wm}\,m$; nothing material to orchestrate. \\
Market making & Hindsight gap above the margin in all \vnum{fin.mm.configs} settings. & Exact $\Vstar$: $\Wall<m$ in \vnum{fin.mm.none} of \vnum{fin.mm.exactn}. \\
Market making, random & Managers beat the selected fixed expert (the exact best there) by a material margin in all \vnum{s7.s6.T1.true} configurations with opportunity. & Selected schedule: \vnum{s6.sub.sched} of them are schedule-dominated, with exact $\Wa<m$; the gain is not feedback value. \\
\bottomrule
\end{tabularx}
\end{table}

\subsection{Related work in full}
Table~\ref{supp:tab:related} lists the closest precedents; the paragraphs below discuss them.

\begin{table}[!htbp]
\centering
\caption{Established comparators and diagnostics, and the controlled inference questions addressed by \orch{}.}
\label{supp:tab:related}
\tabnormal\tabwrap
\begin{tabularx}{\textwidth}{@{}Y{0.75}Y{1.1}Y{1.15}@{}}
\toprule
Precedent & Existing contribution & \orch{} evaluation question \\
\midrule
aspeed~\cite{hoos2015aspeed} & Learned schedules, fixed solvers and an oracle & Which trajectory gains require feedback? \\
Information relaxation~\cite{brown2010information,haugh2020information} & Bounds and feasible-policy simulation & What do schedules recover from a matched bound? \\
DACBench~\cite{eimer2021dacbench} & Dynamic configuration and known optima & What share of same-class optimal gain does a selected schedule capture? \\
Routing diagnostics~\cite{shihab2026opportunity,hu2026oraclegap} & Oracle opportunity, usable signals and realized gain & How much gain is available without intermediate feedback? \\
BAAR~\cite{zhang2026baar} & Sequential routing; First-Large schedule & What does an independently selected schedule recover? \\
DialRouter~\cite{zhang2026dialrouter} & Fixed, greedy and future-aware routing & What are the exact schedule, myopic and lookahead values in studied models? \\
TROVE~\cite{wang2026trove} & Runtime route edits versus frozen workflows & What follows under a declared expert class and cadence? \\
\bottomrule
\end{tabularx}
\end{table}

\paragraph{Fixed experts and schedules.} Algorithm selection~\cite{rice1976algorithm,kerschke2019automated} compares single-best and per-instance virtual-best solvers, as in SATzilla~\cite{xu2008satzilla} and the ASlib benchmarks~\cite{bischl2016aslib}. Algorithm scheduling~\cite{kadioglu2011algorithm,hoos2015aspeed} already learns feedback-free schedules and evaluates them on held-out folds. RouterBench supplies a cost-matched randomized mixture~\cite{hu2024routerbench}; LLMRouterBench also reports a dataset oracle~\cite{li2026llmrouterbench}. \orch{} applies fixed and schedule comparators to complete expert-induced trajectories on a shared evolving state, where earlier choices alter later outcomes.

\paragraph{Bounds and adaptivity.} Our $\Uh$ is the perfect-information relaxation with zero penalty, restricted to expert sequences~\cite{brown2010information,haugh2020information}. Full-trajectory simulation preserves the expert-induced dynamics required for this inherited bound. Adaptivity gaps already compare optimal adaptive and nonadaptive policies~\cite{dean2008approximating}; EVPI and VSS distinguish perfect information from modeling uncertainty~\cite{avriel1970value,birge1982value}, but VSS's expected-value solution is not generally the best schedule. Hindsight planning~\cite{chong2000framework,yoon2008probabilistic}, observation prices~\cite{reisinger2025markov,wang2020value} and classical VOI theory~\cite{howard1966information,blackwell1953equivalent} provide further foundations. We retain unresolved attainability when $\Vstar$ is unknown.

\paragraph{Recent diagnostics.} Shihab et al.~\cite{shihab2026opportunity} distinguish outcome-oracle, signal-restricted and learned-router gains with selection-valid inference. Hu~\cite{hu2026oraclegap} recommends diagnosing candidate-pool opportunity and signal fidelity before investing in collaboration. Chen~\cite{chen2026routing} separates coupling-dependent hindsight unions from single-commit ceilings; Lee's task/language table~\cite{lee2026routing} is evaluated in sample. Other studies examine router plateaus~\cite{lu2026plateau}, adaptive versus static modules~\cite{hoveyda2025adaptive}, optimization effort~\cite{leins2026orchestration} and controlled coordination~\cite{kim2025scaling}. Bertalanic and Fortuna~\cite{bertalanic2026decomposition} exactly decompose observed accuracy changes into proposal and transformation effects. \orch{}'s exact-model decomposition concerns optimal schedule, myopic and lookahead policy values; its cross-domain protocol tests attribution using independently selected schedules and dynamically valid references.

\paragraph{Validating evaluation procedures.} Off-policy evaluation benchmarks score value estimators against policy values known from simulation~\cite{voloshin2021empirical,fu2021benchmarks}. We score evaluation \emph{procedures}, the conclusions a study draws about orchestration value, against exact optima in the same way, and compare them on identical data (Section~\mainref{sec:validation}).

\paragraph{Sequential agent routing.} BAAR~\cite{zhang2026baar} already tests a prescribed First-Large temporal schedule; DialRouter~\cite{zhang2026dialrouter} compares greedy and future-aware dialogue routing against an approximate MCTS reference; SeqRoute~\cite{xu2026seqroute} models remaining-budget routing with offline RL; TROVE~\cite{wang2026trove} adapts skill routes after observed outcomes, against workflows frozen before testing. These studies establish sequential routing and runtime feedback as practical orchestration mechanisms. FusionRoute~\cite{xiong2026fusionroute} adds complementary generation to token-level expert selection, enlarging the action class; our expert-only bound does not automatically cover such augmentation. \orch{} makes the independently selected schedule a reference for attributing those gains under a common class, cadence, costs and trajectory semantics.

\paragraph{Dynamic configuration and policy selection.} DAC evaluations already use static configurations and schedules~\cite{adriaensen2022automated,eimer2021dacbench}. We select a schedule independently and report its share of optimal gain in the declared block class~\cite{biedenkapp2022theory,doerr2020optimal}. Policy switching~\cite{comanici2010optimal}, reuse~\cite{rosman2016bayesian}, options~\cite{sutton1999between,harb2018deliberation} and meta-level control~\cite{raja2007framework} supply selection mechanisms. Tracking-expert regret~\cite{herbster1998tracking} measures shortfall from a switching comparator; we ask what it gains over schedules. Fresh-seed evaluation follows established statistical guidance~\cite{henderson2018deep,agarwal2021deep}.

}\subsection{Managers in the exact models}
\begin{figure}[!htbp]
\centering
\includegraphics[width=\textwidth]{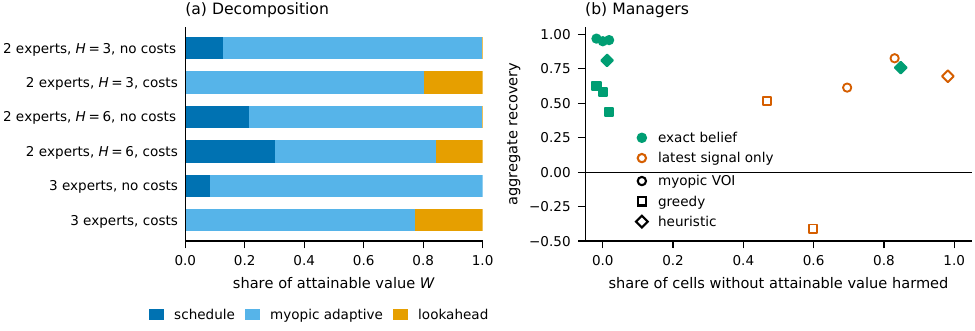}
\caption{Exact models. (a)~Shares of attainable value ($\Wall$) that are schedule value, myopic adaptive value and lookahead value, by horizon and cost setting; lookahead is negligible without switching and query costs. (b)~Aggregate recovery against the fraction of cells without attainable value with differing experts that each manager harms; filled markers use the exact filtered belief, open markers a belief formed from the latest signal alone.}
\label{supp:fig:exact}
\end{figure}

\paragraph{What kind of manager recovers it.}
\cameraonly{Table~\ref{supp:tab:managers} lists each manager's information and recovery.} A myopic VOI rule that uses the model's filtered belief and parameters recovers on average \vnum{frozen.voc.mean}, \vnum{dense.voc.mean} and \vnum{three.voc.mean} of attainable value on the three grids (\vnum{frozen.voc.agg}, \vnum{dense.voc.agg} and \vnum{three.voc.agg} in aggregate), and harms no zero-headroom cell. The learned managers of the preregistered study, a random-forest value judge and a fixed-budget factored semi-Markov (SMDP) Q-learner given the same filtered belief, recover \vnum{frozen.rf.rec} and \vnum{frozen.q.rec}, and fall below a feedback-free schedule in \vnum{frozen.rf.belowsched} and \vnum{frozen.q.belowsched} of \vnum{frozen.cells} cells. To do no harm, a manager must know the model. If the belief comes from the latest signal alone, the event heuristic harms all \vnum{frozen.differ.zero} zero-headroom cells with differing experts, and myopic VOI harms \vnum{frozen.vocsig.harm}. With three experts, signal-only VOI harms \vnum{three.vocsig.harm.lambdazero} of the \vnum{three.lambdazero} cells without complementarity. A manager must also weigh prices. With the exact belief but no VOI reasoning, the event heuristic harms \vnum{dense.heur.harm} of the \vnum{dense.zero} cost-induced zero cells on the dense grid, though only \vnum{frozen.heur.harm} cell of the frozen factorial, which had a single priced-out cell. Figure~\ref{supp:fig:exact} shows the decomposition of attainable value and the harm.

\cameraonly{\begin{table}[!htbp]
\centering
\caption{Managers in the exact models. Recovery is the mean of $G/\Wall$ over cells with positive attainable value, with the aggregate $\sum G/\sum \Wall$ in parentheses. Harm counts cells without attainable value with negative gain, frozen/dense/three experts (frozen: all lie among the \vnum{frozen.differ.zero} in which experts differ). Information: E exact filtered belief, S belief from the latest signal alone (uniform prior), M model parameters, P reasoning about switching and query prices (P$_s$: switching only), L learned.}
\label{supp:tab:managers}
\tabnormal
\begin{tabular*}{\textwidth}{@{\extracolsep{\fill}}llcccc@{}}
\toprule
Manager & Info & Frozen & Dense & Three & Harm \\
\midrule
Myopic VOI & E\,M\,P & \vnum{frozen.voc.mean} (\vnum{frozen.voc.agg}) & \vnum{dense.voc.mean} (\vnum{dense.voc.agg}) & \vnum{three.voc.mean} (\vnum{three.voc.agg}) & 0/0/0 \\
Myopic greedy & E\,M\,P$_s$ & \vnum{frozen.greedy.mean} (\vnum{frozen.greedy.agg}) & \vnum{dense.greedy.mean} (\vnum{dense.greedy.agg}) & \vnum{three.greedy.mean} (\vnum{three.greedy.agg}) & 0/0/0 \\
Event heuristic & E & \vnum{frozen.heur.mean} (\vnum{frozen.heur.agg}) & n/a (\vnum{dense.heur.agg})$^{b}$ & -- & \vnum{frozen.heur.harm}/\vnum{dense.heur.harm}/-- \\
\addlinespace
Myopic VOI & S\,M\,P & \vnum{frozen.vocsig.mean} (\vnum{frozen.vocsig.agg}) & -- & \vnum{three.vocsig.mean} (\vnum{three.vocsig.agg}) & \vnum{frozen.vocsig.harm}/--/\vnum{three.vocsig.harm.lambdazero}$^{c}$ \\
Myopic greedy & S\,M\,P$_s$ & \vnum{frozen.greedysig.mean} (\vnum{frozen.greedysig.agg}) & -- & \vnum{three.greedysig.mean} (\vnum{three.greedysig.agg}) & \vnum{frozen.greedysig.harm}/--/\vnum{three.greedysig.harm.lambdazero}$^{c}$ \\
Event heuristic & S & \vnum{frozen.heursig.mean} (\vnum{frozen.heursig.agg}) & -- & -- & \vnum{frozen.heursig.harm}/--/-- \\
\addlinespace
Random-forest judge & E\,L & \vnum{frozen.rf.rec} & -- & -- & \vnum{frozen.rf.belowsched}$^{a}$ \\
SMDP Q-learning & E\,L & \vnum{frozen.q.rec} & -- & -- & \vnum{frozen.q.belowsched}$^{a}$ \\
\bottomrule
\end{tabular*}

\smallskip
\tabdense $^{a}$Cells of \vnum{frozen.cells} below the best schedule. $^{b}$The per-cell mean is dominated by cells whose attainable value is near zero. $^{c}$Three experts: of the \vnum{three.lambdazero} cells without complementarity.
\end{table}}

\cameraonly{\subsection{Study setups}
Table~\ref{supp:tab:setups} gives the setup of every study.

\begin{table}[!htbp]
\centering
\caption{Setups. Every study producing new outcomes froze its experts, cadence, seeds, comparator and margin before them; re-analyses and post-hoc computations are labeled.}
\label{supp:tab:setups}
\tabdense\tabwrap
\begin{tabularx}{\textwidth}{@{}Y{0.95}Y{1.4}Y{1.2}Y{0.95}Y{0.85}Y{1.25}Y{0.6}Y{0.8}@{}}
\toprule
Domain & Environment & Experts & Decision epochs (sequences) & Fixed comparator & Selection / evaluation data & Margin & Outcome \\
\midrule
Exact models & finite POMDPs, exogenous regimes, paid query, switching cost, commitment & 2 or 3 & every step & best fixed, exact & exact computation & -- & expected net reward \\
Market-making control (S1) & mbt\_gym~\cite{jerome2023mbtgym}, 6 Markov situations & 2 pools of 3 constant-skew quoters & 3 or 6 blocks (27 / 729) & calibration-locked best & 2{,}000 / 2{,}000; 5{,}000 fresh & 5\% of $|V_{\mathrm{quote}}|$ & risk-adjusted profit \\
Sequential inventory & multi-echelon inventory~\cite{barati2026invmgmt}, 30 periods & conservative, lean, standard & 3 or 5 blocks (27 / 243) & calibration-locked best & 200 / 100 seeds & 17.6 & net utility \\
One-shot inventory & 32 freshly generated configurations & 25 sensor--controller pairs & one choice & frozen fixed pair & development / 32 fresh $\times$ 10 seeds & -- & total reward \\
Building control & SustainGym BuildingEnv~\cite{yeh2023sustaingym}; 10 building types, 15 climates & modes or setpoints (21, 22, 23\,$^\circ$C) & 3 or 6 per day & ex-post best fixed & typical year, alternate days; actual years 2015--18 / 2019--22 (S3) & 5\% of $|\Vbf|$ & daily reward \\
Queueing & QGym~\cite{chen2024qgym} criss-cross; N-model & c$\mu$, c$\mu$Q, MaxPressure; N-model: class-0 priority in place of MaxPressure & 3 time blocks (27) & calibration-locked best & 100 / 200 seeds; 1{,}000 fresh & 49.6; 5\% & holding + switching cost \\
DAC & DACBench Theory~\cite{eimer2021dacbench}, LeadingOnes, $n\in\{50,100\}$ & $k\in\{1,2,4,8,16\}$ & 4 blocks (625) & best constant $k$ & 200 / 200; 100 / 100; 1{,}000 / 500 fresh & -- & evaluations \\
Finance & mbt\_gym, 8 situations; US portfolio returns & 3 quoting pools; 3 or 5 allocation rules & 3 blocks; 3 months & calibration-locked best & 2{,}000 / 2{,}000 / 5{,}000; later quarters & 5\%; 0.25 pp & profit; excess return \\
Language models (S5) & GSM8K, three solution segments & Qwen2.5 0.5B, 1.5B, 3B & 3 segments (27) & selected best model & 400 / 400 train problems; 600 test & 5\% of $|B|$ & correct $-$ token cost \\
Random populations (S6) & random markets and pools; random N-models & declared distributions & 3 or 6 blocks & as above & 400 + 200 configurations; 48 sampled & as above & as above \\
\bottomrule
\end{tabularx}
\end{table}}

\cameraonly{\subsection{Building control with the setpoint pool}
Figure~\ref{supp:fig:buildings} shows the calendar schedule and the frozen phase map by climate.

\begin{figure}[!htbp]
\centering
\includegraphics[width=\textwidth]{figures/f3_buildings.pdf}
\caption{Building control with the setpoint pool (typical year). (a)~Share of each climate's opportunity captured by an alternate-day cross-fitted calendar schedule (dark: the four climates with strong seasonal cooling) and by the frozen day-ahead selector (triangles); the dashed line marks half. (b)~Mean within-day switching value per day on days flagged by the frozen phase map and on days it assigns to a fixed controller.}
\label{supp:fig:buildings}
\end{figure}}

\subsection{Stress-test ladder in building control}
Table~\ref{supp:tab:stress} compares the managers under increasingly good weather forecasts.

\begin{table}[!htbp]
\centering
\caption{Stress test in building control (typical year): recovery of opportunity, O-weighted over the \vnum{st.material.n} non-seasonal climates with $\Opp\ge2\times$margin (seasonal climates in parentheses), by manager and weather information. Post-hoc aggregation of frozen studies; synthetic AR(1) forecast errors.}
\label{supp:tab:stress}
\tabnormal
\begin{tabular*}{\textwidth}{@{\extracolsep{\fill}}lcccc@{}}
\toprule
Manager \textbackslash\ forecast & none & 2\,$^\circ$C & 1\,$^\circ$C & perfect \\
\midrule
Calendar schedule & \vnum{st.cal.mat} (\vnum{st.cal.sea}) & & & \\
Causal fitted-Q & \vnum{st.Inone.mat} (\vnum{st.Inone.sea}) & \vnum{st.Itwo.mat} & \vnum{st.Ione.mat} & \vnum{st.Iperf.mat} (\vnum{st.Iperf.sea}) \\
Schedule-anchored & \vnum{st.B.mat} (\vnum{st.B.sea}) & & & \\
Recurrent PPO & \vnum{st.D.mat} (\vnum{st.D.sea}) & & & \\
Planner (exact model) & \vnum{st.Cpers.mat}$^\ast$ & \vnum{st.Ftwo.mat} & \vnum{st.Fone.mat} & 1 \\
\bottomrule
\end{tabular*}

\smallskip
{\tabdense $^\ast$Persistence forecast (yesterday's weather).}
\end{table}

\cameraonly{\subsection{Details moved from the main text}
\textbf{Building control, deployed modes.} In the small Tucson office the temperature rule of Supplement~C changes daily reward by \vnum{bld.stageD.router}. No material gain is possible in any of the eight climate--objective configurations of that building. In Tucson, the attainable value is at most \vnum{bld.stageD.overmargin} of the margin.

\textbf{Building control, setpoints.} Fitted-Q's shortfall against a planner with the exact model is \vnum{st.split.total}. Perfect forecasts close \vnum{st.split.fc.pct}\% of it, and the other \vnum{st.split.use.pct}\% lies in its use of information (descriptive; Table~\ref{supp:tab:stress}).

\textbf{Algorithm configuration.} The submitted version gave sampled gains over $k=1$: \vnum{st.j50.warrant} evaluations at $n=50$ and \vnum{st.j100.warrant} at $n=100$, with schedule shares of \vnum{st.j50.share}\% and \vnum{st.j100.share}\% and fitted-Q shares of \vnum{st.j50.fq}\% and \vnum{st.j100.fq}\%. The main text now gives exact values. For fitted-Q it adds the difference from the selected schedule, measured on the same fresh seeds, to that schedule's exact share, which removes the noise that both have in common. A theory rule that switches every iteration, outside the cadence, reaches \vnum{st.j100.theory}\% of the sampled gain at $n=100$, so the cadence limits further value.

\textbf{Language models.} At $\lambda=1$ the lower bound on the hindsight gap is \vnum{s5.Olo.l1} margins; we had predicted at least five. At $\lambda=0$ First-Large, designed for another task and pool, answers \vnum{s5.fl.acc} correctly against \vnum{s5.fix.acc} for the fixed model.

\textbf{Other studies.} In the finance study's market making, $\Wall<m$ holds in \vnum{fin.mm.sens1}, \vnum{fin.mm.sens25} and \vnum{fin.mm.sens10} of the \vnum{fin.mm.exactn} configurations at margins of 1, 2.5 and 10\%. The pool itself is the limit: it lies up to \vnum{fin.mm.pool.max} below unrestricted quoting. The study of actual weather years has \vnum{s3.testyears} test station-years; Honolulu has no station record. Fitted-Q's advantage over the calendar has a stable sign across test years in \vnum{s3.stable} climates; the one climate where it is not established, \vnum{s3.fq.miss}, has the least opportunity. In the non-seasonal climates with $\Opp\ge2m$, the anchored manager recovers \vnum{s3.ow.an} of the opportunity and PPO \vnum{s3.ow.ppo}. In language-model routing at $\lambda=1$, First-Large, designed for another task and pool, changes the outcome by \vnum{s5.fl.l1} per problem, fitted-Q by \vnum{s5.fq.l1}. In the random market-making population the hindsight gap was at least $3\Wall$ in \vnum{s6.sub.O3W.pct}\% of the sampled configurations with $\Wall>0$, short of the predicted 75\%. In that population \vnum{s6.mm.none.b3}\% have no material opportunity at 3 blocks and \vnum{s6.mm.none.b6}\% at 6. On the S6 subsample the median hindsight gap was \vnum{s6.sub.OW.med} times $\Wall$. On S8 the usual fixed-only reading called for a feedback router in \vnum{s8.dep.A.yes} configurations, \vnum{s8.dep.A.wrong} times wrongly. The mode router in building control recovered half the opportunity in \vnum{bld.mode.half} of \vnum{bld.mode.tested} unseen climates, and the frozen day-ahead selector matched the calendar in \vnum{bld.dayahead.calendar} of \vnum{bld.dayahead.tested}, both climates where the calendar gained nothing.

\textbf{Limits of the data.} The portfolio hold-out is public history, actual-year weather keeps typical solar radiation, and language-model trees are greedy batch generations (\vnum{s5.det.diff} of \vnum{s5.det.all} regenerated nodes differed).

}\arxivonly{\FloatBarrier}
\subsection{Portfolios}
On daily US returns~\cite{french2026datalibrary}, a manager chooses each month among equal weight~\cite{demiguel2009optimal}, momentum~\cite{jegadeesh1993returns}, inverse volatility, reversal and cash. The gap is \vnum{fin.pf.Om.min}--\vnum{fin.pf.Om.max}$\times$ the margin. No manager establishes a gain over fixed expert, schedule and calendar on \vnum{fin.pf.hold} later quarters (best \vnum{fin.pf.best} \vnum{fin.pf.best.ci}). Nor is a material gain excluded: simultaneous bounds for tested policies against fixed references, calendar included, leave it open in \vnum{s4.pf.simul} of 12 cases (\vnum{s4.pf.unadj} unadjusted). Supplement~C describes the data and \ftab{supp:tab:finance-pf} gives every case.

\cameraonly{\subsection{Scaling}
Complete enumeration needs $K^b$ trajectories per seed. Markov structure removes that cost: exact dynamic programming gives $\Vstar$ for finite partially observed models, market making, queueing networks with exponential clocks and dynamic algorithm configuration. Larger black-box classes need a proved relaxation, penalized information relaxations~\cite{brown2010information} that tighten $\Uh$, or an explicit unresolved verdict. For language-model agents, dynamic validity requires caching the generation tree (Section~\mainref{sec:llm}).}

\subsection{All studies and settings in tables}
\label{supp:details}
Table~\ref{tab:key} lists the studies with their codes, Table~\ref{tab:brackets} every setting, and Table~\ref{tab:procedures} the answers of the evaluation procedures to all three questions. In the words of Section~\ref{sec:domains}, the control is S1, the random sample S6 and the frozen test S8.

The labels of Table~\ref{tab:brackets} say where most of the attainable value lies, or of the hindsight gap where the former is unknown. They describe; the answers to the four questions are in Table~\ref{supp:tab:answers}. \textsc{none}: $\Wall$ or the hindsight gap is below $m$. \textsc{schedule} and \textsc{context}: a schedule, or one schedule per month, has at least half of it. Feedback value can still be material then: on actual years fitted-Q gains \vnum{cor.ac.fq.min}--\vnum{cor.ac.fq.max}$\,m$ more than the monthly schedules. \textsc{adaptive} and \textsc{remainder}: a schedule has less than half of an exact or a hindsight reference. \textsc{unresolved}: a material gain is neither shown nor excluded. \textsc{gain}: a one-shot choice with an established gain.

\begin{table}[!htbp]
\caption{Key to codes, with frozen predictions held out of those made (Supplement~H names those that failed). The finance study has no code; 6 of its 9 held (Supplement~D).}
\label{tab:key}
\centering\tabnormal
\begin{tabular*}{\columnwidth}{@{\extracolsep{\fill}}llcc@{}}
\toprule
Study & What it tests & Class & Held \\
\midrule
S1 & rules against exact truth, constructed control & E, X & \vnum{s1.hyp.supported}/\vnum{s1.hyp.total} \\
S2, S2b & exact queueing optima; simulator audit & E, X & \vnum{s2.hyp.supported}/\vnum{s2.hyp.total}, \vnum{s2b.hyp.supported}/\vnum{s2b.hyp.total} \\
S3 & building control on later weather years & P & \vnum{s3.pred.k}/\vnum{s3.pred.n} \\
S4 & re-analyses of stored outputs & R, X & -- \\
S5 & language-model routing & E & \vnum{s5.hyp.supported}/\vnum{s5.hyp.total} \\
S6 & prevalence in random populations & E, X & \vnum{s6.hyp.supported}/\vnum{s6.hyp.total} \\
S7 & evaluation procedures on S1 and S6 & R, E & \vnum{s7.hyp.supported}/\vnum{s7.hyp.total} \\
S7b & certified bounds, written after S7 & post hoc & -- \\
S8 & S7b rules on untouched configurations & C & \vnum{s8.hyp.supported}/\vnum{s8.hyp.total} \\
\bottomrule
\end{tabular*}

\smallskip
\footnotesize\raggedright Class: P prospective; C confirmatory (rules frozen first); E exploratory; R re-analysis; X post-hoc exact reference. Exact values of S1, S2 and S8 were known before the freeze.
\end{table}

\begin{table}[!htbp]
\caption{Every setting, grouped by finding. Exact gain: attainable value $\Wall=\Vstar-\Vbf$, where $\Vstar$ is computable. Hindsight gap: $\widehat U-\widehat B$, which need not be attainable. Both in the setting's own unit, with multiples of its margin $m$ where declared. Schedule share: $\Ws/\Wall$, or $(\widehat S-\widehat B)/(\widehat U-\widehat B)$ with hindsight only.}
\label{tab:brackets}
\tabdense
\setlength{\tabcolsep}{1.5pt}
\begin{tabular*}{\textwidth}{@{\extracolsep{\fill}}lllllllc@{}}
\toprule
Setting & Unit & Exact gain $\Wall$ & Hindsight gap & Schedule share & Tested manager & Label & Class \\
\midrule
\multicolumn{8}{@{}l}{\textit{Little switching opportunity (Section~\ref{sec:none})}} \\
Queueing, criss-cross & cost/episode & \vnum{s2.cc.W} (\vnum{s2.cc.Wm}$\,m$) & \vnum{qgym.O} (\vnum{qgym.margin}$\,m$) & \vnum{cor.cc.share} & none above fixed & \textsc{none} & E, X \\
Queueing, N-model & cost/episode & \vnum{s2.nm.W} (\vnum{s2.nm.Wm}$\,m$) & \vnum{s2.nm.O} ($<m$) & \vnum{cor.nm.share} & fitted-Q \vnum{s2.nm.fq} & \textsc{none} & E \\
Market making$^\S$ & margins & $<m$ in \vnum{fin.mm.none}/\vnum{fin.mm.exactn} & \vnum{fin.mm.Om.min}--\vnum{cor.mm.max}$\,m$ & -- & below $m$ over both & \textsc{none} (17/18) & E, X \\
Buildings, modes & reward/day & -- & \vnum{bld.stageD.O} (\vnum{bld.stageD.overmargin}$\,m$) & 0 & temp.\ rule \vnum{bld.stageD.router} & \textsc{none} & E \\
Random N-model & margins & median \vnum{s6.nm.medW}$\,m$ & -- & -- & -- & \textsc{none} (all) & E, X \\
\addlinespace
\multicolumn{8}{@{}l}{\textit{Schedules (one plan for all runs), or context schedules (one plan per month), capture most attainable value (Section~\ref{sec:schedule})}} \\
Sequential inventory & net utility & -- & \vnum{invseq.three.O} (\vnum{invseq.three.margin}$\,m$) & \vnum{invseq.three.share} & -- & \textsc{schedule} & E \\
DACBench, $n=50$ & evaluations & \vnum{cor.d50.W} (\vnum{da.dacW.50}$\,m^{e}$) & -- & \vnum{cor.d50.sel}\%$^{d}$ & fitted-Q \vnum{cor.d50.fq}\% & \textsc{schedule} & E, X \\
DACBench, $n=100$ & evaluations & \vnum{cor.d100.W} (\vnum{da.dacW.100}$\,m^{e}$) & -- & \vnum{cor.d100.sel}\%$^{d}$ & fitted-Q \vnum{cor.d100.fq}\% & \textsc{schedule} & E, X \\
Buildings, seasonal & margins & -- & \vnum{cor.ty.gap.min}--\vnum{cor.ty.gap.max}$\,m$ & 0; month \vnum{bld.T.cal.seasonal.min}--\vnum{bld.T.cal.seasonal.max} & fitted-Q \vnum{st.A.sea}$^\ddagger$ & \textsc{context} & E, R, P \\
Actual years, seasonal & margins & -- & \vnum{s3.sea.Om.min}--\vnum{s3.sea.Om.max}$\,m$ & 0; month \vnum{s3.sea.min}--\vnum{s3.sea.max} & fitted-Q \vnum{s3.sea.fq.min}--\vnum{s3.sea.fq.max} & \textsc{context} & P \\
\addlinespace
\multicolumn{8}{@{}l}{\textit{Bounded opportunity, partly recovered (Section~\ref{sec:stress})}} \\
Buildings, other & margins & -- & \vnum{cor.ty.gapo.min}--\vnum{cor.ty.gapo.max}$\,m$ & 0; month $\le$\vnum{bld.T.cal.other.max} & fitted-Q \vnum{st.A.mat}$^\ddagger$ & \textsc{remainder} & E, R, P \\
Actual years, other & margins & -- & \vnum{s3.oth.Om.min}--\vnum{s3.oth.Om.max}$\,m$ & 0; month $\le$\vnum{s3.oth.cal.max} & fitted-Q \vnum{s3.ow.fq}$^\ddagger$ & \textsc{remainder}$^{c}$ & P \\
One-shot inventory & total reward & -- & per case & -- & selector \vnum{inv9d.rec.min}--\vnum{inv9d.rec.max} & \textsc{gain} & C \\
\addlinespace
\multicolumn{8}{@{}l}{\textit{Bounded opportunity, no established gain (Section~\ref{sec:llm})}} \\
Language models & margins & -- & \vnum{cor.gap.l0}--\vnum{cor.gap.l3}$\,m$ & 0 & none above fixed & \textsc{remainder} & E \\
Portfolio (real data) & margins & -- & \vnum{fin.pf.Om.min}--\vnum{fin.pf.Om.max}$\,m$ & $\le$\vnum{fin.pf.share.max} & none established & \textsc{unresolved} & E, R \\
\addlinespace
\multicolumn{8}{@{}l}{\textit{All three patterns: exact grids, validation control, random population (Sections~\ref{sec:validation}, \ref{sec:prevalence})}} \\
Exact, two experts & net reward & $>0$ in \vnum{dense.pos}/\vnum{dense.cells} & -- & \vnum{ld.sched}\% & myopic VOI \vnum{dense.voc.mean} (\vnum{dense.voc.agg}) & grid & E \\
Exact, three experts & net reward & $>0$ in \vnum{three.pos}/\vnum{three.cells} & -- & \vnum{three.share.sched}\% & myopic VOI \vnum{three.voc.mean} (\vnum{three.voc.agg}) & grid & E \\
Control (S1) & margins & \vnum{s1.wm.min}--\vnum{s1.wm.max}$\,m$ & -- & -- & fitted-Q \vnum{s1.fq.min}--\vnum{s1.fq.max} & 3/2/19$^{a}$ & E, X \\
Random markets (S6) & margins & median \vnum{s6.mm.medW}$\,m$ & -- & \vnum{s6.mm.schedmat}\%$^{b}$ & fitted-Q \vnum{s6.sub.fq.min}--\vnum{s6.sub.fq.max} & \vnum{s6.mm.none}/\vnum{s6.mm.sched}/\vnum{s6.mm.adapt}\%$^{a}$ & E, X \\
\bottomrule
\end{tabular*}

\smallskip
\footnotesize\raggedright Labels: see text. Class: Table~\ref{tab:key}. $^{a}$Exact truth: \textsc{none} / \textsc{schedule} / \textsc{adaptive} (configurations, or percentage of configurations). $^{b}$Schedule-dominated ($\Ws\ge\Wall/2$) among configurations with $\Wall\ge m$. $^{c}$\textsc{context} in \vnum{s3.oth.sched} of these \vnum{s3.oth.n} climates (calendar share at least half). Random rows: $\Wall$ and labels over all configurations; fitted-Q over the sampled configurations with $\Wall\ge m$ (control: the \textsc{adaptive} ones). $^{d}$Exact share of the selected schedule. $^{e}$Margin of 5\% of the fixed value, set after acceptance. Tested managers: shares of the reference unless a unit is given; in grids, mean over cells (ratio of sums). $^\ddagger$Weighted by $\Opp$, post hoc. $^\S$Six of eight situations (18 configurations) have exact $\Vstar$; one is \textsc{schedule}. With a hidden regime, a full-information bound gives \textsc{none} for two pools and \textsc{schedule} for one; the Hawkes situation stays open. The gap excludes one configuration whose margin is almost zero (Section~\ref{sec:none}).
\end{table}

\begin{table}[!htbp]
\caption{Conclusions of four evaluation procedures on the same data, scored against exact truth at the declared margin: correct\,/\,wrong\,/\,unresolved on opportunity ($\Wall$), feedback ($\Wa$) and deployment ($D$, the gain of the exact optimum over the selected expert and schedule).}
\label{tab:procedures}
\centering\tabnormal
\begin{tabular*}{\columnwidth}{@{\extracolsep{\fill}}llcccccc@{}}\toprule
 & & \multicolumn{3}{c}{S6 random (48)} & \multicolumn{3}{c}{S8 frozen rules (96)} \\
\cmidrule(lr){3-5} \cmidrule(l){6-8}
Procedure & Reading & $\Wall{\ge}m$ & $\Wa{\ge}m$ & $D{\ge}m$ & $\Wall{\ge}m$ & $\Wa{\ge}m$ & $D{\ge}m$ \\ \midrule
Fixed only & usual & 48/0/0 & 39/9/0 & 39/9/0 & 95/0/1 & 90/5/1 & 90/5/1 \\
+ schedule & usual & 48/0/0 & 33/0/15 & 33/0/15 & 95/0/1 & 80/0/16 & 80/0/16 \\
+ hindsight & usual & 18/30/0 & 39/9/0 & 39/9/0 & 63/33/0 & 90/5/1 & 90/5/1 \\
\orch{} & usual & 18/0/30 & 33/0/15 & 33/0/15 & 61/0/35 & 80/0/16 & 80/0/16 \\
\midrule
Fixed only & certified & 13/0/35 & 0/0/48 & 0/0/48 & 54/0/42 & 0/0/96 & 0/0/96 \\
+ schedule & certified & 13/0/35 & 3/0/45 & 3/0/45 & 54/0/42 & 29/0/67 & 43/0/53 \\
+ hindsight & certified & 18/0/30 & 5/0/43 & 5/0/43 & 61/0/35 & 7/0/89 & 7/0/89 \\
\orch{} & certified & 18/0/30 & 9/0/39 & 9/0/39 & 61/0/35 & 38/0/58 & 52/0/44 \\
\bottomrule\end{tabular*}

\smallskip
\footnotesize\raggedright S8 is a case-control sample. Certified rules were frozen before S8; $D$ uses the corrected deployment rule (see text).
\end{table}

\subsection{Intervals and counts behind Section~\ref{sec:domains}}
\label{supp:intervals}
Section~\ref{sec:domains} gives the main numbers. These are the others that the proceedings version reports.

\textbf{Validation.} No claim of a material gain was false. We count how often \orch{} certified a gain over the selected expert and schedule where one of at least $m$ exists, that is, where $D\ge m$. In the control (S1) it certified \vnum{s1.v1.room} of \vnum{s1.room}, and all \vnum{s1.room2} with $D\ge2m$; \vnum{s1.noroom} configurations offer no such gain. In the random sample (S6) it certified \vnum{s6.sub.pow.k} of \vnum{s6.sub.pow.n}, and all \vnum{s6.sub.pow2.n} with $D\ge2m$; \vnum{s6.sub.noroom} offer none.
The one miss in S1 has a gain of $\vnum{s1.miss.m}\,m$. The random sample holds \vnum{s6.sub.none} configurations labeled \textsc{none}, \vnum{s6.sub.sched} labeled \textsc{schedule} and \vnum{s6.sub.adapt} labeled \textsc{adaptive}. The hindsight bound alone recognized \vnum{s6.sub.hindnone} of the \vnum{s6.sub.none}. In the frozen test, \vnum{s8.none.unres} of the \vnum{s8.none.n} configurations without opportunity stay open. Among random market-making configurations, \vnum{cor.lab.k} of the \vnum{cor.lab.n} labeled \textsc{schedule} also have material feedback value: the label says where most of the value lies, no more.

\textbf{Queueing and inventory.} The hindsight gap of the criss-cross network has the 95\% interval [\vnum{cor.qgap.lo}, \vnum{cor.qgap.hi}]. Of its attainable value, feedback contributes \vnum{s2.cc.WA}. In inventory the schedule gains \vnum{invseq.three.O} (\unum{inv3.gain.ci}) with 3 blocks and \vnum{invseq.five.O} (\unum{inv5.gain.ci}) with 5.

\textbf{Algorithm configuration.} The best schedule reaches \vnum{cor.d50.best}\% of the attainable value at $n=50$ and \vnum{cor.d100.best}\% at $n=100$.

\textbf{Buildings.} With the deployed modes, the hindsight gap of the small office is \vnum{bld.stageD.pct}\% of the fixed value and lies below the declared margin of \vnum{bld.stageD.margin}. The temperature rule loses value in all \vnum{bld.router.harmful} types. With setpoints, \vnum{bld.T.material} of \vnum{bld.types} types offer a material gain of \vnum{bld.T.minpct}--\vnum{bld.T.maxpct}\%. The calendar captures at most \vnum{bld.T.cal.other.max} of the hindsight gap in the other \vnum{bld.climates.other} climates. On measured weather the calendar captures \vnum{s3.sea.min}--\vnum{s3.sea.max} in the seasonal climates. A simpler plan with one constant setpoint per month captures \vnum{cor.ac.mc.min}--\vnum{cor.ac.mc.max}. Outside them fitted-Q gains $\vnum{cor.ac.fqo.min}$ to \vnum{cor.ac.fqo.max} margins over the calendar.

\textbf{Language models.} The selected schedule uses the \vnum{s5.fix.l0} model throughout at $\lambda=0$ and 1 and the \vnum{s5.fix.l3} model at $\lambda=3$. The schedule that is best on the test problems gains at most \vnum{cor.llm.best} margins there. At $\lambda=0$ a material gain of some schedule is excluded. It is not excluded at $\lambda=1$ and $\lambda=3$, where both upper bounds are \vnum{cor.llm.up1} margins.

\FloatBarrier
\section{Using \orch{} for Replication and in New Areas}
\label{supp:scope}
\textbf{Status.} This supplement was added after acceptance. It is a guide, not evidence.

\textbf{What the package replicates.} Many papers report that a router or manager beat a single expert, or could. When the outcome of every expert on every task is public, the package \texttt{orch2act} can check this without running a model again.
\begin{enumerate}
\item \emph{Is there room?} The hindsight bound shows whether any router over these experts could gain the margin.
\item \emph{Does the published router gain it?} Its choices, or its outcomes, are compared with the best fixed expert, with intervals.
\item \emph{Would something simpler do?} A lookup rule, such as one expert per benchmark, or a schedule fixed before the run, may gain as much.
\end{enumerate}
It cannot recreate outcomes, repair a biased benchmark or show that a new router would fail.

\textbf{How to re-audit published results.}
\begin{enumerate}\setlength\itemsep{0pt}
\item Fix the margin and the pool before computing gains. A pool chosen as the best entries of a leaderboard is already selected on the same tasks.
\item Arrange the released outcomes as one row per task and one column per expert, with costs in the same units. Count dropped tasks and experts.
\item Name the clusters: questions of one document, issues of one repository, splits of one dataset.
\item Check that the router used only what was known at decision time. If tasks share a time period, split by time. In our audit of M4 a random split turned a gain of zero into a clear one (Table~\ref{supp:tab:past}).
\item Add the simple rule that the router should beat, fitted on other tasks.
\item Pin the package version and store it with the checksum of the data and the report.
\end{enumerate}
\noindent\begin{minipage}{\textwidth}
For a table \texttt{outcomes.csv} with a column \texttt{task} and one column per expert, the audit is
\begin{verbatim}
  pip install "orch2act==0.1.0" pandas

  import pandas as pd
  from orch2act import audit
  table = pd.read_csv("outcomes.csv", index_col="task")
  audit(table, relative_margin=0.05).summary()
\end{verbatim}
\end{minipage}
\medskip

The guide \path{docs/REPLICATION.md} in the package has tested recipes for released tables, published routers, repeated runs, data streams and simulators.

\textbf{Where it applies.} When an expert is chosen once per task, the function \texttt{audit} separates choosing per task from always using one expert, and nothing finer. We have audited language-model routing, algorithm selection, forecasting and tabular learning in this way (Supplement~\ref{supp:benchmarks}). When experts can be switched during a run, the schedule is the comparison most often left out. If a choice changes what comes next, every sequence must be run (\emph{census}: \texttt{audit\_simulator}, \texttt{audit\_schedules}); otherwise one run that logs all experts is enough (\emph{additive}: \texttt{audit\_additive}). We have tested controllers, algorithm configuration and language models that continue each other's text (Section~\ref{sec:domains}), and one multi-agent case (Supplement~\ref{supp:agent}). Table~\ref{supp:tab:areas} lists areas that we have not tried but where the data or simulators for an audit exist.

\begin{table}[!htbp]
\centering
\caption{Proposed areas, none of them audited yet. Upper part: one choice per task. Lower part: repeated choices.}\label{supp:tab:areas}
\tabnormal\tabwrap
\begin{tabularx}{\textwidth}{@{}Y{0.85}Y{0.95}Y{1.1}Y{1.1}@{}}
\toprule
Area & Experts and task & Outcomes or function & Main trap\\
\midrule
Software agents & agents; repository issue & SWE-bench~\cite{jimenez2024swebench}: resolved issues of each submission & pool picked from the leaderboard; one run per issue\\
Language-model evaluation & models; test question & HELM~\cite{liang2023helm}: statistics per instance & models scored on different subsets\\
Machine translation & systems; segment & WMT human ratings~\cite{freitag2021experts} & raters differ; segments share a document\\
Search & retrieval methods; query & TREC runs and relevance judgments & often about 50 queries, too few for a small margin\\
Human--AI teams & a model and human readers; case & labels of each reader~\cite{mozannar2020consistent} & the reader's time is a cost; readers may set the reference\\
Tool selection & tools, including no tool; request & success minus call cost & live tools change\\
\addlinespace
Forecasts or signals on a stream & models; each period & additive, if acting does not move the data & one stream is one observation\\
Model cascades & models by cost; each step & census & a schedule fixes the depth\\
Skills in robotics & policies; $k$ steps & census in a simulator & results hold for the simulator\\
Traffic signals and dispatching & signal plans or rules; each period & census in a simulator & demand must be replayed from the same seed\\
\bottomrule
\end{tabularx}
\end{table}

\textbf{Where not to use it.} The audit needs the outcome of \emph{every} expert on \emph{every} task or sequence. Logs that record only the expert that was chosen, as most deployed systems keep, do not suffice; estimating the missing outcomes is a different problem~\cite{voloshin2021empirical}. A \emph{skip} concerns the pool and the tasks that were audited. Adding an expert or changing the tasks requires a new audit. The modules inside a mixture-of-experts model are not covered either, because later modules depend on earlier ones.

\FloatBarrier
\section{Audits of Public Benchmarks}
\label{supp:benchmarks}
\textbf{Status.} This supplement has two parts: solvers and language models, then forecasting and tabular learning. The first part was added for the extended version. It was not part of the peer-reviewed paper, and no claim of the main text rests on it. We fixed its protocol and four predictions before we audited any of these data, but we knew both benchmarks and published routing results on them in general terms. All four predictions held.

\textbf{Changed intervals.} We recomputed all intervals after we had corrected the package. They are now reliable for few or skewed groups, allow for kinds of tasks that are missing by chance, and use an exact limit where few right-or-wrong outcomes tell two choices apart. In short: with $n$ tasks and $k$ choices, a kind of task that makes up a share $u=1-(0.025/k)^{1/n}$ of all tasks can be missing by chance, so no limit is closer to the estimate than $u$ times a typical large gap between choices in the data. If fewer than 30 tasks show a gain and the largest possible gain is known, the limit is that gain times the Clopper--Pearson limit for the share of such tasks. The file \path{docs/METHOD.md} of the package gives every formula. One of the 83 decisions changed: the forest on monthly M4 series is no longer shown to gain the margin.

\textbf{Question.} The main text shows that a manager may gain little of a large hindsight gap. We ask whether the same happens in pools that others study. Here every task is a single decision, so the schedule reference coincides with the best fixed expert, and only two statements are possible: hindsight leaves less than the margin (\emph{skip}), or a tested router gains it (\emph{pursue}). Everything else is \emph{unresolved}. The margin is 5\% of the best fixed expert's absolute mean utility, and intervals are 95\% bootstrap intervals from the package.

\textbf{Solvers.} ASlib~\cite{bischl2016aslib} records the runtimes of algorithm portfolios. We audit all 32 scenarios that measure runtime (duplicates with algorithm features excluded). Utility is minus the PAR10 score in units of the cutoff. The router is a random forest with fixed settings on ASlib's folds, and it pays for its features where their cost is recorded.

\textbf{Language models.} RouterBench~\cite{hu2024routerbench} records scores and costs of 11 models on 36{,}497 prompts. We audit all prompts together and each of the 8 benchmark families with at least 300 prompts, at price weights 0, 10 and 100 per dollar. The router averages the outcomes of the 40 most similar training prompts (TF-IDF, five folds). For all prompts together we add a lookup router that knows only which benchmark a prompt came from.

\begin{figure}[!htbp]
\centering
\includegraphics[width=\textwidth]{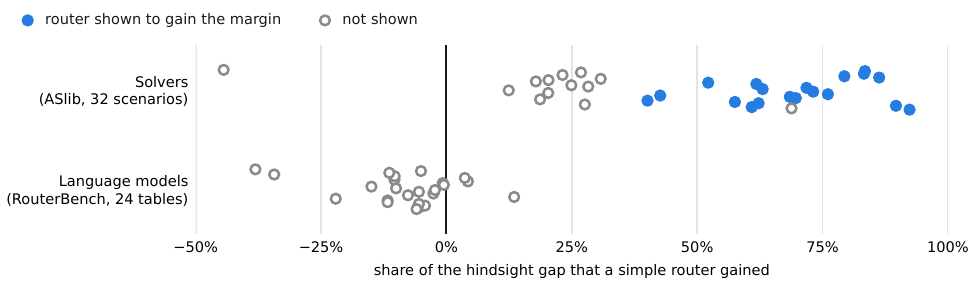}
\Description{Strip plot of the share of the hindsight gap that a simple router gained. For solvers, 19 of 32 scenarios are shown to gain the margin, with shares from 40 to 93 percent. For language models, all 24 tables lie between minus 38 and 14 percent and none is shown to gain the margin.}
\caption{Hindsight leaves room in both benchmarks; only one of them rewards a simple router. Each point is one audited table.}
\label{supp:fig:routing}
\end{figure}

\textbf{Result.} Hindsight leaves room of at least the margin (lower interval end) in all 32 solver scenarios and in 22 of the 24 single-family model tables. Judged by the gap alone, a router would pay almost everywhere. Judged by tested routers, it does not (Figure~\ref{supp:fig:routing}). The forest is shown to gain the margin in 19 of 32 solver scenarios and closes a median 59\% of the gap. The nearest-neighbor router does so in none of the 24 model tables, and in 22 of them the interval for its gain lies entirely below the margin.

With all prompts together and price weight 0, hindsight promises 0.131 in score, while the nearest-neighbor router loses 0.006 against always using the best model. At price weight 100 it gains 0.050, more than the margin. The lookup router gains 0.049 without reading the prompt, so this gain comes from choosing a model per benchmark and needs no router per prompt.

\textbf{Limits.} The result concerns these routers. A better one could close more of the language-model gap, which is why these tables read \emph{unresolved} and not \emph{skip}. Each model answered each prompt once, so part of the hindsight gap may be luck in sampling. Intervals treat the fitted routers as given and are not corrected across tables. The two routers differ, as do the inputs they read, so the contrast describes the benchmarks as commonly used and not solvers and language models in general. Code and protocol are in the \texttt{benchmarks} directory of the package.

\subsection*{Two More Areas: Forecasting and Tabular Learning}
\textbf{Status.} This second part tests whether outcomes released in areas we did not study can be audited as they are. Protocol and five predictions were committed before any gain was computed; four predictions held. The published ranking of M4 was known to us.

\textbf{Data.} \emph{Forecasting:} the 12 reference methods of the M4 competition~\cite{makridakis2020m4} on its 100{,}000 series, scored by MASE. Our scores reproduce the published averages. One router looks up the best method of each domain; the other is a random forest on eight features of the training series. Both are fitted on other series in five random folds. \emph{Tabular learning:} the default configurations of 13 model families in TabArena~\cite{erickson2025tabarena} on 51 datasets with 9 splits each. Errors are divided by the median error on the dataset, and datasets are resampled whole. The router takes the family with the lowest validation error, the usual rule in automated machine learning.

\textbf{Result.}
\begin{itemize}
\item \emph{Tabular learning.} Choosing by validation error gains 0.028 [$-$0.147, 0.113] over always using CatBoost, with a margin of 0.047. The hindsight gain itself is only 0.063 [0.037, 0.353], so the predicted room of one margin was not shown: this prediction failed. In the 13 regression datasets the hindsight gain, 0.013, is below the margin, but 13 datasets are too few to exclude more: a kind of dataset could be missing.
\item \emph{Forecasting.} Hindsight leaves several margins at every frequency. The domain lookup is never shown to gain the margin. The forest is shown to gain it for yearly series, and for monthly series if one ignores that extreme series may be missing. In a few M4 series the methods' errors differ by more than 1{,}000 MASE; the average over all series is below 3.3 for every method. The audit allows for a missing series of that kind, hence the wide limits for weekly and daily series.
\end{itemize}

\textbf{Why the forecasting gains do not count.} The forest's yearly error, 2.96, would have beaten the winner of the competition, 2.98. A gain of this size is not credible for eight features. Most yearly series end in the same few years, so with random folds the forest learned which methods did well in the very years it was scored on. After the audits we therefore ran a check that the protocol did not contain. We scored the forest on the later half of the series and trained it in two ways: on series of the same period, and on equally many series whose test period had already ended (Table~\ref{supp:tab:past}). With past data only, the gain is gone for yearly series ($-$0.031 [$-$0.068, 0.024]) and monthly series ($-$0.005 [$-$0.040, 0.000]), and it stays far below the margin for quarterly series. Earlier series may also differ in kind from later ones, so the size of the leak is uncertain. Either way, the frozen audit is no evidence that the forest would gain in real use.

\begin{table}[!htbp]
\centering
\caption{Post hoc check: gain of the forest over the best fixed method on the later half of the series, by training data. The two training sets have the same size.}
\label{supp:tab:past}
\tabnormal
\begin{tabular*}{\textwidth}{@{\extracolsep{\fill}}llrrrcl@{}}
\toprule
Series & Trained on & Series scored & Series trained on & Margin & Gain & Decision\\
\midrule
yearly & same period & 11,612 & 4,608 & 0.154 & 0.207 [0.170, 0.249] & pursue\\
yearly & past only & 11,612 & 4,608 & 0.154 & $-$0.031 [$-$0.068, 0.024] & unresolved\\
quarterly & same period & 15,438 & 4,190 & 0.056 & 0.039 [$-$0.016, 0.050] & unresolved\\
quarterly & past only & 15,438 & 4,190 & 0.056 & 0.017 [$-$0.038, 0.028] & unresolved\\
monthly & same period & 31,959 & 7,215 & 0.044 & 0.039 [0.004, 0.044] & unresolved\\
monthly & past only & 31,959 & 7,215 & 0.044 & $-$0.005 [$-$0.040, 0.000] & unresolved\\
\bottomrule

\end{tabular*}
\end{table}

\textbf{What the audit cannot see.} The audit takes a router's choices as given. It cannot detect that they were fitted on information that was not available at decision time, so this needs a separate check.

\textbf{Limits.} Starting dates in M4 are partly approximate. Domains and features are simple, and a better router could gain more. The M4 experts are the reference methods, not the best submissions. TabArena's defaults were not tuned. Results are not corrected across tables.

\textbf{All tables.} The folder \path{package/benchmarks/results} of the archive~\cite{barati2026artifact} lists every audit: 32 ASlib scenarios, 27 RouterBench tables, forecasting and tabular learning.

\FloatBarrier
\section{Scale, Transfer and Published Benchmarks with Known Optima}
\label{supp:scale}
\textbf{Status.} This study was added after acceptance and is not part of the peer-reviewed paper. It answers three requests of the reviewers: a method that does not list all schedules, a second population, and the cost per certified decision. Its protocol, code and seven predictions were committed before the runs. Five predictions held. The one on certified inventory problems failed (72\% instead of at least 75\%, see below). The one on cost held in the first run but not with the released package, whose safer limits take longer to compute.

\textbf{When schedules need not be listed.} Suppose earlier choices change neither later rewards nor later observations, apart from a cost $c$ per change of expert. The value of a sequence is then a sum, $J(\omega,\sigma)=\sum_t x_{t,\sigma_t}(\omega)-c\,\#\{t:\sigma_t\ne\sigma_{t-1}\}$. One run per seed that logs the reward of every expert at every decision determines the value of all $K^T$ sequences. Dynamic programming over decisions and experts then gives the best schedule on any set of seeds and the hindsight maximum of each seed.

\textbf{The grouped bound.} Feedback value needs an upper bound on the best schedule. Split the $n$ evaluation seeds into $G$ groups. In group $g$, let $\bar V_g(\pi)$ be the average return, less any payments for information, of a manager trained on other seeds and $\bar J_g(\sigma)$ that of schedule $\sigma$. Define
\[
D_g(\pi)=\bar V_g(\pi)-\max_{\sigma}\bar J_g(\sigma).
\]
An average maximum is at least the maximum of the averages, so $\mathbb{E}\,\max_\sigma\bar J_g(\sigma)\ge\Vol$ and
\[
\mathbb{E}\,D_g(\pi)\le V(\pi)-\Vol\le\Vstar-\Vol=\Wa.
\]
The groups are independent. A one-sided Student interval over $D_1(\pi),\dots,D_G(\pi)$, corrected only for the number of managers, therefore gives a lower bound on feedback value. The argument is the one that Mak et al.~\cite{mak1999monte} use to judge solutions of stochastic programs. The bound needs no correction for the number of schedules, and it is paired: manager and schedules meet the same seeds. With a census instead of additive rewards it applies as well. Small groups inflate the maximum and make the bound conservative; $G=20$ throughout.

\textbf{Populations.} \emph{Scale:} 900 random problems with 3, 5 or 10 experts and 6 to 100 decisions, up to $10^{100}$ schedules. A hidden regime follows a Markov chain and is seen one step late; rewards depend on expert, season and regime. \emph{Transfer:} 500 random inventory problems with three $(s,S)$ ordering policies, six blocks, seasonal and regime-dependent demand. Orders change the stock that the next expert inherits, so all 729 schedules are simulated and the rules of Section~\ref{sec:validation} are used unchanged. Dynamic programming gives every exact value in both populations. The margin is 5\% of the best fixed expert (scale) or of unrestricted ordering (transfer).

\begin{figure}[!htbp]
\centering
\includegraphics[width=\textwidth]{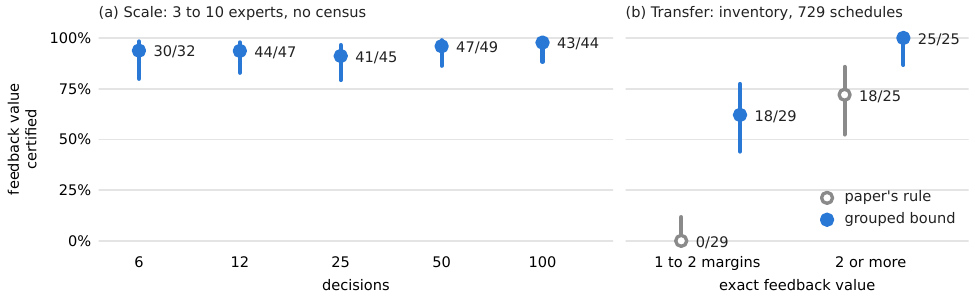}
\Description{Two panels of certified shares with 95 percent intervals. Scale: 30 of 32, 44 of 47, 41 of 45, 47 of 49 and 43 of 44 configurations with feedback value are certified at 6, 12, 25, 50 and 100 decisions. Transfer: the paper's rule certifies 0 of 29 with one to two margins and 18 of 25 with two or more, the grouped bound 18 of 29 and 25 of 25.}
\caption{Share of configurations with material feedback value in which it was certified, with 95\% Wilson intervals. (a)~Grouped bound without listing schedules. (b)~The paper's rule and the grouped bound on the same inventory problems.}
\label{supp:fig:scale}
\end{figure}

\begin{table}[!htbp]
\caption{Certified answers against exact truth at the declared margin (correct\,/\,wrong\,/\,unresolved), and correct answers per CPU-hour on one core.}
\label{supp:tab:scale}
\centering\tabnormal
\begin{tabular*}{\textwidth}{@{\extracolsep{\fill}}llcccrrr@{}}
\toprule
 & & \multicolumn{3}{c}{Answers} & \multicolumn{3}{c}{Correct per CPU-hour}\\
\cmidrule(lr){3-5}\cmidrule(l){6-8}
Population & Procedure & Opportunity & Feedback & Deployment & Opp. & Feedb. & Depl.\\
\midrule
Scale (900) & Fixed only & 344/0/556 & 0/0/900 & 0/0/900 & 27{,}458 & 0 & 0\\
 & Plus hindsight & 365/0/535 & 21/0/879 & 21/0/879 & 19{,}591 & 1{,}127 & 1{,}127\\
 & \orch{} & 365/0/535 & 230/0/670 & 232/0/668 & 11{,}157 & 7{,}031 & 7{,}092\\\addlinespace
Transfer (500) & Fixed only & 139/0/361 & 0/0/500 & 0/0/500 & 3{,}953 & 0 & 0\\
 & Plus hindsight & 305/0/195 & 166/0/334 & 166/0/334 & 3{,}429 & 1{,}867 & 1{,}867\\
 & \orch{} & 305/0/195 & 240/0/260 & 265/0/235 & 1{,}940 & 1{,}527 & 1{,}686\\
\bottomrule

\end{tabular*}
\end{table}

\textbf{Results.} No answer was wrong in the 1{,}400 configurations (Table~\ref{supp:tab:scale}). The table uses the corrected verdict V1, which needs a lower bound at the margin. The protocol was frozen with the earlier rule, which compared the estimated gain with $m$. Under it, 2 of the 900 deployment answers in the scale population were wrong, with exact gains of 0.99 and 0.97 margins, and 239 instead of 232 were right. In repeated audits of development problems just below the margin the earlier rule erred in 4.3\% of 899 cases, the lower bound in none, and the feedback rule in 0.1\%.

Scale did not weaken certification. The grouped bound certified 205 of the 217 configurations with feedback value, and 43 of 44 at 100 decisions (Figure~\ref{supp:fig:scale}a). On the 12 smallest problems with feedback value, where the census is also feasible, it certified all 12 and the census rule 4. The absence of feedback value stays hard to show: from 25 decisions on, only 13 of the 402 configurations without it were settled, because the hindsight bound grows loose.

The paper's rule transferred without a wrong answer but with little power. It certified 18 of the 54 inventory problems with feedback value. All 18 are among the 25 with two margins or more (72\%; we had predicted at least 75\%). The grouped bound certified 43 of the same 54, none wrong. With a census a simpler rule does as well: take the smallest lower bound of a manager's paired gain over each schedule on the same seeds. The truly best schedule is among those compared, so this bound also needs no correction for the number of schedules. We added it after the runs; it certified 44 of the 54, none wrong. Wherever managers can be run on the evaluation seeds, we recommend this \emph{paired bound} with a census and the grouped bound without one.

\textbf{Schedule value.} We later added a rule for the question whether a schedule gains the margin over the best expert (Supplement~H, Table~\ref{supp:tab:ws}) and committed three predictions before running it on both populations with the same seeds; the exact values were known. All three held. No answer of the 1{,}400 was wrong, and the rule answered ``yes'' in every problem with $\Ws\ge2m$ (91 and 38). In contrast to feedback value, schedule value is therefore settled in nearly every problem, even with 100 decisions and ten experts.

\textbf{Cost.} Listing schedules dominates in the transfer population: the full protocol takes four times the CPU time of an evaluation with managers and fixed experts alone. Without a census the schedule reference costs little. At 10 experts and 100 decisions a full audit takes a median of 0.3 CPU seconds. In the transfer population the released version settles fewer feedback questions per CPU-hour than fixed plus hindsight (1{,}527 against 1{,}867, Table~\ref{supp:tab:scale}), though 240 instead of 166 in all. In the scale population it settles more per CPU-hour (7{,}031 against 1{,}127).

\begin{table}[!htbp]
\caption{Answers on feedback value for two published benchmarks with known optima: yes / no / unresolved. ``Largest'' is the largest exact feedback value in margins, ``material'' the number of audits in which it is at least one margin, ``wrong'' the wrong answers to all four questions with both rules.}
\label{supp:tab:known}
\centering\tabnormal
\begin{tabular*}{\textwidth}{@{\extracolsep{\fill}}lrrrrccr@{}}
\toprule
Problems & Margin & Audits & Largest & Material & Census rule & Paired bound & Wrong\\
\midrule
DACBench, published & 5\% & 20 & 0.28 & 0 & 0/20/0 & 0/20/0 & 0 \\
DACBench, published & 1\% & 20 & 1.41 & 20 & 0/0/20 & 12/0/8 & 0 \\
LeadingOnes, random & 5\% & 60 & 0.28 & 0 & 0/60/0 & 0/60/0 & 0 \\
LeadingOnes, random & 1\% & 60 & 1.40 & 3 & 0/26/34 & 3/26/31 & 0 \\
QGym criss-cross & 5\% & 10 & 0.06 & 0 & 0/10/0 & 0/10/0 & 0 \\
QGym criss-cross & 1\% & 10 & 0.28 & 0 & 0/0/10 & 0/0/10 & 0 \\
criss-cross, random & 5\% & 60 & 0.18 & 0 & 0/28/32 & 0/28/32 & 0 \\
criss-cross, random & 1\% & 60 & 0.90 & 0 & 0/10/50 & 0/10/50 & 0 \\
\bottomrule

\end{tabular*}
\end{table}

\textbf{Published benchmarks with known optima.} Our populations are synthetic, so we also tested the rules elsewhere. On two published benchmarks of the paper the best block-entry manager is known exactly: DACBench's LeadingOnes task and QGym's criss-cross network. We ran the rules of the released package on both, ten times each with new seeds, and on 60 random LeadingOnes tasks (30--100 bits, three radii) and 60 random criss-cross networks. We simulated the two Markov chains that the paper checked against the packages, not the packages; in the network a choice acts at once instead of at the next event. Each audit has 4{,}000 selection, 20{,}000 census and 20{,}000 fresh runs, and two managers, fitted-Q and a threshold rule; the optimal policy is not among them.

We asked all questions at 5\% of the best expert's value, as in the paper, and at 1\%. The protocol and six predictions were committed first; we knew the exact values of the published instances and had run a small pilot.

No answer was wrong: \vnum{ko.set.census} answers were settled with the rules of the paper and \vnum{ko.set.paired} with the paired bound (Table~\ref{supp:tab:known}). At 5\% no problem has material feedback value. The rules never claimed one and excluded it in \vnum{ko.wide.no.census} of \vnum{ko.n} audits, among them all on the published instances. We had predicted 80\%, so at 79\% this prediction failed; the other five held. A schedule was certified in all \vnum{ko.plan.n} LeadingOnes audits in which it gains at least 1.25 margins. 

At 1\%, feedback is worth 1.41 margins in DACBench with 50 bits and 1.03 with 100. The paired bound certified it in all ten and in two of ten audits, the census rule in none. A gain over the best expert alone, read as feedback value, was wrong in all \vnum{ko.trap} LeadingOnes audits with opportunity of at least 1.25 margins but no material feedback value. The usual reading of \orch{} was never wrong and found \vnum{ko.simple.right} of the \vnum{ko.fine.fb} values at 1\%, the paired bound \vnum{ko.fine.paired}.

\textbf{Limits.} The scale result needs rewards that add up and logs of what every expert would have earned. Large pools whose choices change later rewards remain open. The first two populations are synthetic and were declared by us, the published benchmarks have little feedback value, and the managers know the structure of the problem.

\FloatBarrier
\section{Near the Margin: Error Rates and a Tighter Bound}
\label{supp:threshold}
\textbf{Status.} This study was added after acceptance and is not part of the peer-reviewed paper. It addresses two gaps in the validation. First, no configuration of S8 tests the feedback rule near its threshold (part 1). Second, most answers stay open because the hindsight bound is loose (part 2). Parts 3 and 4 were added later. Protocol, code and predictions of parts 1 and 2, of part 3 and of part 4 were committed before the respective runs.

\textbf{The adjusted bound.} Hindsight profits from luck: per seed it picks the sequence whose noise happened to be favorable. Part of this luck can be removed when the one-step transition probabilities of the simulator are known. Let $q_t$ be the state after $t$ steps, $e_t$ the expert in charge, $r_t$ the reward and $h(t,q)$ any function that equals the terminal reward at the end. Replace the return by
\[
A=h(0,q_0)+\sum_t\Bigl(\mathbb{E}\bigl[r_t+h(t{+}1,q_{t+1})\mid q_t,e_t\bigr]-h(t,q_t)\Bigr).
\]
For every manager that does not see the future, the difference between $A$ and the return is a sum of terms with conditional mean zero. Every schedule and every such manager therefore keeps its expected value, and $\mathbb{E}\max_\sigma A(\sigma)$ still bounds $\Vstar$ from above. The construction is the penalized information relaxation of Brown et al.~\cite{brown2010information}. With $h$ equal to the optimal value function the bound is tight for managers that observe the state $q_t$; a poor $h$ loosens it but never invalidates it. We take $h$ quadratic in inventory, fitted to 4{,}000 simulated runs of fitted-Q on separate seeds. The same scores also reduce the variance of the grouped lower bound of Supplement~\ref{supp:scale}, to a median of \vnum{thr.var} of the original.

\textbf{The two rules for feedback value, stated.} Let $\pi_1,\dots,\pi_k$ be causal managers fixed before the evaluation seeds $\omega_1,\dots,\omega_n$ are drawn. Let $R_j(\omega)=J(\omega,\sigma^{\pi_j}(\omega))-c_j(\omega)$ be the return of $\pi_j$ on seed $\omega$ less what it pays for information there, so that $\mathbb{E}\,R_j=V(\pi_j)$. For each schedule $\sigma$ let $L_{j\sigma}$ be a one-sided lower confidence limit, at level $\alpha/k$, for the mean of the paired differences $R_j(\omega_i)-J(\omega_i,\sigma)$. The \emph{paired bound} is
\[
L=\max_{j}\ \min_{\sigma\in\Sigma_{\mathcal{C}}} L_{j\sigma},\qquad\text{and}\qquad \Pr(L>\Wa)\le\alpha
\]
whenever each limit has its nominal coverage. For the proof, let $\sigma^\star$ be a best schedule. Then $\min_\sigma L_{j\sigma}\le L_{j\sigma^\star}$, and the mean of the differences with $\sigma^\star$ is $V(\pi_j)-\Vol\le\Wa$. So $L>\Wa$ requires that $L_{j\sigma^\star}$ exceeds the mean it bounds for some $j$, which has probability at most $\sum_j\alpha/k=\alpha$. We need not know $\sigma^\star$, and the number of schedules does not enter; the argument is of the intersection--union type. The managers tested here and in Supplements~\ref{supp:scale}, \ref{supp:agent} and~\ref{supp:answers} buy no information, so $c_j=0$ and the reported numbers are those of the plain returns. A study whose managers do pay must subtract the payments run by run.

The \emph{census rule} Q3 of the paper instead subtracts an upper limit on the best schedule, simultaneous over all $|\Sigma_{\mathcal{C}}|$ schedules at level $\alpha/2$, from a lower limit on the best manager on other seeds, simultaneous over $k$ managers at level $\alpha/2$. The census rule is valid too, but it pays for the number of schedules and gains nothing from common random numbers. Table~\ref{supp:tab:tworules} compares them.

\begin{table}[!htbp]
\caption{The two rules for feedback value in the tests of parts 1, 2 and 4.}
\label{supp:tab:tworules}
\centering\tabnormal
\begin{tabular*}{\textwidth}{@{\extracolsep{\fill}}lrr@{}}
\toprule
 & Census rule (Q3) & Paired bound\\
\midrule
Wrong ``yes'' at $0.99m$ (nominal 5\%) & \vnum{thr.census.err}\% & \vnum{thr.paired.err}\%\\
``Yes'' at $2m$ & \vnum{thr.census.two}\% & \vnum{thr.paired.two}\%\\
``Yes'' at $3m$ & \vnum{thr.census.three}\% & \vnum{thr.paired.three}\%\\
New configurations with $\Wa\ge m$ certified, of \vnum{thr.new.fb} & \vnum{thr.new.census} & \vnum{thr.new.paired}\\
Wrong ``yes'' among these \vnum{thr.new.n} new configurations & 0 & 1\\
\bottomrule
\end{tabular*}
\end{table}

\begin{figure}[!htbp]
\centering
\includegraphics[width=\textwidth]{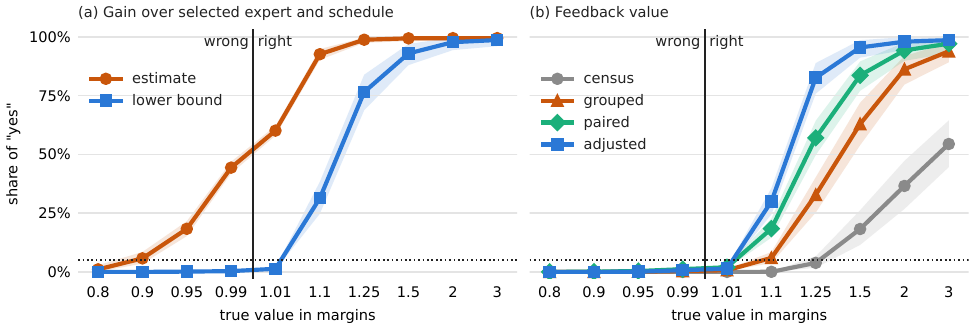}
\Description{Share of yes answers against the true value in margins, for two gain rules on the left and four feedback rules on the right. At 0.99 margins the estimate rule says yes in \vnum{thr.est} percent of the runs, the lower bound in \vnum{thr.low} percent. At 2 margins the census, grouped, paired and adjusted rules certify feedback value in \vnum{thr.census.two}, \vnum{thr.grouped.two}, \vnum{thr.paired.two} and \vnum{thr.adjusted.two} percent.}
\caption{Share of ``yes'' by true value in margins; left of the vertical line a ``yes'' is wrong. Dotted: 5\%. Bands: 95\% intervals that resample configurations. (a)~The rule that compares an estimate with the margin and the lower bound that V1 now uses. (b)~The census rule of the paper, the grouped and the paired bound of Supplement~\ref{supp:scale}, and the grouped bound on adjusted scores.}
\label{supp:fig:threshold}
\end{figure}

\textbf{Part 1, threshold.} We drew random configurations from the market-making population of S6 until 24 had a true feedback value in $[0.8,1)$ margins, 24 in $[1,2)$ and 12 of at least 2. Each was evaluated \vnum{thr.reps} times with new seeds, 2{,}000 for the census and 5{,}000 fresh ones. A lower bound answers the question at any margin, so we read off how often it says ``yes'' when the true value is between 0.8 and 3 margins. The optimal policy is among the three managers, because a wrong ``yes'' is easiest for it. Figure~\ref{supp:fig:threshold} shows the result.

\textbf{Part 2, open questions.} We evaluated the 96 configurations of S8 once more with new seeds. Table~\ref{supp:tab:threshold} compares the paper's rules, the same rules with the grouped or the paired bound, and the adjusted bounds. The paired bound (Supplement~\ref{supp:scale}) was added after the runs, which we repeated with the same seeds; all other values stayed the same.

\begin{table}[!htbp]
\caption{The configurations of S8 with new seeds: correct\,/\,wrong\,/\,unresolved at the declared margin.}
\label{supp:tab:threshold}
\centering\tabnormal
\begin{tabular*}{\textwidth}{@{\extracolsep{\fill}}lccc@{}}
\toprule
Rules & Opportunity & Feedback & Deployment\\
\midrule
Paper's rules & 60/0/36 & 42/0/54 & 54/0/42\\
With grouped bound & 60/0/36 & 49/0/47 & 54/0/42\\
With paired bound & 60/0/36 & 52/0/44 & 54/0/42\\
Adjusted & 82/0/14 & 79/0/17 & 79/0/17\\
\bottomrule

\end{tabular*}
\end{table}

\textbf{Results of parts 1 and 2.} All five predictions held. Just below the margin, at 0.99 margins, the rule that compares the estimate with $m$ was wrong in \vnum{thr.est}\% of the runs and the lower bound in \vnum{thr.low}\%. The result confirms the correction of V1: near the margin, an estimate exceeds $m$ almost as often as not. All feedback rules stayed far below 5\% (census \vnum{thr.census.err}\%, grouped \vnum{thr.grouped.err}\%, paired \vnum{thr.paired.err}\%, adjusted \vnum{thr.adjusted.err}\%). No upper bound fell below the true value in any run, and each lower bound exceeded it in at most \vnum{thr.over}\% of the runs.

The feedback rules differ in power. The census rule of the paper is safe because it is loose: it certifies \vnum{thr.census.two}\% at two margins and \vnum{thr.census.three}\% at three. The grouped bound reaches \vnum{thr.grouped.two}\% and \vnum{thr.grouped.three}\%, the adjusted one \vnum{thr.adjusted.two}\% and \vnum{thr.adjusted.three}\%, and already \vnum{thr.adjusted.one}\% at 1.25 margins. The paired bound needs neither groups nor a known simulator and comes close: \vnum{thr.paired.one}\% at 1.25 margins, \vnum{thr.paired.two}\% at two and \vnum{thr.paired.three}\% at three. On the configurations of S8 the adjusted rules settled \vnum{thr.fb} of 96 feedback questions instead of \vnum{thr.old.fb} and \vnum{thr.op} opportunity questions instead of \vnum{thr.old.op}, with \vnum{thr.wrong} wrong answers. Most answers that the paper leaves open are open because its bounds are loose, not because the data are too few.

\textbf{Part 3, few selection seeds.} The usual reading of \orch{}'s references takes a gain over the \emph{selected} expert and schedule as feedback value. This reading was never wrong in Section~\ref{sec:validation}, where 4{,}000 seeds select the schedule. We drew \vnum{thr.sel.configs} random configurations whose best schedule gains at least one margin and whose feedback value is below one. Here every ``yes'' to feedback value is wrong. We evaluated each configuration ten times with 30 to 4{,}000 selection seeds. The manager is the optimal policy. Table~\ref{supp:tab:selection} shows the result. With 30 seeds the reading was wrong in \vnum{thr.sel.30}\% of the audits, with 100 in \vnum{thr.sel.100}\%, with 1{,}000 or more in none. Our prediction of more than 5\% for 100 seeds failed. The certified rules compare a manager with every schedule, so they do not depend on the selection and were never wrong here.

\begin{table}[!htbp]
\caption{Reading a gain over the selected expert and schedule as feedback value, in \vnum{thr.sel.runs} audits of configurations without material feedback value.}
\label{supp:tab:selection}
\centering\tabnormal
\begin{tabular*}{\textwidth}{@{\extracolsep{\fill}}lrrrrr@{}}
\toprule
Selection seeds & 30 & 100 & 300 & 1{,}000 & 4{,}000\\
\midrule
Wrong ``yes'' (lower bound at the margin) & \vnum{thr.sel.30}\% & \vnum{thr.sel.100}\% & \vnum{thr.sel.300}\% & \vnum{thr.sel.1000}\% & \vnum{thr.sel.4000}\%\\
Mean shortfall of the selected schedule, margins & \vnum{thr.short.30} & \vnum{thr.short.100} & \vnum{thr.short.300} & \vnum{thr.short.1000} & \vnum{thr.short.4000}\\
\bottomrule
\end{tabular*}
\end{table}

\textbf{Part 4, a prospective test of the paired bound.} The paper recommends this bound for new studies, but parts 1 and 2 tested it on configurations whose exact values we knew. Here the released package, unchanged, audits \vnum{thr.new.n} new random configurations of the same population, not chosen by their exact values. The managers are the sign rule and fitted-Q, not the optimal policy. All four predictions held.

With the paired bound the audits certified feedback value in \vnum{thr.new.paired} of the \vnum{thr.new.fb} configurations that have it, among them all \vnum{thr.new.two} with at least two margins; the census rule certified \vnum{thr.new.census} and \vnum{thr.new.census.two}. They settled \vnum{thr.new.set.paired} feedback questions instead of \vnum{thr.new.set.census}. One of the 42 values certified with the paired bound was wrong, at a true value of \vnum{thr.new.worst} margins, and none of the \vnum{thr.new.census} certified with the census rule. No answer to the other three questions of the package was wrong. Few configurations lie just below the margin, so part 1 is the harder test of the error rate.

For comparison, a gain over the selected expert alone, read as feedback value, was wrong in \vnum{thr.new.fooled} of the \vnum{thr.new.trap} configurations with opportunity but without material feedback value. The usual reading of \orch{} was right in \vnum{thr.new.simple} of the \vnum{thr.new.fb} and never wrong; again 4{,}000 seeds selected the schedule.

\textbf{Limits.} The adjusted bound needs the one-step transition probabilities of the simulator. A log of past outcomes or a real environment does not provide them; there the paired bound is the strongest rule we have tested. All configurations come from one family of problems, the optimal policy is among the managers of parts 1 to 3, which favors power, and part 2 reuses configurations whose exact values were known.

\FloatBarrier
\section{A Tool-Using Agent with Specialized Models}
\label{supp:agent}
\textbf{Status.} This study was added after acceptance and is not part of the peer-reviewed paper. In the main text the evidence on language-model agents rests on one task without tools and on three sizes of one model. Here the experts are specialized models, and they use a tool. The protocol, the code and six predictions were committed before the main run. A follow-up changed one constant.

\textbf{Setting.} An agent solves a word problem of GSM8K~\cite{cobbe2021training} in at most three turns. At each turn a manager picks one of three open models of the Qwen2.5 family with 1.5 billion parameters, or stops. They are a \emph{general} model~\cite{qwen2025qwen25}, a \emph{coder} model~\cite{hui2024qwencoder} and a \emph{math} model~\cite{yang2024qwenmath}. The general and the coder model write a short program, which a small interpreter runs. The math model reasons in text, as it was trained to do, with at most 320 tokens. A turn yields a number or an error, and the next model sees the problem and that last result. The last result of the run is the answer. Utility is 1 for a right answer minus a price per written token. Decoding is greedy, so a turn depends only on the problem, the last result and the model. About ten generations per problem therefore give the exact outcome of all $4^3=64$ sequences.

\textbf{Managers.} \emph{Repair} asks one model, and a second one only after an error. \emph{Agreement} asks in a fixed order and stops once two results agree. \emph{Fitted-$Q$} is a regression on the length and numbers of the question, the models used, errors and agreement. A \emph{context schedule} picks a whole sequence from the question alone; it uses no result, so it cannot show feedback value.

\textbf{Analysis.} The managers were trained, and the best fixed model and sequence selected, on 200 problems. All policies were scored on 600 others. The margin is 5\% of the value of the best fixed model on the 200 training problems. It is 0.0328 at price 0 and 0.0265 at the higher price (0.0475 and 0.0387 in the follow-up). Feedback value is certified with the paired bound of Supplement~\ref{supp:scale}. The prices, 0 and 0.0002 per token, were set on 60 development problems.

\textbf{Main run.} Feedback value is certified at both prices (Table~\ref{supp:tab:agent}). Feedback is worth at least \vnum{agent.320.free.feedback} margins without a price and \vnum{agent.320.paid.feedback} with it. No other language-model case in our studies has an established feedback value.

The simplest manager was the best. Repair asks the math model, and the coder only after an error, and gains \vnum{agent.320.free.repair} and \vnum{agent.320.paid.repair} margins over the selected sequence. Fitted-$Q$ was not better, and the context schedule did not beat the selected sequence. Five of six predictions held. The failed one named one call of the math model as the best sequence at the higher price; it was the coder, then the math model.

\begin{table}[!htbp]
\caption{Policies on the 600 test problems, in the main run and in the follow-up. ``Best'' fixed model and sequence: best on the 200 training problems. Gains are over that fixed model, in units of the margin, with 95\% intervals. A sequence names the model of each turn.}
\label{supp:tab:agent}
\centering\tabnormal
\begin{tabular*}{\textwidth}{@{\extracolsep{\fill}}llcc@{}}
\toprule
Price & Policy & Value & Gain in margins\\
\midrule
\multicolumn{4}{@{}l}{\emph{Main run: limit of 320 tokens}}\\
0 & Best fixed: math & 0.695 & --\\
 & Best sequence: coder, math, math & 0.712 & 0.51 [0.09, 0.93]\\
 & Fitted-$Q$ & 0.793 & 3.00 [2.16, 3.84]\\
 & Agreement (math, math, coder) & 0.782 & 2.65 [1.76, 3.54]\\
 & Repair (math, coder) & 0.795 & 3.05 [2.15, 3.96]\\
 & Hindsight & 0.888 & 5.90 [4.94, 6.94]\\\addlinespace
0.0002 & Best fixed: coder & 0.580 & --\\
 & Best sequence: coder, math, stop & 0.637 & 2.17 [0.49, 3.85]\\
 & Fitted-$Q$ & 0.714 & 5.07 [3.67, 6.48]\\
 & Agreement (general, coder, math) & 0.690 & 4.18 [2.78, 5.57]\\
 & Repair (math, coder) & 0.733 & 5.81 [4.54, 7.08]\\
 & Hindsight & 0.873 & 11.09 [9.78, 12.48]\\
\addlinespace
\multicolumn{4}{@{}l}{\emph{Follow-up: limit of 640 tokens}}\\
0 & Best fixed: math & 0.947 & --\\
 & Best sequence: coder, math, math & 0.942 & $-$0.11 [$-$0.29, 0.08]\\
 & Fitted-$Q$ & 0.933 & $-$0.28 [$-$0.52, $-$0.04]\\
 & Agreement (coder, math, math) & 0.942 & $-$0.11 [$-$0.29, 0.08]\\
 & Repair (math, general) & 0.952 & 0.11 [$-$0.08, 0.29]\\
 & Hindsight & 0.967 & 0.42 [0.19, 0.73]\\\addlinespace
0.0002 & Best fixed: math & 0.772 & --\\
 & Best sequence: math, stop & 0.893 & 3.12 [2.88, 3.36]\\
 & Fitted-$Q$ & 0.839 & 1.73 [1.33, 2.13]\\
 & Agreement (coder, general, math) & 0.848 & 1.95 [1.49, 2.42]\\
 & Repair (math, general) & 0.893 & 3.12 [2.88, 3.36]\\
 & Hindsight & 0.945 & 4.46 [4.15, 4.88]\\
\bottomrule

\end{tabular*}
\end{table}

\textbf{Where the value came from.} After the run we looked at what the managers react to. Every error of the math model was an answer cut at our limit of 320 tokens, which happened on \vnum{agent.320.errors}\% of the test problems when it was asked first. When it finished, its first answer was right in \vnum{agent.320.right}\% of the cases. The feedback that pays is thus mostly whether this model finished in time.

\textbf{Follow-up with twice the limit.} This run is exploratory; its plan and three predictions were committed after the main run and before this one. With 640 tokens the math model finishes on \vnum{agent.640.done}\% of the test problems, and the audit answers differently. Without a price it excludes any material opportunity, and so any material feedback value. With the price there is an opportunity, but a schedule takes it: ask the math model once and stop. Repair ties with that schedule. Whether some manager could gain the margin over it stays open. The predictions of fewer errors and of no certified feedback value held. The prediction that the hindsight gap stays above the margin at both prices failed.

\textbf{Reading the two runs together.} Feedback value belongs to a declared setting, and here one constant of the setting decided it. A comparison with the best fixed model alone would credit a gain of \vnum{agent.640.paid.schedule} margins to the manager at the larger limit, although a fixed plan earns the same. The higher limit also helped more than any manager did: at the higher price the fixed plan then has the value \vnum{agent.640.paid.best}, against \vnum{agent.320.paid.repaired} for the best manager under the lower limit. Before building a manager, one should therefore check whether a better expert removes the need for one.

\textbf{Limits.} The three models are small and come from one family, the task is one kind of word problem, and a run has at most three turns. The problems are in the training data of many models, so the accuracies do not measure the models; the comparison of policies on the same problems does not depend on that. Two token limits were tried, the second after seeing the first result. One set of 200 training problems was used, so the result holds for these trained managers and does not carry over to large models or to agents that act in an environment.

\FloatBarrier
\section{Re-Reading Published Results}
\label{supp:published}
\textbf{Status.} This supplement was added after acceptance and is not part of the peer-reviewed paper. It asks whether the errors described in Section~\ref{sec:intro} occur in published work, and whether the protocol changes what one concludes there. We look at the sequential studies closest to ours. We did not search systematically and we did not freeze a protocol: the first part reads papers, the second computes exact values and the third uses a published table. We do not doubt any published number; we ask only what it attributes. In both re-analyses the published gain is real, and in most rows the larger part of it needs no feedback.

\textbf{Which references are reported.} Table~\ref{supp:tab:references} lists what each study compares its adaptive method with. All include a fixed expert or setting. Three report no plan over time, and one reports it in one of its two settings.

{\tabnormal\tabwrap
\begin{xltabular}{\textwidth}{@{}Y{0.68}Y{1.32}Y{0.7}Y{1.3}@{}}
\caption{References in published studies of repeated decisions. A \emph{plan} fixes all choices before the run.}\label{supp:tab:references}\\
\toprule
Study & Compared with & Plan over time & What the authors conclude\\
\midrule
\endfirsthead
\continued{4}{supp:tab:references}
\toprule
Study & Compared with & Plan over time & What the authors conclude\\
\midrule
\endhead
Theory benchmark for algorithm configuration~\cite{biedenkapp2022theory} & constant setting; exact optimal policy, which reacts to fitness & none & ``dynamic parameter settings have been shown to outperform static ones''\\
SeqRoute~\cite{xu2026seqroute} & always the small or the large model; random; a rule on the remaining budget; behavior cloning & none & the agent ``genuinely learns delayed gratification'': the small model in early turns, the large one in the last\\
DialRouter~\cite{zhang2026dialrouter} & each single model; random; single-turn routers; greedy and tree search & none & the gap between tree search and greedy ``highlights the critical role of long-term awareness''\\
BAAR~\cite{zhang2026baar} & always the small or the large model; random; single-turn, cascading and other learned routers & First-Large, under strict budgets only & First-Large is ``a remarkably strong baseline''\\
TROVE~\cite{wang2026trove} & a workflow found in training and replayed unchanged; per-query and online methods & yes, the replayed workflow & revising a route during the run improves on replaying it\\
\bottomrule
\end{xltabular}}

For the first three, the reported references cannot separate a plan from feedback (Proposition~\ref{prop:ident}). The pattern that SeqRoute describes, small models early and the large one at the end, is itself a plan. Whether such a plan would earn as much is open: the study may well be right that its router uses feedback, but its table does not show it. Adding the missing reference would cost one evaluation run per plan.

\textbf{An exact re-reading: algorithm configuration.} The theory benchmark lets randomized local search on LeadingOnes choose at every step how many bits to flip, from a given portfolio of radii. Its authors compute the optimal policy exactly and compare it with the constant radius~1, which needs $n^2/2$ steps on average. We add the missing reference, a plan that sees only the step number. For a given plan the distribution of the fitness and the expected remaining time follow from the same Markov chain. We improve one step of the plan at a time until nothing improves. The result is the exact value of one plan, so the share for the best plan is at least the one shown. Our chain agrees with the published optimal runtimes to five decimals of $n^2$ in the six cases we checked.

\begin{table}[!htbp]
\caption{Expected steps to the optimum in the published benchmark, with decisions at every step. Share: part of the gain of the optimal policy over the constant radius that the plan reaches. Feedback: what reacting to the fitness adds, relative to the constant radius.}
\label{supp:tab:leadingones}
\centering\tabnormal
\begin{tabular*}{\textwidth}{@{\extracolsep{\fill}}llrrrrr@{}}
\toprule
$n$ & Radii & Constant & Plan & Optimal & Share & Feedback\\
\midrule
50 & 1, 2, 4 & 1{,}250 & 1{,}019 & 996 & 90.8\% & 1.9\%\\
50 & 1, 2, 4, 8 & 1{,}250 & 1{,}005 & 979 & 90.5\% & 2.1\%\\
50 & 1, 2, 4, 8, 16 & 1{,}250 & 1{,}002 & 975 & 90.2\% & 2.2\%\\
100 & 1, 2, 4 & 5{,}000 & 4{,}034 & 3{,}987 & 95.3\% & 0.9\%\\
100 & 1, 2, 4, 8 & 5{,}000 & 3{,}972 & 3{,}920 & 95.1\% & 1.1\%\\
100 & 1, 2, 4, 8, 16 & 5{,}000 & 3{,}958 & 3{,}902 & 94.9\% & 1.1\%\\
200 & 1, 2, 4 & 20{,}000 & 16{,}052 & 15{,}957 & 97.6\% & 0.5\%\\
200 & 1, 2, 4, 8 & 20{,}000 & 15{,}792 & 15{,}685 & 97.5\% & 0.5\%\\
200 & 1, 2, 4, 8, 16 & 20{,}000 & 15{,}726 & 15{,}614 & 97.4\% & 0.6\%\\
\bottomrule

\end{tabular*}
\end{table}

A plan reaches \vnum{clm.lo.50}\% of the gain or more at $n=50$, and \vnum{clm.lo.200}\% or more at $n=200$ (Table~\ref{supp:tab:leadingones}). Reacting to the fitness is worth \vnum{clm.lo.fb.min}--\vnum{clm.lo.fb.max}\% of the runtime. The plans are simple: they start with the largest radius and halve it at fixed times. At $n=100$ with radii 1, 2 and 4, the plan flips 4 bits until step \vnum{clm.lo.second}, then 2, and 1 from step \vnum{clm.lo.third}. The published statement stands, because changing the radius does beat a constant one. What the protocol adds is that this gain is no evidence of learned feedback control: on this benchmark, a learned policy must come within about 3\% of the optimum before it shows any. The four-block study in Section~\ref{sec:schedule} found the same with coarse decisions; here nothing is coarse, and the share is similar.

\textbf{A re-reading from a published table: routing under a budget.} Under a strict budget of $K$ calls to the large model, always using that model is not allowed, so the best fixed choice is the small one. BAAR's table also has First-Large, which uses the large model until the budget is spent. First-Large is a plan, chosen by hand and not tuned.

\begin{table}[!htbp]
\caption{Gains in success rate (percentage points), computed from Table~1 of BAAR~\cite{zhang2026baar}. Router: the better of the two published settings in each column, which favors the router. The source gives no intervals.}
\label{supp:tab:router}
\centering\tabnormal
\begin{tabular*}{\textwidth}{@{\extracolsep{\fill}}lrrrr@{}}
\toprule
Tasks & Budget $K$ & Router over small model & Router over First-Large & Share of the plan\\
\midrule
ALFWorld & 5 & 14.2 & 4.7 & 67\%\\
ALFWorld & 10 & 16.6 & 5.6 & 66\%\\
ALFWorld & 15 & 20.0 & 5.5 & 72\%\\
SciWorld & 5 & 6.9 & 5.7 & 17\%\\
SciWorld & 10 & 11.6 & 7.3 & 37\%\\
SciWorld & 15 & 16.0 & 7.0 & 56\%\\
AppWorld & 5 & 11.2 & 4.7 & 58\%\\
AppWorld & 10 & 12.0 & 0.1 & 99\%\\
AppWorld & 15 & 13.5 & 1.0 & 93\%\\
\bottomrule

\end{tabular*}
\end{table}

Against the fixed model the router gains \vnum{clm.rt.fixed.min}--\vnum{clm.rt.fixed.max} points, against the plan \vnum{clm.rt.plan.min}--\vnum{clm.rt.plan.max} (Table~\ref{supp:tab:router}). The plan reaches a median of \vnum{clm.rt.med}\% of the gain, from \vnum{clm.rt.min}\% on SciWorld to \vnum{clm.rt.max}\% on AppWorld. The two readings thus differ by task family. On SciWorld with 5 or 10 calls most of the gain is beyond this plan, so either watching the run matters there or a better plan exists. On AppWorld with 10 or 15 calls nearly all of it needs no router. The first comparison alone, a gain of 11 to 14 points over the fixed model on AppWorld, would not have shown this difference. All shares are point estimates from one table, and a tuned plan could only raise the shares.

\textbf{Code.} Code, tests and the transcribed table are in \path{benchmarks/published_claims} of the package.

\FloatBarrier
\section{What the Protocol Answers in Each Domain}
\label{supp:answers}
\textbf{Status.} This supplement was added after acceptance and is not part of the peer-reviewed paper. Table~\mainref{tab:brackets} labels every setting by where most of its attainable value or hindsight gap lies. Such a label is not an answer to the four questions of the protocol, and stored runs of the building study can settle more than the paper says. Table~\ref{supp:tab:answers} gives the answers; the second part of this supplement re-analyses the buildings. Nothing was simulated again. Table~\ref{supp:tab:map} in Section~\ref{sec:protocol} links each question to the rule that answers it, the verdicts and the labels.

\begin{table}[!htbp]
\caption{Answers of the protocol at its 5\% margin, for every setting whose schedules were run. ``Open'': not settled by the evidence. Counts are configurations, climates or cost levels. Portfolio margin: 0.25 points a quarter.}
\label{supp:tab:answers}
\centering\tabnormal
\begin{tabular*}{\textwidth}{@{\extracolsep{\fill}}lllllP{3.2cm}@{}}
\toprule
Setting & Opportunity & Schedule value & Feedback value & Deployment & Settled by\\
\midrule
Queueing, criss-cross & no & no & no & no & exact optimum \\
Queueing, N-model & no & no & no & no & exact optimum \\
Market making, 18 configurations & yes 1, no 17 & yes 1, no 17 & no & no & exact optimum \\
Buildings, deployed modes & no$^{b}$ & no$^{b}$ & no$^{b}$ & no$^{b}$ & hindsight bound \\
Sequential inventory, 2 cadences & yes & yes & no$^{b}$ & no$^{b}$ & the schedule is best on every held-out run \\
DACBench, $n=50$ and 100 & yes & yes & no & no & exact optimum, margin set later$^{a}$ \\
Buildings, setpoints, 14 climates & yes 11, open 3 & no 11, open 3 & yes 11, open 3 & yes 11, open 3 & paired bound (Table~\ref{supp:tab:buildings}) \\
Language models, 3 cost weights & open & no 1, open 2$^{c}$ & open & no$^{c}$ & upper bounds \\
Portfolios, 12 settings & open & open & open & open & nothing: wide bounds \\
\bottomrule

\end{tabular*}

\smallskip
\footnotesize\raggedright $^{a}$The paper declares no margin for DACBench. We use 5\% of the value of the best fixed expert, set afterwards; feedback value is then \vnum{da.dac.50}$\,m$ at $n=50$ and \vnum{da.dac.100}$\,m$ at $n=100$. $^{b}$Holds for the evaluated runs only: these 365 days, or these 100 held-out episodes per cadence. $^{c}$On the 600 test problems. Upper limits that hold for all 27 schedules at once exclude a gain of $m$ at $\lambda=0$ and allow up to \vnum{cor.llm.up3}$\,m$ at $\lambda=1$ and 3. (On the 400 evaluation problems they exclude it at all three.) For deployment, a gain of $m$ is excluded for every tested manager (V3), which does not exclude an untested one.
\end{table}

The answers sharpen the three patterns. Feedback value is excluded in queueing, algorithm configuration, the deployed building modes and the six market-making situations with an exact optimum. In inventory it is excluded on the 100 held-out episodes that we ran; for the population the question is open, because we have no limit on the gain in a rarer kind of episode. In both queueing networks and the deployed modes, so is any opportunity. Feedback value is certified in one domain, building control with setpoints on measured weather. Language models and portfolios stay open: there the hindsight bound is wide and no tested manager gains.

\textbf{Certified feedback value on measured weather.} Study S3 ran each of the 27 within-day schedules and fitted-Q on every day of 2019--2022 in \vnum{bv.n} climates (Supplement~H). Section~\ref{sec:stress} compares fitted-Q with a calendar chosen on the training years. The paired bound compares it with every schedule on the same days, and so asks for feedback value itself. We applied it to the stored daily values. A day is one run, days are grouped into quarters of a month because weather persists, and the limits are Student limits over these groups. We also asked for a gain over \emph{every calendar}, one schedule per month, of which there are $27^{12}$. The limit for the calendars needs no list of them. For month $\mu$ and schedule $\sigma$, let $w_{\mu\sigma}$ be the part of the mean gain, less the margin, that falls in that month, and $v_{\mu\sigma}$ its squared standard error. A calendar $c$ has the limit $\sum_\mu w_{\mu c(\mu)}-q\,(\sum_\mu v_{\mu c(\mu)})^{1/2}$, where $q$ is the Student quantile for the number of groups less 12. Since $\sqrt x\le x/(2t)+t/2$ for every $t>0$, no calendar has a limit below $\sum_\mu\min_\sigma\bigl(w_{\mu\sigma}-q\,v_{\mu\sigma}/(2t)\bigr)-q\,t/2$. We report the largest of these values over a grid of $t$. The protocol and five predictions were committed before any interval was computed. We already knew the averages, so the predictions, which all held, are weak evidence.

\begin{table}[!htbp]
\caption{Buildings on measured weather. Gains of fitted-Q in margins, with the one-sided lower limit in brackets, or the 95\% interval for the last column. Star: also with Holm's correction over the \vnum{bv.n} climates.}
\label{supp:tab:buildings}
\centering\tabdense
\begin{tabular*}{\textwidth}{@{\extracolsep{\fill}}lrllllrrr@{}}
\toprule
 & Test & Oppor- & Schedule & Feedback & Beyond every & \multicolumn{3}{c}{Gain of fitted-Q over}\\
\cmidrule(l){7-9}
Climate & years & tunity & value & value & calendar & every schedule & every calendar & morning selector\\
\midrule
El Paso & 4 & yes & no & yes$^\ast$ & open & 8.9 ($\ge$\,8.5) & 1.2 ($\ge$\,0.9) & 0.5 [0.3, 0.7] \\
Tucson & 2 & yes & no & yes$^\ast$ & open & 9.0 ($\ge$\,8.5) & 1.2 ($\ge$\,0.9) & 0.6 [0.3, 0.8] \\
Atlanta & 4 & yes & open & yes$^\ast$ & yes & 9.4 ($\ge$\,8.5) & 1.5 ($\ge$\,1.1) & 0.3 [0.2, 0.5] \\
Tampa & 1 & yes & open & yes$^\ast$ & yes$^\ast$ & 9.2 ($\ge$\,6.6) & 2.6 ($\ge$\,1.8) & 1.2 [0.7, 1.7] \\
Albuquerque & 4 & yes & open & yes$^\ast$ & yes$^\ast$ & 6.1 ($\ge$\,5.1) & 1.5 ($\ge$\,1.3) & 0.3 [0.2, 0.5] \\
San Diego & 4 & yes & no & yes$^\ast$ & yes$^\ast$ & 5.6 ($\ge$\,4.9) & 2.3 ($\ge$\,1.9) & 1.4 [1.1, 1.7] \\
New York & 3 & yes & no & yes$^\ast$ & yes & 4.6 ($\ge$\,3.5) & 1.5 ($\ge$\,1.1) & 0.5 [0.3, 0.7] \\
Denver & 3 & yes & no & yes$^\ast$ & open & 2.8 ($\ge$\,2.2) & 0.8 ($\ge$\,0.6) & 0.4 [0.1, 0.6] \\
Buffalo & 3 & yes & no & yes$^\ast$ & open & 2.1 ($\ge$\,1.5) & 0.8 ($\ge$\,0.6) & 0.5 [0.2, 0.7] \\
Rochester & 4 & yes & no & yes & open & 1.4 ($\ge$\,1.1) & 0.7 ($\ge$\,0.6) & 0.5 [0.3, 0.7] \\
Great Falls & 4 & yes & no & yes & open & 1.5 ($\ge$\,1.1) & 0.7 ($\ge$\,0.5) & 0.2 [0.1, 0.4] \\
Seattle & 3 & open & no & open & open & 1.1 ($\ge$\,0.6) & 0.8 ($\ge$\,0.5) & 0.1 [$-$0.1, 0.3] \\
International Falls & 2 & open & no & open & open & 0.8 ($\ge$\,0.4) & 0.6 ($\ge$\,0.3) & 0.2 [0.0, 0.4] \\
Port Angeles & 4 & open & no & open & open & $-$0.1 ($\ge$\,$-$0.3) & $-$0.1 ($\ge$\,$-$0.2) & $-$0.1 [$-$0.3, 0.1] \\
\bottomrule

\end{tabular*}
\end{table}

Feedback value is certified in \vnum{bv.fb} of \vnum{bv.n} climates, in \vnum{bv.fb.holm} of them also after correction for testing \vnum{bv.n} climates (Table~\ref{supp:tab:buildings}). In \vnum{bv.cal} (\vnum{bv.cal.holm}) fitted-Q also gains the margin over every calendar, which the reviewed paper called not identified. No schedule is shown to gain the margin over the best constant setpoint. In all \vnum{bv.years} certified climates the gain over every schedule exceeds the margin in each test year. With whole months as groups, which leaves 12 to 48 of them, \vnum{bv.months} of the \vnum{bv.fb} stay certified. Tampa has a single test year, so its answers, also the one on calendars, rest on that year.

\emph{What this feedback is.} Feedback value counts everything that one plan for all days cannot do, including a reaction to the morning's weather. We therefore trained a selector that sees only what is known before the first decision and then follows a whole plan. In the certified climates it reaches \vnum{bv.share.min}--\vnum{bv.share.max}\% of fitted-Q's gain over the best constant setpoint. Fitted-Q still earns \vnum{bv.morn.min}--\vnum{bv.morn.max} margins more. In \vnum{bv.morn.sig} of the \vnum{bv.n} climates the 95\% interval of this difference lies above zero. Most of the value can therefore be had with the morning's information. What fitted-Q earns beyond that may come from observations during the day, but a better selector could reduce it, so we do not count it as certified. Only in San Diego does the interval lie above the margin.

\textbf{Two sensitivity checks of the random market-making configurations.} The margin there is 5\% of the unrestricted optimum, elsewhere 5\% of the fixed expert's value. The fixed expert's value is zero or negative in \vnum{da.neg} of the 400 configurations, where it gives no useful margin. With 5\% of its absolute value instead, \vnum{da.none}\% have no material opportunity (\vnum{s6.mm.none}\% as declared), \vnum{da.sched}\% are schedule-dominated (\vnum{s6.mm.sched}\%) and \vnum{da.adapt}\% \textsc{adaptive} (\vnum{s6.mm.adapt}\%). Feedback value is material in \vnum{da.fb}\% (\vnum{s6.mm.amat}\%). Second, \vnum{da.near} of the 400 configurations have a feedback value between 0.76 and 0.99 margins, where a wrong ``yes'' is most likely. The frozen test S8 contains none of them, because it takes the first \vnum{s8.nofb.n} without feedback value in sampled order. Supplement~\ref{supp:threshold} measures the error rates in that region.

\textbf{Limits.} The buildings are one simulated office model under measured weather, with three setpoints we chose. The re-analysis was planned after the averages were known. The computation of a manager is not priced, so the certified values are gross gains. The answers in Table~\ref{supp:tab:answers} hold at one margin each and are not corrected for the number of settings.

\end{document}